\documentclass[a4paper,11pt]{article}
\pdfoutput=1

\usepackage{jheppub}
\usepackage[T1]{fontenc}
\usepackage[utf8]{inputenc}
\usepackage{lmodern}
\usepackage{amsmath,amssymb,amsthm,mathtools}
\usepackage{booktabs,array}
\usepackage{enumitem}
\usepackage{microtype}
\usepackage{orcidlink}
\usepackage{xcolor}
\usepackage{graphicx}
\graphicspath{{figures/}}
\usepackage{placeins}
\AddToHook{env/thebibliography/before}{\FloatBarrier}
\usepackage{needspace}
\AddToHook{cmd/section/before}{\Needspace{6\baselineskip}}
\AddToHook{cmd/subsection/before}{\Needspace{5\baselineskip}}
\makeatletter
\AddToHook{cmd/paragraph/before}{\if@nobreak\else\Needspace{4\baselineskip}\fi}%
\makeatother
\usepackage{tikz}
\usetikzlibrary{arrows.meta,calc,decorations.pathreplacing}

\setlist{itemsep=2pt,topsep=4pt,parsep=0pt,partopsep=0pt}
\allowdisplaybreaks
\toccontinuoustrue
\newtheorem{proposition}{Proposition}[section]

\newcommand{\dd}{\mathrm{d}}
\newcommand{\ee}{\mathrm{e}}
\newcommand{\ii}{\mathrm{i}}
\newcommand{\avg}[1]{\langle #1\rangle}
\newcommand{\ket}[1]{|#1\rangle}
\newcommand{\bra}[1]{\langle #1|}
\newcommand{\Szego}{Szeg\H{o}}
\newcommand{\Mueck}{M\"uck}
\newcommand{\nbar}{\bar n}
\newcommand{\Dbar}{\bar\Delta}
\newcommand{\Jost}{\mathcal J}
\newcommand{\qt}{\tilde q}
\newcommand{\Sl}{\mathcal S}
\DeclareMathOperator{\Rea}{Re}
\DeclareMathOperator{\Ima}{Im}
\DeclareMathOperator{\Var}{Var}
\DeclareMathOperator{\Cov}{Cov}

\hypersetup{pdftitle={Krylov complexity runs late. Part I. The wormhole of double-scaled SYK},
  pdfauthor={Ajit Prasad Mahapatra and Abhishek Chowdhury}}

\title{\boldmath Krylov complexity runs late. Part I.\\ The wormhole of double-scaled SYK}

\author[a\orcidlink{0009-0002-0199-9066}]{Ajit Prasad Mahapatra}
\author[a\orcidlink{0000-0003-0948-4817}]{and Abhishek Chowdhury}
\affiliation[a]{School of Basic Sciences, Indian Institute of Technology Bhubaneswar,\\ Argul, Odisha 752050, India}
\emailAdd{a25ph09001@iitbbs.ac.in}
\emailAdd{achowdhury@iitbbs.ac.in}

\abstract{Krylov complexity is the mean position of a quantum state on the chain that a time-independent Hamiltonian generates from the initial state. When the hoppings along the chain level off fast enough, the complexity grows at late times as $K(t)=vt+\Delta+o(1)$, where $v$ is the group velocity of the distant chain averaged over the energies of the state. We ask what fixes the constant $\Delta$ and what the constant measures. The first sites, where the hoppings still change, act as a soft wall. A reflected packet crosses the wall twice and a state launched from the first site only once, so each energy component falls behind free motion by half the distance that belongs to the Wigner time delay of a reflection. This lag follows from the energy distribution of the state by a dispersion relation, and $\Delta$ is minus the average lag. In double-scaled SYK the position on the chain of the infinite-temperature state is proportional to the length of the wormhole between the two sides of a black hole. The phase of a $q$-Gamma function gives the late-time constant of this length exactly, at every coupling and temperature, and in the limit of Jackiw-Teitelboim gravity the lag is that of a particle leaving an exponential wall. The loop expansion diverges, and for a cold wormhole even the best partial sum misses the constant by order one. The mean of the two Borel sums, above and below the positive axis, is still exact, up to exponentially small terms at low temperature. The constant shows where complexity and length differ. The complexity of a thermal state stays $\beta|\langle H\rangle|/2$ sites behind the state's position on the chain that gives the length, with the energy measured from the centre of the band, and in the Jackiw-Teitelboim limit the difference grows without bound in time. A relation between complexity and geometry therefore has to specify the reference state.}


\begin{document}
\toccontinuousfalse
\maketitle
\flushbottom

\section{Introduction}\label{sec:intro}

Krylov complexity measures how far a quantum state spreads along the basis that its own Hamiltonian generates \cite{Parker2019,BCMW2022,NMMDC2025}. The Lanczos algorithm turns a time-independent Hamiltonian $H$ and a normalized initial state $\ket\psi=\ket{K_0}$ into a half-infinite chain, $H\ket{K_n}=b_{n+1}\ket{K_{n+1}}+a_n\ket{K_n}+b_n\ket{K_{n-1}}$. The sites of the chain are the orthonormal states $\ket{K_n}$ with $n=0,1,2,\dots$, and the on-site energies $a_n$ and the hopping amplitudes $b_n$ are the Lanczos coefficients. The evolving state moves along this chain, and the mean site number
\begin{equation}\label{eq:Kdef}
K(t)=\sum_{n\ge0}n\,\big|\bra{K_n}\ee^{-\ii Ht}\ket\psi\big|^2
\end{equation}
is the Krylov complexity of the state, also called the spread complexity. When the energies of $\ket\psi$ fill a single band and the Lanczos coefficients converge fast enough along the chain, the state moves ballistically, and
\begin{equation}\label{eq:late}
K(t)=v\,t+\Delta+o(1)
\end{equation}
at late times. We write the energy, measured from the centre of the band in units of half the bandwidth, as $\cos\theta$. Far from the first site the coefficients have reached their limits, $a_n\to0$ and $b_n\to\tfrac12$, so the state moves there as on a uniform chain with the hopping $\tfrac12$, whose waves $\ee^{\pm\ii n\theta}$ have the energy $\cos\theta$ and the group velocity $\sin\theta$. With $f(\theta)$ the probability density of $\theta$ in the state, the late-time velocity is the average $v=\int_0^\pi\sin\theta\,f(\theta)\,\dd\theta$ of this group velocity. Where does the constant $\Delta$ come from, and what does the constant measure? The answer is a delay. A state launched from the first site passes the start of the chain once, and $-\Delta$ is the distance by which the passage leaves the state behind free ballistic motion.

All chains whose hoppings and on-site energies approach the same limits have the same group velocity at each energy. The start of the chain fixes two things, the weight of each energy, which gives the mean velocity, and the phase of the waves, which gives the constant. On an engineered lattice $\Delta$ is the displacement of a wave packet, and in a model of quantum gravity $\Delta$ is a piece of the length of a wormhole.

The model of quantum gravity in this paper is the double-scaled Sachdev--Ye--Kitaev (SYK) model. The SYK model describes many fermions with random interactions among groups of them \cite{SY1993,MS2016}, and at low energies the model is dual to gravity in two dimensions. In the double-scaled limit (DSSYK) the number $N$ of fermions and the number $p$ of fermions in each interaction grow together at fixed $\lambda=2p^2/N$, and the model can be solved. In an expansion of the evolution in powers of the Hamiltonian the average over the random couplings pairs the factors of $H$, and each pair is drawn as a \emph{chord}. A diagram that is cut open defines a state, labelled by the number $n$ of cut chords. The coupling $\lambda$ sets the strength of quantum effects in the gravitational dual and enters through $q=\ee^{-\lambda}$. The chord states form a chain with $a_n=0$ and $b_n=\tfrac12\sqrt{1-q^n}$, the \emph{chord chain}. The chord chain is the Krylov chain of the infinite-temperature \emph{thermofield double}, the maximally entangled state of two copies of the system, and $\lambda n$ is the length of the Einstein--Rosen bridge, the wormhole between the two sides of the dual black hole \cite{Lin2022,RSSS2023}. The growth of this bridge long after the outside of the black hole has come to rest is what first suggested a relation between complexity and geometry \cite{Susskind2014,SS2014,BRSSZ2016}. A geodesic between the two asymptotic boundaries has infinite length, so in gravity the constant depends on how this length is renormalized, and the growth rate has therefore been the main object of study \cite{FJKP2026}. In DSSYK the state without chords fixes the origin, so the constant belongs to the quantum wormhole itself \cite{AB2026b}.

The velocity has been derived from the overlap of two copies of the state that evolve with slightly different Hamiltonians, and from Bloch waves \cite{Chak2026a,Qu2026}. The phase of these waves shifts the position by an amount of order one, and Chakraborty wrote the shift down as the leading correction to a generating function of the chain and read off from this correction the order of the terms below the leading growth \cite{Chak2026a}. The constant itself is known in special cases only. \Mueck{} and Yang obtained the constant for the uniform chain and for the chains of the symmetric Jacobi polynomials, with energy distributions proportional to $(1-x^2)^\alpha$ in $x=\cos\theta$, from exact Bessel amplitudes \cite{MY2022}. For DSSYK, Rabinovici and collaborators estimated the late-time chord number with $\Delta\simeq-2\ln2/\lambda$, taking for $v$ the velocity $2b_\infty$ of the fastest component, twice the limiting hopping \cite{RSSS2023}. Alfinito and Beccaria computed the velocity to all orders in $\lambda$, by a stationary-phase argument in which the phase of the waves drops out, and the leading non-perturbative correction to the velocity. For the infinite-temperature state the same authors found the constant through five loops, that is, five orders in $\lambda$, the variance through four and the third cumulant through three \cite{AB2026}. At finite temperature the two-point function of a light operator gives the length classically and to one loop \cite{OS2023,GNV2023}, and the length was matched to the position of the thermofield double on the chain of the infinite-temperature state \cite{HPS2025}.

Why only in special cases? The difficulty is visible already in the argument for the velocity. Far from the first site the chain is uniform, and the component of energy $\cos\theta$ forms the standing wave $\cos(n\theta+\chi(\theta))$, whose phase $\chi$ is fixed by how the wave is reflected where the chain begins. The outgoing part, $\ee^{-\ii[n\theta+\chi(\theta)+t\cos\theta]}$, has a stationary phase at the site $n=t\sin\theta-\chi'(\theta)$. The shift $-\chi'(\theta)$ of the stationary point is as large as the constant. To obtain the constant from the shift one needs the phase of the reflection at every energy, for DSSYK in closed form, and control of the slow components at both band edges, where the group velocity vanishes and stationary phase fails.

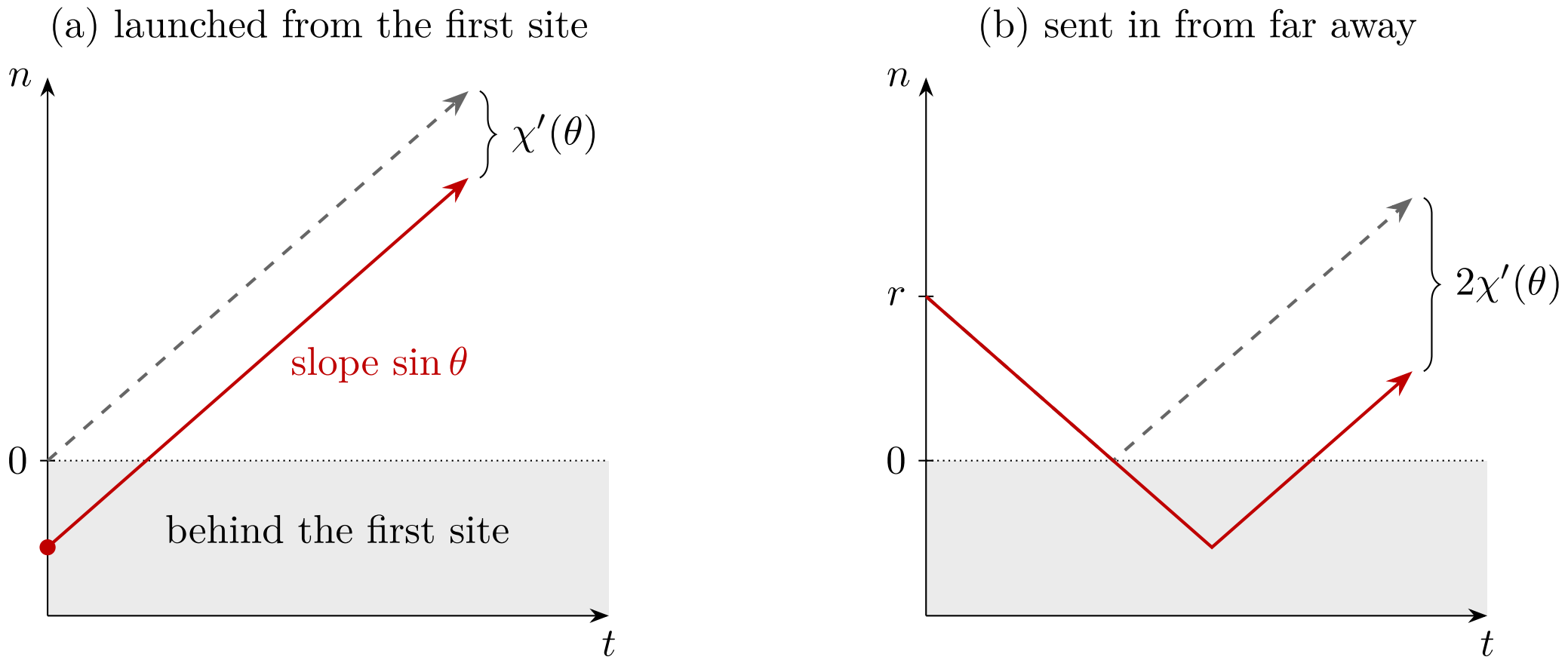
\begin{figure}[t]
\centering
\begin{tikzpicture}[x=0.82cm,y=0.80cm,>=Stealth,every node/.style={font=\small}]
\fill[black!8] (0,-1.7) rectangle (6.0,0);
\draw[->] (0,-1.7) -- (0,4.2) node[left] {$n$};
\draw[->] (0,-1.7) -- (6.0,-1.7) node[below] {$t$};
\draw (-0.08,0) -- (0.08,0) node[left=3pt] {$0$};
\draw[densely dotted] (0,0) -- (6.0,0);
\draw[->,thick,dashed,black!60] (0,0) -- (4.5,4.05);
\draw[->,thick,red!75!black] (0,-0.95) -- (4.5,3.10);
\fill[red!75!black] (0,-0.95) circle (2pt);
\draw[decorate,decoration={brace,amplitude=4pt,mirror}] (4.62,3.10) -- (4.62,4.05) node[midway,right=4pt] {$\chi'(\theta)$};
\node[red!75!black] at (3.55,1.05) {slope $\sin\theta$};
\node at (3.1,-0.75) {behind the first site};
\node at (2.9,4.75) {(a) launched from the first site};
\begin{scope}[xshift=7.7cm]
\fill[black!8] (0,-1.7) rectangle (6.0,0);
\draw[->] (0,-1.7) -- (0,4.2) node[left] {$n$};
\draw[->] (0,-1.7) -- (6.0,-1.7) node[below] {$t$};
\draw (-0.08,0) -- (0.08,0) node[left=3pt] {$0$};
\draw[densely dotted] (0,0) -- (6.0,0);
\draw (-0.08,1.8) -- (0.08,1.8) node[left=3pt] {$r$};
\draw[->,thick,dashed,black!60] (0,1.8) -- (2.0,0) -- (5.2,2.88);
\draw[->,thick,red!75!black] (0,1.8) -- (3.056,-0.95) -- (5.2,0.98);
\draw[decorate,decoration={brace,amplitude=4pt,mirror}] (5.32,0.98) -- (5.32,2.88) node[midway,right=4pt] {$2\chi'(\theta)$};
\node at (2.9,4.75) {(b) sent in from far away};
\end{scope}
\end{tikzpicture}
\caption{Emission against reflection on a Krylov chain, for one energy component $\cos\theta$. The sketch takes $\chi'(\theta)>0$, and the dashed paths are free motion, turned around by a mirror at the first site in (b). (a) At late times a state launched from the first site (solid, continued back to $t=0$) travels as if launched from a point the distance $\chi'(\theta)$ behind that site. This distance is the lag. (b) A packet sent in from a distant site $r$ is turned around at the same point and lags by $2\chi'(\theta)$ on the way back, the distance that belongs to the Eisenbud--Wigner--Smith delay of a reflection. The late-time constant $\Delta$ is minus the lag of emission averaged over the energies of the state.}
\label{fig:wall}
\end{figure}

The shift comes from the stretch near the first site, where the hoppings still change. This stretch acts as a \emph{soft wall}. A reflected packet passes through this stretch twice, on the way in and on the way out, and a state launched from the first site passes through the stretch once. Each component of a launched state therefore lags behind free motion by the distance $\chi'(\theta)$, the \emph{lag} of an emission (figure~\ref{fig:wall}). A reflected packet lags by twice this distance, the displacement that belongs to the \emph{Eisenbud--Wigner--Smith time delay}, the derivative of the reflection phase with respect to the energy \cite{Wigner1955,Smith1960}. The same factor of two separates the scattering of an electron by an ion from photoemission, in which the electron leaves the atom once \cite{PNB2015}. The constant is minus the average lag,
\begin{equation}\label{eq:introdelta}
\Delta=-\int_0^\pi\chi'(\theta)\,f(\theta)\,\dd\theta ,
\end{equation}
with the same density $f(\theta)$ as in the velocity $v$. We prove this formula for every state whose energy distribution behaves near the band edges as a power $\alpha_\pm\ge-\tfrac12$ of the distance to the edge, may vanish as a power at isolated energies inside the band, and is otherwise positive and analytic (proposition~\ref{prop:lag}).

The lag can be found in four ways, each of them exact (section~\ref{sec:lag}).
\begin{enumerate}
\item \emph{Image source.} Far along the chain the wave equals the wave that a source behind the first site sends out on an infinite chain without a wall. With the weights $w_k$ of the source on the sites $-k$, $\sum_kw_k=1$, the average lag is the mean distance of the source, $-\Delta=\sum_kk\,w_k$. On the uniform chain the source is the pair of the method of images, $w_0=w_2=\tfrac12$, and $\Delta=-1$. The source describes all energies at once, the slow components included.
\item \emph{Dispersion relation.} The energy distribution alone fixes the lag at every energy, as in the Kramers--Kronig relations. With $\tfrac12\ln f=\sum_{m\ge0}c_m\cos m\theta$ the lag is $\chi'(\theta)=\sum_{m\ge1}m\,c_m\cos m\theta$. A band edge, a missing energy and a smooth weight therefore each add a lag of their own, and the evolution need not be computed.
\item \emph{Count of states.} At each energy the lag is the number of states that the wall adds to the count on an infinite chain, as in Friedel's sum rule for the charge around an impurity. The first $n+1$ sites hold $n+\tfrac12+\chi'(\theta)$ states per unit of $\theta/\pi$, up to an oscillating term.
\item \emph{Force of the wall.} The wall pushes the state away from the start of the chain. The time integral of the acceleration is the velocity, $v=\int_0^\infty\ddot K\,\dd t$, and the first moment of the acceleration is the lag, $-\Delta=\int_0^\infty t\,\ddot K\,\dd t$.
\end{enumerate}
The image source also bounds the constant. A state of the class above never runs ahead of free motion at late times on its own chain, $\Delta\le0$, and at a prescribed velocity the lag has a definite lower bound, which suitable walls approach and which grows without limit for the slowest and for the fastest states. States that a wall binds in part lie outside this class. The bound part stays behind, the rest leaves earlier, and the constant can become positive (section~\ref{sec:bound}).

Complexity is often identified with length, and the constant puts the identification to a test. The complexity of a state is the position of the state on its own Krylov chain, while the length of a bridge is a position on the chain of a \emph{reference state}, from which the state of the bridge was prepared. In DSSYK the reference is the infinite-temperature state at every temperature \cite{HPS2025}. We derive relations between the two position operators that hold at every time (section~\ref{sec:prep}). When a state $Q(H)\ket\psi$, prepared with a real function $Q$ of the energy, lacks isolated energies inside the band, at which $Q$ has simple zeros, each of these energies puts the complexity one site behind the position on the reference chain at late times, wherever in the band the energy lies. For a thermal state, $\ket\beta\propto\ee^{-\beta H/2}\ket\psi$, the two positions grow at the same rate, and at late times they differ by
\begin{equation}\label{eq:introshift}
\Delta_\beta-\Dbar_\beta=\frac\beta2\,\avg H_\beta ,
\end{equation}
where $\Delta_\beta$ is the constant of the complexity, $\Dbar_\beta$ the constant of the position on the reference chain and $\avg H_\beta$ the mean energy, measured from the centre of the band. In DSSYK the mean energy of a thermal state is negative, so the complexity is behind the position on the reference chain, and the shift survives the classical limit. In the limit of Jackiw--Teitelboim (JT) gravity \cite{Jackiw1985,Teitelboim1983}, the two-dimensional gravity dual to the SYK model at low energies \cite{MSY2016}, even the power of the time differs. The energies then have no upper edge, the hoppings of the state's own chain never level off, and the complexity of the thermofield double is known to grow quadratically (section~\ref{sec:own}), while the length grows linearly. A statement that equates complexity with length therefore has to name the reference state.

In DSSYK the function that describes the wall is an infinite product in $q$, and the phase of this product is, up to a term linear in $\theta$, the phase of a \emph{$q$-Gamma function}, $\Gamma_q(x)=(1-q)^{1-x}\prod_{k\ge0}(1-q^{k+1})/(1-q^{k+x})$, which becomes Euler's Gamma function as $q\to1$. With $\psi_q=\Gamma_q'/\Gamma_q$ the constant at the energy $\cos\theta$ is
\begin{equation}\label{eq:introdssyk}
\Delta(\theta)=-\chi'(\theta)=-\frac2\lambda\Big[\Rea\psi_q\!\Big(-\frac{2\ii\theta}\lambda\Big)+\ln(1-q)\Big],
\end{equation}
and $\lambda$ times the average of $\Delta(\theta)$ over the energies of the state is the late-time constant of the wormhole length, at every coupling and every temperature (section~\ref{sec:dssyk}). The formula contains the five loops known at infinite temperature, the one-loop length at finite temperature and every further loop. The classical part of the constant has a direct origin. In the classical limit the bridge starts at its minimal length $\ell_{\min}$, where the hopping has not yet saturated, and grows as $\ell_{\min}+2\ln\cosh(\tfrac12\lambda t\sin\theta)$. The accelerating bridge falls behind uniform motion by the length $2\ln2$, at every energy and at every temperature that is held fixed in this limit, and the constant of the length is $\ell_{\min}-2\ln2$. At low energies DSSYK reduces to JT gravity, where the wave function $\varphi(\ell)$ of the renormalized length $\ell=\lambda n+2\ln\lambda$ obeys $-\varphi''+\ee^{-\ell}\varphi=s^2\varphi$, with $s^2$ proportional to the energy above the edge. The length moves like a particle that meets an exponential wall, the problem known as \emph{Liouville quantum mechanics}. The lag is then $2\Rea\psi(2\ii s)$, with $\psi=\Gamma'/\Gamma$ the digamma function. The classical picture fails for a bridge so cold that its initial length is itself a quantum quantity. Such a bridge falls behind by an amount that grows on cooling and equals, to leading order, the whole initial length.

The same phase tells what an object in the bridge does to the constant. An \emph{end-of-the-world brane}, a boundary of the two-dimensional geometry, moves the energies of the state towards the band edges and raises the constant at infinite temperature, and a strong brane binds the bridge with a probability that we give in closed form. To leading order in $\lambda$ a light particle in the bridge holds back the complexity of the one-particle state by the distance that free motion covers in one \emph{scrambling time}, the time in which a small perturbation grows to order one. With $h$ the conformal dimension, or weight, of the operator that creates the particle, held fixed as $\lambda\to0$, the added lag is $\tfrac1\lambda\big[\ln\tfrac1\lambda-\psi(2h)\big]$. The known classical delay (section~\ref{sec:matter}) has $\ln2h$ in the place of $\psi(2h)$, and the difference is the quantum correction.

Does the loop expansion of gravity determine the constant, and for how long does a finite system show the constant? Section~\ref{sec:robust} answers these two questions. The loop expansion diverges, and for a bridge that is a quantum object from the beginning even the best partial sum misses the constant by an amount of order one. The whole series nevertheless contains the constant. The mean of the two Borel sums of the series, whose integrals pass above and below the singularities on the positive axis, is exact, apart from exponentially small terms that appear at low temperature and vanish in the limit of JT gravity. In the microscopic model a state corresponds to an operator, a sum of products of fermions, and the chord number is the \emph{size} of the operator, the mean number of fermions in these products divided by $p$. In the limit of many fermions, and with probability tending to one, the size in a single sample of SYK with Gaussian couplings follows the chord chain during a time that grows as a small power of $N$.

The paper goes as follows. Section~\ref{sec:lag} derives the four forms of the lag, the least lag at a given velocity and the fluctuations of the position. Section~\ref{sec:prep} relates the positions on two chains, for states with missing energies, thermal states and states that are bound in part. Section~\ref{sec:dssyk} applies both to the wormhole of double-scaled SYK, first at infinite and at finite temperature, then in the limit of JT gravity, and finally with a brane or a particle in the bridge. Section~\ref{sec:robust} treats the loop expansion and finite systems, and section~\ref{sec:discussion} discusses the results and lists open problems. The appendices contain the proofs, the computations for DSSYK, the Borel sums and the estimates for finite systems, and appendix~\ref{app:numerics} describes the numerical methods. The second part of this work treats states whose lag is large or increases without limit, such as an operator in a chaotic system and a particle released in a two-dimensional crystal, and the quadratic growth of complexity in JT gravity, where there is no uniform motion to lag behind.

\section{The late-time constant as the lag of an emission}\label{sec:lag}

The constant $\Delta$ is decided where the chain begins, since far along the chain every state moves freely. The start of the chain acts as a wall. By the wall we mean the first site together with the stretch of the chain on which the hoppings and the on-site energies still change. This section finds how the wall acts on a departing state, first on the uniform chain, where every step is explicit, and then on the chain of a general Hamiltonian and a general initial state, for which we derive four exact expressions for $\Delta$. The last two subsections draw the consequences, first for the size of the constant and then for the fluctuations of the position. A reader who wants to reach the wormhole of section~\ref{sec:dssyk} first needs proposition~\ref{prop:lag}, the dispersion relation~\eqref{eq:dispersion} and section~\ref{sec:cooling}. The conditions of each result stand beside the result, and the proofs are in appendices~\ref{app:lag} and~\ref{app:edges}.

\subsection{Standing waves and the wall}\label{sec:chain}\label{sec:wall}

We first follow a single energy and find the site from which the outgoing wave of this energy appears to have started.

\paragraph{The uniform chain.}
The simplest chain has no on-site energies and the hopping $\tfrac12$ on every link, $H=\tfrac12\sum_{n\ge0}\big(\ket{n+1}\bra n+\ket n\bra{n+1}\big)$, and the initial state is $\ket0$. The states of energy $\cos\theta$ are the standing waves $\ket\theta=\sqrt{2/\pi}\,\sum_n\sin((n+1)\theta)\ket n$ with group velocity $\sin\theta$, and the state $\ket0$ contains the angle $\theta$ with the probability density $f(\theta)=|\avg{\theta|0}|^2=\tfrac2\pi\sin^2\theta$. The waves vanish one site before the first site, so the start of the chain acts as a mirror at $n=-1$. On an infinite chain with the same hopping the amplitude for a displacement by $k$ sites is $(-\ii)^kJ_k(t)$, with the Bessel function $J_k$. The half chain has the amplitude
\begin{equation}\label{eq:uniformamp}
\bra n\ee^{-\ii Ht}\ket0=\frac2\pi\int_0^\pi\ee^{-\ii t\cos\theta}\sin\big((n+1)\theta\big)\sin\theta\,\dd\theta=(-\ii)^nJ_n(t)-(-\ii)^{n+2}J_{n+2}(t),
\end{equation}
the wave of two sources of opposite sign on the infinite chain, at the site $0$ and at the mirror image $-2$. At each angle the two outgoing waves add up to one wave that starts halfway between the sources, $\ee^{-\ii n\theta}-\ee^{-\ii(n+2)\theta}=2\ii\sin\theta\,\ee^{-\ii(n+1)\theta}$. The wave thus starts one site behind the point of release, and $K(t)=vt-1+o(1)$ with the mean group velocity $v=\int_0^\pi\sin\theta\,f(\theta)\,\dd\theta=\tfrac8{3\pi}$. On a general chain the wall is softer, and the image source is spread over several sites.

\paragraph{A general chain.}
Let the energy distribution of $\ket\psi$ fill the interval $[E_c-E_w,E_c+E_w]$. We measure energies by $x=(E-E_c)/E_w\in[-1,1]$ and time in units of $1/E_w$.\footnote{Restoring physical units multiplies the velocity by $E_w$ and leaves the constant unchanged. In functions of the Hamiltonian, such as the polynomials $p_n(H)$ below, $H$ stands for $(H-E_c)/E_w$. A product such as $\beta H$, with $\beta$ an inverse temperature, does not depend on the units as long as $H$ is measured from $E_c$.} The Krylov states are $\ket{K_n}=p_n(H)\ket\psi$ with the orthonormal polynomials $p_n$ of the energy distribution, which start from $p_0=1$ and satisfy
\begin{equation}\label{eq:recurrence}
x\,p_n(x)=b_{n+1}\,p_{n+1}(x)+a_n\,p_n(x)+b_n\,p_{n-1}(x),\qquad b_0=0.
\end{equation}
The Lanczos coefficients $a_n=\bra{K_n}H\ket{K_n}$ and $b_{n+1}=\bra{K_{n+1}}H\ket{K_n}$ are the on-site energies and the hopping amplitudes of the chain. With $x=\cos\theta$ and $f(\theta)$ the probability density of the angle on $0<\theta<\pi$, extended to an even function on $(-\pi,\pi]$, the amplitudes $\phi_n(t)=\bra{K_n}\ee^{-\ii Ht}\ket\psi$ and the spread complexity are
\begin{equation}\label{eq:amplitudes}
\phi_n(t)=\int_0^\pi\ee^{-\ii t\cos\theta}\,p_n(\cos\theta)\,f(\theta)\,\dd\theta,\qquad K(t)=\sum_{n\ge0}n\,|\phi_n(t)|^2 .
\end{equation}
Averages over the state are written $\avg{\,\cdot\,}=\int_0^\pi(\,\cdot\,)f(\theta)\,\dd\theta$. When the energies fill the band, $a_n\to0$ and $b_n\to\tfrac12$, so far along the chain the state moves with the group velocity $\sin\theta$ at each energy, and $v=\avg{\sin\theta}$.

The wall is encoded in a single function $D(z)$ of a complex variable, the \emph{emission amplitude}. On the unit circle $D(\ee^{\ii\theta})=\sqrt{f(\theta)}\,\ee^{\ii\chi(\theta)}$, so the modulus is given by the energy distribution, and inside the circle $D$ is analytic and has no zeros. With $D(0)>0$ the emission amplitude is
\begin{equation}\label{eq:D}
D(z)=\exp\Big\{\frac1{4\pi}\int_{-\pi}^{\pi}\frac{\ee^{\ii\theta'}+z}{\ee^{\ii\theta'}-z}\,\ln f(\theta')\,\dd\theta'\Big\}.
\end{equation}
The phase $\chi(\theta)$ carries the effect of the wall on the late-time position. The Kramers--Kronig relation between the logarithm of the modulus and the phase of such a function makes $\chi$ the Hilbert transform of $\tfrac12\ln f$, an odd function of $\theta$. A term $\cos m\theta$ of $\tfrac12\ln f$ becomes $\sin m\theta$ in $\chi$. In the theory of orthogonal polynomials $D$ is the \emph{\Szego{} function} of the density \cite{Szego1939}, and in scattering theory $D$ is, up to normalization, $1-z^2$ divided by the \emph{Jost function}, which encodes the reflection off the start of the chain. Far along the chain the wave function of energy $\cos\theta$ becomes the standing wave
\begin{equation}\label{eq:szego}
p_n(\cos\theta)\,\sqrt{f(\theta)}\simeq\sqrt{\tfrac2\pi}\,\cos\big(n\theta+\chi(\theta)\big).
\end{equation}
The phase of $D$ appears in the wave because the function $z^nD(z)$ contains only the powers $z^n$ and higher. The real part of this function on the circle, $\sqrt f\cos(n\theta+\chi)$, is orthogonal to every polynomial in $\cos\theta$ of degree below $n$,
\begin{equation}\label{eq:orth}
\int_0^\pi\cos^j\!\theta\;\sqrt f\cos(n\theta+\chi)\,\dd\theta=\frac12\int_{-\pi}^\pi\cos^j\!\theta\;\ee^{\ii n\theta}D(\ee^{\ii\theta})\,\dd\theta=0\qquad(j<n).
\end{equation}
The product $p_nf$ is orthogonal to the same polynomials, which defines $p_n$, and far along the chain the two functions agree up to normalization.
For the uniform chain $D=(1-z^2)/\sqrt{2\pi}$ and $\chi=\theta-\tfrac\pi2$, which is the wave with a node at $n=-1$.

\paragraph{Emission and reflection.}
The standing wave is made of an outgoing wave $\ee^{-\ii(n\theta+\chi)}$ and an incoming wave $\ee^{\ii(n\theta+\chi)}$, since $\ee^{-\ii n\theta}$ moves towards larger $n$ when $x=\cos\theta$ and the time dependence is $\ee^{-\ii xt}$. The outgoing wave contributes $(2\pi)^{-1/2}\int_0^\pi\sqrt f\,\ee^{-\ii(t\cos\theta+n\theta+\chi)}\,\dd\theta$ to the amplitude~\eqref{eq:amplitudes}, and the phase is stationary where $t\sin\theta-n-\chi'(\theta)=0$. A component of energy $\cos\theta$ launched from the first site therefore moves along $n=t\sin\theta-\chi'(\theta)$, as if released at $t=0$ from the point $n=-\chi'(\theta)$. The lag $\chi'(\theta)$ is a distance, and the lag divided by the velocity $\sin\theta$ is the \emph{emission delay} of the chain at this energy. A positive lag means that the state is behind free motion. The constant $\Delta$ is minus the mean lag, so a larger lag means a lower constant. For a state launched from a distant site $r$ the amplitude $\int_0^\pi\ee^{-\ii t\cos\theta}\,p_n\,p_r\,f\,\dd\theta$ contains the product of the standing waves at the two sites,
\begin{equation}\label{eq:reflection}
2\cos(r\theta+\chi)\cos(n\theta+\chi)=\cos\big((n-r)\theta\big)+\cos\big((n+r)\theta+2\chi\big).
\end{equation}
The first term is the part that leaves $r$ outward. The second term is the part that has turned around at the wall. This part carries twice the phase and moves along $n=t\sin\theta-r-2\chi'(\theta)$. With the reflection amplitude $S=\ee^{-2\ii\chi}$ the lag of the reflected part, divided by the velocity, is the Eisenbud--Wigner--Smith time delay $-\ii\,\dd\ln S/\dd x=2\chi'/\sin\theta$ \cite{Wigner1955,Smith1960}. A state launched from the first site crosses the wall only once, on the way out, and lags by half as much.\footnote{The factor of two does not depend on the reference. Measured against the uniform chain, whose phase is $\theta-\tfrac\pi2$, the lags of emission and reflection are $\chi'-1$ and $2(\chi'-1)$.}

\paragraph{A kicked rotor.}
An exactly solvable example shows what the lag means. Take a particle on the sphere $S^d$, prepared in its spherically symmetric state $\ket0$, and kick the particle with the potential $\cos\theta$, where $\theta$ is the polar angle. A kick of strength $t$ produces the state $\ee^{-\ii t\cos\theta}\ket0$, so the potential plays the role of the Hamiltonian. The potential couples each \emph{zonal harmonic} $\ket n$, the axially symmetric wave function of angular momentum $n$, to its neighbours, $\cos\theta\,\ket n=b_{n+1}\ket{n+1}+b_n\ket{n-1}$ with $b_n^2=n(n+d-2)/[(2n+d-1)(2n+d-3)]$. The Krylov chain of the symmetric state is therefore the tower of angular momenta, the density $f\propto\sin^{d-1}\theta$ is the area of the sphere per unit of the angle, and $K(t)$ is the mean angular momentum after the kick. A classical particle at the polar angle $\theta$ receives the angular momentum $t\sin\theta$. In quantum mechanics the squared angular momentum is $n(n+d-1)=\big(n+\tfrac{d-1}2\big)^2-\big(\tfrac{d-1}2\big)^2$, and the classical angular momentum corresponds to $n+\tfrac{d-1}2$, which is Langer's correction \cite{Langer1937}. Every component therefore lags by the same amount, $n=t\sin\theta-\tfrac{d-1}2$, and the late-time constant is $\Delta=-\tfrac{d-1}2$, in agreement with the exact amplitudes \cite{MY2022}. On the sphere $S^3$ every $b_n$ is $\tfrac12$, and the lag is one site, as found above. On the circle, $d=1$, the lag vanishes, because the kicked state spreads symmetrically to both signs of the angular momentum and meets no wall.\footnote{The densities $f\propto\sin^{d-1}\theta$ are the symmetric Jacobi densities, and the chain exists for every real $d>0$. An exact sum rule, valid at every time, is consistent with the shift (appendix~\ref{app:sumrule}).}

A polar molecule receives such a kick from a short pulse of an electric field \cite{MH2001,MC2026b}. A molecule that starts with its whole angular momentum $m$ along the field, in the state $\propto\sin^m\!\theta\,\ee^{\ii m\varphi}$, has $f\propto\sin^{2m+1}\theta$ and moves on the chain of the sphere with $d=2m+2$. The lag $m+\tfrac12$ is the angular momentum of the molecule before the pulse, with Langer's correction.

\subsection{The late-time constant of a general chain}\label{sec:statement}\label{sec:filtered}

\begin{figure}[t]
\centering
\includegraphics[width=0.97\textwidth]{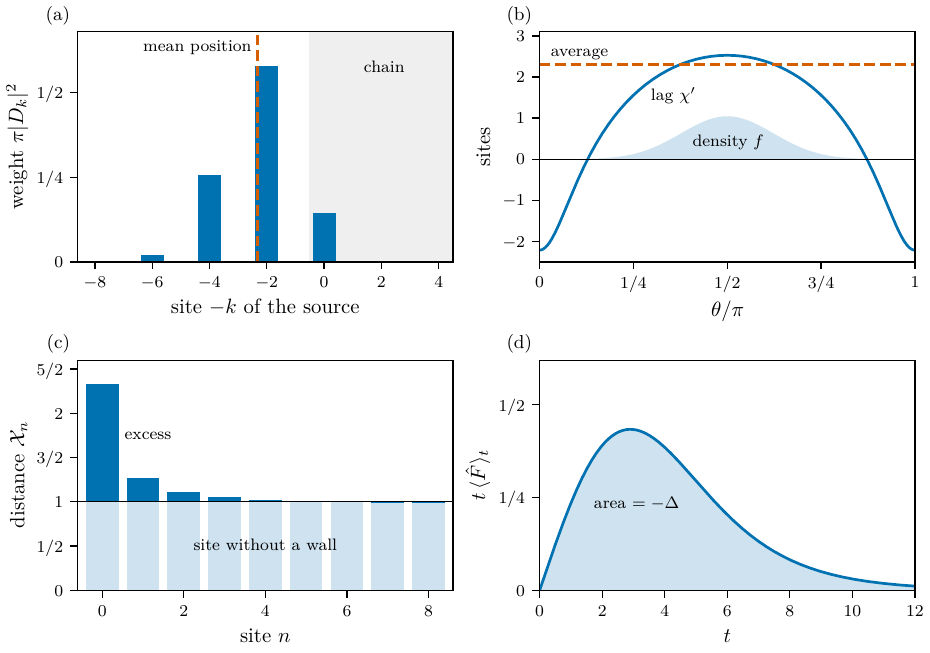}
\caption{The same lag found in four ways, for the chain $a_n=0$, $b_n^2=\tfrac14(1-2^{-n})$ of double-scaled SYK at $q=\tfrac12$. (a) The image source. Bars are the weights $w_k=\pi|D_k|^2$ of the source on the sites $-k$, with $D_k$ the coefficient of $z^k$ in $D(z)$, and the shaded region is the chain beyond its first site. The mean position of the source (dashed) is $\Delta=-2.3107$. (b) The dispersion relation~\eqref{eq:dispersion}. The lag $\chi'(\theta)$ at each energy (line), averaged over the density $f$ of the state (shaded), is $2.3107$ sites (dashed). Components near the band edges run ahead but have a small weight in the state. (c) The count of sites. A site far from the wall contributes one to the distances $\mathcal X_n$ of equation~\eqref{eq:friedel-exact}, and the excess of all sites plus $\tfrac12$ is the lag. (d) The force of the wall~\eqref{eq:force}. The area under the mean force times the time is the lag, equation~\eqref{eq:moments}. The four numbers were computed separately, from a series, two integrals over the energy and an evolution in time, and agree within $2\times10^{-7}$.}
\label{fig:fourways}
\end{figure}

The argument above treats each energy separately and fails at the band edges, where the velocity vanishes and slow components pile up near the wall. Four exact relations replace the argument, the mean distance of an image source, equation~\eqref{eq:imagelag}, the dispersion relation~\eqref{eq:dispersion}, the count of sites and of states, equations~\eqref{eq:count} and~\eqref{eq:friedel}, and the force of the wall, equation~\eqref{eq:force}. No particular Hamiltonian is assumed. The Hamiltonian and the initial state enter only through the energy distribution of the state, which fixes the chain, and the relations hold for all distributions of the form~\eqref{eq:class} below, with the walls named beside equation~\eqref{eq:friedel} for the count of states. Figure~\ref{fig:fourways} takes the chain of double-scaled SYK as an example, for which all four relations give the same lag.

A state can be followed on two kinds of chain, and the notation keeps the two chains apart throughout the paper. On the state's own Krylov chain the mean position is the spread complexity $K$ and the late-time constant is $\Delta$. On the Krylov chain of a reference state, from which the evolving state was prepared, the mean position is $\nbar$ and the constant is $\Dbar$. A subscript names the preparation.

\paragraph{The image source.}
Let $Q$ be a real function of the energy, normalized so that $\avg{Q^2}=1$, and let $Q(H)\ket\psi$ be the state that evolves. For $Q=1$ the evolving state is $\ket\psi$ itself, and $Q\propto\ee^{-\beta H/2}$ prepares a thermal state. Far from the wall the evolving state cannot be told apart from a wave on an infinite uniform chain that a source at and behind the first site has sent out (figure~\ref{fig:fourways}(a)). This wave, the \emph{image wave}, consists of the overlaps of the evolving state with the standing waves. We represent a state $G(H)\ket\psi$ by the function $G(\cos\theta)\sqrt{f(\theta)}$ on $0<\theta<\pi$, so that the site $\ket{K_n}$ is $p_n\sqrt f$ and the standing waves are $\ket{\chi_m}=\sqrt{2/\pi}\,\cos(m\theta+\chi)$. Since $\sqrt f\cos(m\theta+\chi)$ is the real part of $z^mD(z)$ on the circle, the overlaps are the Fourier coefficients of one function,
\begin{equation}\label{eq:G}
\begin{gathered}
\phi^{\rm im}_m(t)=\bra{\chi_m}\ee^{-\ii Ht}Q(H)\ket\psi=\frac1{\sqrt{2\pi}}\int_{-\pi}^\pi\ee^{\ii m\theta}\,\Psi_t(\theta)\,\dd\theta ,\\
\Psi_t(\theta)=\ee^{-\ii t\cos\theta}\,Q(\cos\theta)\,D(\ee^{\ii\theta}) .
\end{gathered}
\end{equation}
By equation~\eqref{eq:orth} the standing wave $m$ has no overlap with the first $m$ sites of the chain, $\avg{K_j|\chi_m}=0$ for $j<m$. For $Q=1$ we expand $D(z)=\sum_{k\ge0}D_kz^k$, with $\pi\sum_k|D_k|^2=1$, and $\ee^{-\ii t\cos\theta}=\sum_l(-\ii)^lJ_l(t)\,\ee^{\ii l\theta}$, and find
\begin{equation}\label{eq:image}
\phi^{\rm im}_m(t)=\sqrt{2\pi}\,\sum_{k\ge0}D_k\,(-\ii)^{m+k}J_{m+k}(t) .
\end{equation}
Since $(-\ii)^mJ_m(t)$ is the amplitude at site $m$ of a wave launched from site $0$ of an infinite uniform chain, $\phi^{\rm im}$ is $\sqrt2$ times the wave of a source on that chain with the amplitude $\sqrt\pi\,D_k$ on the site $-k$. This source is the image source of the introduction, with the weights $w_k=\pi|D_k|^2$. The factor $\sqrt2$ makes up for the half of the wave that runs to the left. For the uniform chain, $D\propto1-z^2$, the image source is the pair of sources of section~\ref{sec:chain}.

The mean position of the image wave has an exact form. In equation~\eqref{eq:G} the factor $m$ acts on $\Psi_t$ as $\ii\partial_\theta$, and $\Psi_t$ has the phase $\chi-t\cos\theta$. By Parseval's theorem
\begin{equation}\label{eq:allm}
\sum_{m\in\mathbb Z}m\,|\phi^{\rm im}_m|^2=\int_{-\pi}^\pi\Psi_t^*\,\ii\partial_\theta\Psi_t\,\dd\theta=-\int_{-\pi}^\pi\big(t\sin\theta+\chi'\big)\,Q^2f\,\dd\theta=-2\avg{\chi'}_Q
\end{equation}
at every time, since the term with $\sin\theta$ is odd. The number $\tfrac12(|m|+m)$ is $m$ for positive and zero for negative $m$, and therefore
\begin{equation}\label{eq:imagelag}
\sum_{m\ge1}m\,|\phi^{\rm im}_m(t)|^2=\frac12\sum_{m\in\mathbb Z}|m|\,|\phi^{\rm im}_m(t)|^2-\avg{\chi'}_Q ,
\end{equation}
where $\avg{\,\cdot\,}_Q$ is the average in the density $f_Q=Q^2f$. The lag enters exactly and does not change in time. The first term on the right carries the motion and grows as $v_Qt$ with $v_Q=\avg{\sin\theta}_Q$. At late times the component at the angle $\theta$ sits near the position $t\sin\theta$, so the sign of the position is the sign of the velocity, except for the slow components near the band edges, whose share vanishes. At $t=0$ and $Q=1$ the left side vanishes, since $\phi^{\rm im}_{-k}(0)=\sqrt{2\pi}\,D_k$ and $D$ contains no negative power of $z$. The lag $\avg{\chi'}=\pi\sum_kk\,|D_k|^2$ is therefore the mean distance of the image source. What remains is to pass from the image wave to the chain.

\paragraph{From the image wave to the chain.} The passage to the chain holds for a wide class of walls. Let the energy distribution have the density
\begin{equation}\label{eq:class}
f(\theta)=|1-\ee^{\ii\theta}|^{2\alpha_++1}\,|1+\ee^{\ii\theta}|^{2\alpha_-+1}\,\prod_j|\cos\theta-\xi_j|^{2\gamma_j}\;\ee^{V(\cos\theta)}
\end{equation}
with $\alpha_\pm\ge-\tfrac12$, finitely many distinct $\xi_j\in(-1,1)$ with $\gamma_j>0$, and $V$ real and analytic on the band. The exponents $\alpha_\pm$ are the powers of $1\mp x$ in the density $f_x(x)=f(\theta)/\sin\theta$ of the energy at the upper and the lower band edge. At the energies $\xi_j$ inside the band, which we call \emph{nodes}, the density vanishes. The exponents decide how far the wall reaches. With square-root edges, $\alpha_\pm=\tfrac12$, and without nodes the Lanczos coefficients converge exponentially, $|a_n|+|b_n-\tfrac12|\le C\ee^{-n/n_{\rm w}}$ with a finite range $n_{\rm w}$, and the chain has neither bound states, which would sit outside the band, nor \emph{threshold resonances}, solutions at the band edges that stay bounded along the chain. Conversely, exponential convergence without bound states and threshold resonances implies a density of this form \cite{DS2006b}. We call a wall with exponentially converging coefficients \emph{short-ranged}. The wall of double-scaled SYK is of this kind. Unless bound states or threshold resonances are mentioned, a short-range wall has neither. The exponent $-\tfrac12$ belongs to an edge with a threshold resonance. With any edge exponent other than $\pm\tfrac12$ the coefficients approach their limits as $1/n^2$ \cite{KMVV2004}, as for the rotors, and with nodes the coefficients oscillate around the limits with an amplitude of order $1/n$ \cite{Vanlessen2003}.

\begin{proposition}[Late-time lag]\label{prop:lag}
Let the energy distribution of $\ket\psi$ have the density~\eqref{eq:class}. Then, as $t\to\infty$, the following hold.
\begin{enumerate}[label=(\alph*)]
\item The spread complexity is $K(t)=vt+\Delta+o(1)$ with $v=\avg{\sin\theta}$ and $\Delta=-\avg{\chi'}$.
\item Far from the wall the amplitude $\phi_n(t)$ is the image wave $\phi^{\rm im}_n(t)$, up to a difference that vanishes as $n\to\infty$ uniformly in time, and the lag is the mean distance of the image source behind the first site,
\begin{equation}\label{eq:dirichlet}
\Delta=-\sum_{k\ge1}k\;\pi|D_k|^2\le0,
\end{equation}
with equality only for a site in an infinite uniform chain, $f=\tfrac1\pi$.
\item Let $Q$ be real, bounded and continuous, and let $Q^2f$ be again of the form~\eqref{eq:class}. The prepared state $Q(H)\ket\psi$, followed on the Krylov chain of $\ket\psi$, has the mean position $v_Qt+\Dbar_Q+o(1)$ with $\Dbar_Q=-\avg{\chi'}_Q$, where $\chi$ is the phase of the reference chain.
\end{enumerate}
\end{proposition}

At late times each energy therefore moves along a straight ray, $n=t\sin\theta-\chi'(\theta)$, delayed by the wall. For a short-range wall the standing wave $\ket{\chi_n}$ differs from the site $\ket{K_n}$ by an amount that falls off exponentially with $n$, so at late times the position on the chain has the moments of the image wave. Appendix~\ref{app:lag} contains the proof, first for short-range walls and then for the full class. Softer edges and nodes need a closer control of the slow components. In these cases the image source bounds the position from below, and the concavity of the complexity, equation~\eqref{eq:variational}, gives the bound from above. Part (c) separates two roles that coincide for the state $\ket\psi$ itself. The chain on which the position is measured fixes the lag at each energy, and the state fixes the weight of each energy.

\paragraph{The dispersion relation.}
The second relation computes the lag from the energy distribution. The modulus and the phase of the emission amplitude belong to one analytic function, so each determines the other. With $\tfrac12\ln f=\sum_{m\ge0}c_m\cos m\theta$ the exponent in equation~\eqref{eq:D} is $\ln D(z)=\sum_mc_mz^m$. The logarithm is single-valued in the unit disk, because $D$ has no zeros there, and we take the branch that is real at $z=0$. The imaginary part on the circle is the phase $\chi=\sum_mc_m\sin m\theta$, so
\begin{equation}\label{eq:dispersion}
\begin{aligned}
\chi'(\theta)&=\sum_{m\ge1}m\,c_m\cos m\theta ,\\
\Dbar_Q&=-\frac1{32\pi}\iint_{-\pi}^{\pi}\frac{\big[f_Q(\theta)-f_Q(\theta')\big]\big[\ln f(\theta)-\ln f(\theta')\big]}{\sin^2\frac{\theta-\theta'}2}\,\dd\theta\,\dd\theta' .
\end{aligned}
\end{equation}
The second line follows from the first with $c_m=\frac1{2\pi}\int_{-\pi}^\pi\ln f(\theta')\cos m\theta'\,\dd\theta'$ for $m\ge1$ and with the sum $\sum_{m\ge1}m\cos mx=-1/[4\sin^2(x/2)]$, taken in the sense of Abel, with a factor $\ee^{-\epsilon m}$ that is removed after the summation. At a zero of the density the phase jumps, and the jump carries no weight in an average over $f_Q$. Two consequences are important below. \begin{enumerate} \item \emph{Factors of the distribution add their lags.} The formula is linear in $\ln f$. The factor $|1-\ee^{\ii\theta}|^{2\alpha+1}$ of an edge has the emission amplitude $(1-z)^{\alpha+1/2}$, equal to one at $z=0$, and the phase $\tfrac12(\alpha+\tfrac12)(\theta-\pi)$, and the factor of a node has the phase $\gamma_j\theta$ up to a jump. An edge with the exponent $\alpha$ thus adds $\tfrac12(\alpha+\tfrac12)$ and a node adds $\gamma_j$, each at every energy, and the smooth factor $\ee^V$ adds the lag $\chi_V'$ of its own phase, so
\begin{equation}\label{eq:lagrules}
\Delta=-\tfrac12(\alpha_++\alpha_-+1)-\sum_j\gamma_j-\avg{\chi_V'} .
\end{equation}
For the rotor on $S^d$, whose edges have $\alpha_\pm=\tfrac{d-2}2$, the sum gives $\Delta=-\tfrac{d-1}2$. \item \emph{State and chain enter differently.} In the double integral the state enters through $f_Q$ and the chain through $\ln f$. The constant on a reference chain is therefore linear in the energy distribution of the state, while the constant on the state's own chain depends on the logarithm of this distribution. \end{enumerate}

\paragraph{Counting sites.}
The third relation concerns blocks of sites. The first $B$ sites of a chain span the states that polynomials of $H$ of degree below $B$ create from the initial state. Let $P_B=\sum_{n<B}\ket{K_n}\bra{K_n}$ be the projection on this block. A state on the site $n$ lies outside exactly $n$ of the blocks with $B\ge1$, so the position operator is
\begin{equation}\label{eq:count}
\hat n=\sum_{n\ge0}n\,\ket{K_n}\bra{K_n}=\sum_{B\ge1}\big(1-P_B\big).
\end{equation}
The position is the number of blocks that the state has left. This count has three consequences. \begin{enumerate} \item \emph{Least error.} The probability to find the state outside the block $B$ is the smallest mean square error with which a polynomial of degree below $B$ in the energy reproduces the phase $\ee^{-\ii xt}$. This minimal property of the Krylov basis \cite{BCMW2022} gives
\begin{equation}\label{eq:variational}
K(t)=\sum_{B\ge1}\;\min_{\deg p<B}\,\int_0^\pi\big|\ee^{-\ii t\cos\theta}-p(\cos\theta)\big|^2f(\theta)\,\dd\theta .
\end{equation}
A minimum of expressions that are linear in $f$ is concave in $f$. The spread complexity and every positive moment of the position are thus concave functionals of the energy distribution, $K_f(t)\ge\sum_iw_iK_{f_i}(t)$ at every time for a mixture $f=\sum_iw_if_i$ with positive weights $w_i$ of sum one.

\item \emph{Two chains.} A preparation of the state changes the blocks, and equation~\eqref{eq:count} turns this change into an exact relation between the positions on the two chains (section~\ref{sec:prep}).

\item \emph{Count of states.} At a fixed energy the count is a count of states, as Friedel's sum rule counts the charge that gathers around an impurity. \end{enumerate} To derive the count of states, let the coefficients take their limiting values $a_n=0$ and $b_n=\tfrac12$ for all $n\ge n_1$, with $n_1\ge1$. The standing wave~\eqref{eq:szego} is then exact for $n\ge n_1-1$, and the \emph{Christoffel--Darboux formula} $\sum_{j\le n}p_j^2=b_{n+1}(p_{n+1}'p_n-p_n'p_{n+1})$, with the prime for $\dd/\dd x=-(\sin\theta)^{-1}\dd/\dd\theta$, gives
\begin{equation}\label{eq:friedel}
\pi f(\theta)\sum_{j=0}^np_j(\cos\theta)^2=n+\tfrac12+\chi'(\theta)+\frac{\sin\big[(2n+1)\theta+2\chi(\theta)\big]}{2\sin\theta} .
\end{equation}
The left side is the local density of states at the energy $\cos\theta$, per unit of $\theta/\pi$, summed over the first $n+1$ sites. The value $n+\tfrac12$ is the count for a site in an infinite chain, where there is no wall, and the lag is the number of states that the wall adds to this uniform count. For a short-range wall the relation holds up to an exponentially small error. Averaged over the state the oscillating term vanishes when the chain has neither bound states nor threshold resonances, because $z^{2n+2}D(z)^2/(z^2-1)$ is then analytic inside the unit disk, and
\begin{equation}\label{eq:friedel-exact}
\begin{gathered}
-\Delta=\pi\int_0^\pi f(\theta)^2\sum_{j<n_1}p_j(\cos\theta)^2\,\dd\theta-n_1+\tfrac12
=\tfrac12+\sum_{j<n_1}\big(\mathcal X_j-1\big),\\
\mathcal X_j=\int_0^\infty\big|\bra{K_j}(1-H^2)^{1/4}\,\ee^{-\ii Ht}\ket\psi\big|^2\,\dd t .
\end{gathered}
\end{equation}
The second form follows from Parseval's theorem in time, which gives $\mathcal X_j=\pi\int_0^\pi f^2p_j^2\,\dd\theta$. Since $(1-H^2)^{1/2}$ is the velocity $\sin\theta$, the number $\mathcal X_j$ is the distance that free motion covers during the time that the state spends on the site $j$. A site far from the wall contributes one, the $\tfrac12$ belongs to the uniform count in equation~\eqref{eq:friedel}, and the lag is what the start of the chain adds.

\paragraph{The force of the wall.}
The fourth relation is dynamical. In the Heisenberg picture the position operator obeys the equation of motion
\begin{equation}\label{eq:force}
\begin{gathered}
\frac{\dd^2\hat n}{\dd t^2}=\hat F,\\
\hat F=\sum_{n\ge0}\Big[2\big(b_{n+1}^2-b_n^2\big)\ket{K_n}\bra{K_n}
+b_{n+1}\big(a_{n+1}-a_n\big)\big(\ket{K_{n+1}}\bra{K_n}+\ket{K_n}\bra{K_{n+1}}\big)\Big]
\end{gathered}
\end{equation}
with $b_0=0$, an Ehrenfest theorem for the chain \cite{EJX2023}. The operator $\hat F$ is the force of the wall, which acts only where the Lanczos coefficients still change. A state released at the first site starts at rest, so $K(t)=\int_0^t(t-s)\avg{\hat F}_s\,\dd s$, where $\avg{\,\cdot\,}_s$ is the mean in the state at time $s$. The late-time velocity is therefore the total impulse of the force, and the late-time constant is minus the first moment of the force in time,
\begin{equation}\label{eq:moments}
v=\int_0^\infty\avg{\hat F}_t\,\dd t,\qquad\Delta=-\int_0^\infty t\,\avg{\hat F}_t\,\dd t.
\end{equation} The mean force falls off as $t^{-3}$ for a short-range wall. For other walls the second integral is defined with a factor $\ee^{-\epsilon t}$ that is removed after the integration. On the uniform chain the force is $\tfrac12$ on the first site and vanishes elsewhere, and equation~\eqref{eq:uniformamp} gives $\phi_0=J_0+J_2=2J_1(t)/t$. Hence $v=2\int_0^\infty J_1^2\,\dd t/t^2=\tfrac8{3\pi}$ and $\Delta=-2\int_0^\infty J_1^2\,\dd t/t=-1$. If the on-site energies vanish and the hoppings grow along the chain, the force is positive at all times. The velocity then increases monotonically to $v$, and $vt+\Delta<K(t)<vt$ at every $t>0$. In this case $-\Delta/v$ is the mean time at which the wall pushes, and the lag is the distance that free motion covers during this time of contact.

\subsection{The size of the constant}\label{sec:fixes}

\begin{figure}[t]
\centering
\includegraphics[width=\textwidth]{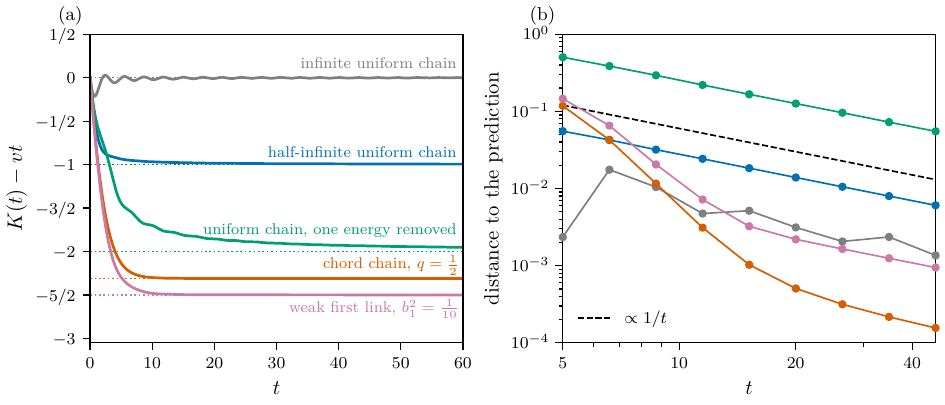}
\caption{The late-time constant as a property of the start of the chain. (a) $K(t)-vt$ for a site in an infinite uniform chain without a wall ($\Delta=0$), the first site of the half-infinite uniform chain ($\Delta=-1$), the same state after the energy $\xi=\tfrac3{10}$ has been removed (section~\ref{sec:prep}, $\Delta=-2$), the chord chain $b_n^2=\tfrac14(1-2^{-n})$ of double-scaled SYK at $q=\tfrac12$ ($\Delta$ from equation~\eqref{eq:c0}) and a uniform chain with the weaker first hopping $b_1^2=\tfrac1{10}$ ($\Delta=-\tfrac52$). Solid lines are exact time evolution, dotted lines the predictions. (b) Distance to the prediction, averaged over windows $[t,\tfrac{13}{10}t]$, with colours as in (a). The approach is of order $1/t$ or faster, and on the chain without a wall (grey) the correction also oscillates.}
\label{fig:chains}
\end{figure}

How large is the constant, and what makes it large? Figure~\ref{fig:chains} shows five chains with the same asymptotic hopping and five different constants. We follow the lag from the change of a single link to a resonance, and then ask how small the lag can be made.

\paragraph{One link.}
Take the uniform chain with a different first hopping $b_1$. The Green's function of the first site is $(\cos\theta-2b_1^2\,\ee^{-\ii\theta})^{-1}$, so the density is $f\propto\sin^2\theta/|1-\rho\,\ee^{2\ii\theta}|^2$ with $\rho=4b_1^2-1$, and the emission amplitude is $D\propto(1-z^2)/(1-\rho z^2)$. For $0<b_1^2<\tfrac12$ the image source has the weights $\pi D_0^2=\tfrac12(1+\rho)$ and $\pi D_{2k}^2=\tfrac12(1+\rho)(1-\rho)^2\rho^{2k-2}$, $k\ge1$, and the sum in equation~\eqref{eq:dirichlet} gives
\begin{equation}\label{eq:defect}
\Delta=-\frac1{4b_1^2}.
\end{equation}
All these chains are uniform beyond the first link, and the constant takes every value below $-\tfrac12$. The weaker the first link, the longer the state stays on the first site. A first link with $b_1^2>\tfrac12$ binds states outside the band (section~\ref{sec:bound}). A different energy $a_0$ of the first site changes the velocity, while the constant stays at $-1$ for every $|a_0|<\tfrac12$. The shifted first site delays the components near one band edge and advances the components near the other edge, and the two effects cancel in the average over the state.

At $b_1^2=\tfrac12$ the chain describes a site in an infinite uniform chain, because the states $\ket0$ and $(\ket n+\ket{-n})/\sqrt2$ form a half chain whose first hopping is larger by $\sqrt2$. The state then leaves in both directions and meets no wall. The energy distribution is $f=\tfrac1\pi$, the image source sits on the first site alone, and $\Delta=0$ exactly, as the closed form $K(t)=t^2(J_0(t)^2+J_1(t)^2)-tJ_0(t)J_1(t)$ shows \cite{MY2022,BCS2026}. In this family the constant therefore jumps by $\tfrac12$ when the chain acquires threshold resonances.\footnote{The jump is an effect of the order of limits. The components whose angle $\theta$ lies within $1-\rho$ of a band edge move with velocity of order $1-\rho$ and lag by order $1/(1-\rho)$, so for $b_1^2$ just below $\tfrac12$ the complexity follows the chain without a wall until $t\sim(1-\rho)^{-2}$ and only then settles to $-1/(4b_1^2)$. At $b_1^2=\tfrac{49}{100}$ exact evolution has covered one third of the way to $-\tfrac{25}{49}$ at $t\simeq100$ and two thirds at $t\simeq1000$.}

\paragraph{A resonance.}
A narrow resonance inside the band shows that the lag measures the time that the state spends near the start of the chain. Let the density near an angle $\theta_0$ be a Lorentzian peak of weight $w$ and half-width $\Gamma\ll1$ on a background $f_{\rm bg}$, that is, $f\simeq f_{\rm bg}(u^2+\delta^2)/(u^2+\Gamma^2)$ with $u=\theta-\theta_0$ and $\delta^2=\Gamma^2+w\Gamma/(\pi f_{\rm bg})$. The emission amplitude then has a pole and a zero at the distances $\Gamma$ and $\delta$ outside the unit circle, the lag near the peak is $\chi'\simeq\Gamma/(u^2+\Gamma^2)-\delta/(u^2+\delta^2)$, and to leading order in $\Gamma$ and $\delta$ the peak adds
\begin{equation}\label{eq:resonance}
-\Delta_{\rm res}=\int\chi'f\,\dd u=\frac w{2\Gamma}\,\frac{\delta-\Gamma}{\delta+\Gamma}
\end{equation}
to the mean lag. For a sharp resonance, $\Gamma\ll\delta$, the addition is $w/2\Gamma$, the weight of the resonance times the distance that free motion covers during the lifetime $1/(2\Gamma\sin\theta_0)$ of the resonance.

\begin{figure}[t]
\centering
\begin{tikzpicture}[x=0.86cm,y=2.35cm,>=Stealth,every node/.style={font=\small}]
\def\imgpanel#1#2#3#4{%
\begin{scope}[yshift=#1]
\fill[black!8] (0.5,0) rectangle (2.6,0.72);
\draw[black!45,<->] (-8.9,0) -- (2.9,0);
\foreach \s in {-8,-7,...,2} {\draw[black!45] (\s,-0.03) -- (\s,0.03);}
\foreach \s/\w in {#2} {\draw[line width=5.5pt,red!70!black] (\s,0) -- (\s,\w);}
\draw[blue!65!black,thick,densely dashed] (#3,0) -- (#3,0.72);
\node[blue!65!black,anchor=south,inner sep=1pt] at (#3,0.72) {$\Delta$};
\node[anchor=west] at (-8.9,0.6) {#4};
\end{scope}}
\imgpanel{2.45cm}{0/0.5,-2/0.5}{-1}{(a) uniform chain}
\imgpanel{0cm}{0/0.2,-2/0.512,-4/0.184,-6/0.066,-8/0.024}{-2.5}{(b) weak first link, $b_1^2=\tfrac1{10}$}
\foreach \s in {-8,-6,-4,-2,0,2} {\node[below] at (\s,-0.05) {$\s$};}
\node[below] at (-3.2,-0.2) {site of the image source};
\end{tikzpicture}
\caption{The image source of two walls. The image source is the source on an infinite uniform chain that sends out the same late-time wave as the wall. Bars are the weights $\pi|D_k|^2$ of the source on the sites $-k$, with the two bars of (a) at $\tfrac12$ on the common scale, and the shaded region is the physical chain beyond its first site. The dashed lines mark the mean position of the source, which is the late-time constant $\Delta$. The constant is $-1$ for the uniform chain and $-\tfrac52$ for a uniform chain with the first hopping $b_1^2=\tfrac1{10}$, whose source extends beyond the range shown. The odd sites stay empty for a symmetric energy distribution.}
\label{fig:image}
\end{figure}
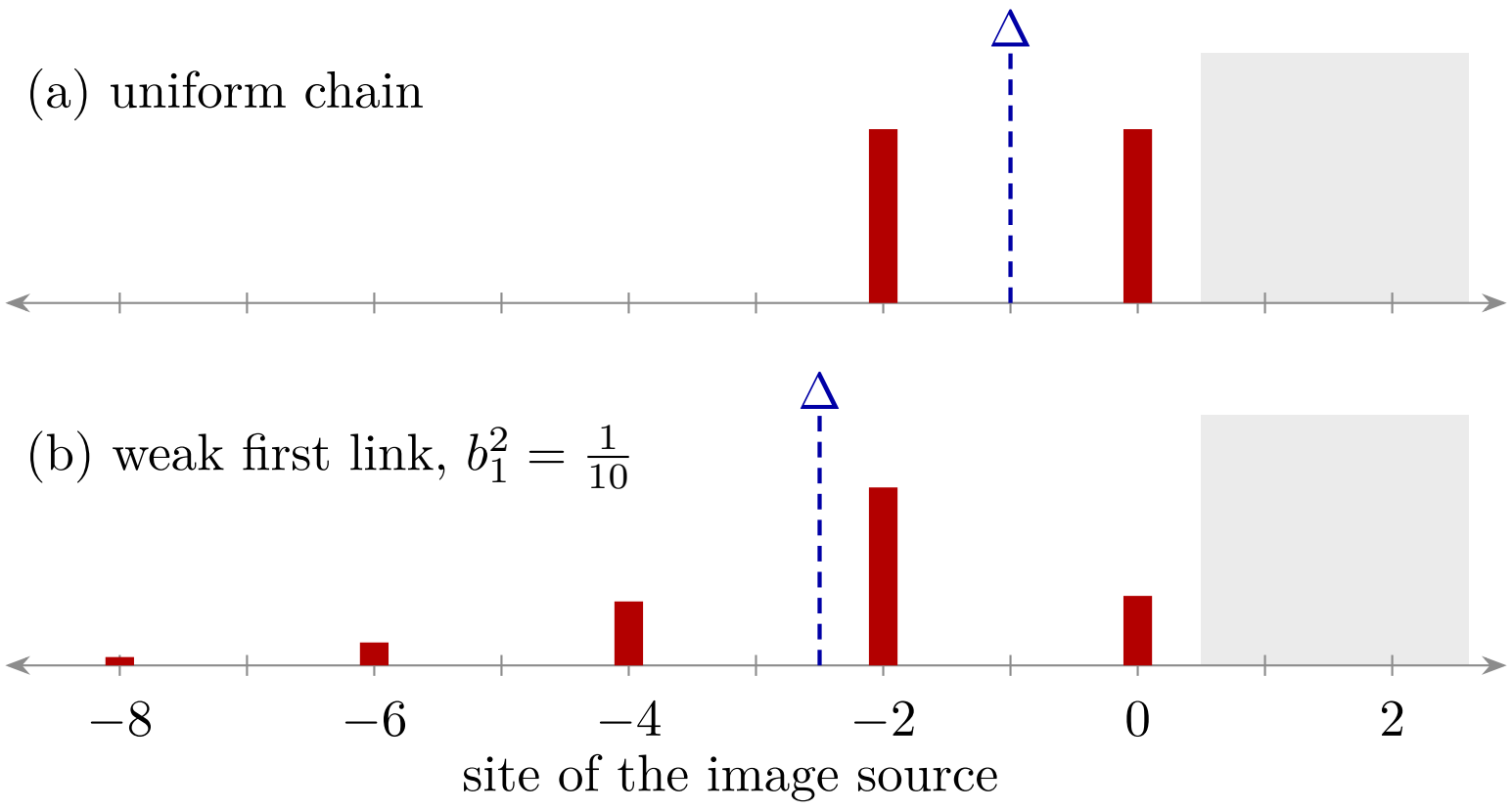

\paragraph{The weights of the image source.}
On a general chain the image source occupies the sites $0,-1,-2,\dots$ with the weights $\pi|D_k|^2$. Figure~\ref{fig:image} shows the source of two chains, and figure~\ref{fig:fourways}(a) the source of the chain of double-scaled SYK. The source never lies in front of the first site, because $D$ is analytic inside the disk. For this reason a state with a density of the class~\eqref{eq:class} never runs ahead of free motion on its own chain at late times.\footnote{The sum in equation~\eqref{eq:dirichlet} is also $\int_{|z|<1}|D'(z)|^2\,\dd^2z$, the Dirichlet energy of $D$, and is finite for the exponents allowed in equation~\eqref{eq:class}. For $-1<\alpha_\pm<-\tfrac12$ the mean distance of the source diverges, and the bound does not apply. The rotors with $d<1$ have such edges. The states of these rotors run ahead of free motion, and the exact amplitudes give $\Delta=-\avg{\chi'}=\tfrac{1-d}2>0$.} The weight on the first site itself is $\pi D_0^2=\tfrac12\prod_{n\ge1}(2b_n)^2$ by the \emph{zeroth Case sum rule}, which relates the product of the hoppings to the average of $\ln f$ over the angle \cite{KS2003}. This weight equals $\ee^{-S}$, with $S$ the relative entropy of the energy distribution $f=\tfrac1\pi$ of a site in an infinite uniform chain with respect to the energy distribution of the state.\footnote{By equation~\eqref{eq:D}, $\pi D_0^2=\exp\frac1{2\pi}\int_{-\pi}^\pi\ln(\pi f)\,\dd\theta=\ee^{-S}$.} Every other site lies at a distance of at least one, so $-\Delta\ge1-\ee^{-S}$, and the lag is small only when the energy distribution of the state is close to the constant $\tfrac1\pi$ of a site in an infinite chain. For a symmetric distribution the odd sites stay empty and the bound doubles to $-\Delta\ge2(1-\ee^{-S})$, which is tight on the uniform chain.

\paragraph{The least lag at a given speed.}
Only a chain without a wall gives no lag, and on such a chain the velocity is $2/\pi$. Every other velocity requires a lag, and the next result gives the least lag at a given velocity $v\in(0,1)$. Write the normalized emission amplitude $\sqrt\pi\,D$ as a vector in the space of nonnegative Fourier modes. In this vector the mode-number operator $\mathsf N z^k=kz^k$ measures the lag, $-\Delta=\avg{\mathsf N}$, and the operator $\mathsf T=P_+|\sin\theta|P_+$, with $P_+$ the projection onto the nonnegative modes, measures the velocity, $v=\avg{\mathsf T}$. The matrix elements of $\mathsf T$ are $\mathsf T_{kl}=2/(\pi[1-(k-l)^2])$ for even $k-l$ and zero for odd $k-l$. The image source with the least lag at a fixed velocity is therefore the ground state of a single self-adjoint operator, whose energy $E(\varpi)$ gives the bound
\begin{equation}\label{eq:optimal}
-\Delta\ge\mathcal L(v)=E(\varpi)-\varpi v,\qquad E'(\varpi)=v,\qquad E(\varpi)=\min\operatorname{spec}(\mathsf N+\varpi\mathsf T),
\end{equation}
with $\varpi$ the Lagrange multiplier that fixes the velocity, positive for $v<2/\pi$ and negative for $v>2/\pi$. The bound holds for the class~\eqref{eq:class}, whose members approach the bound arbitrarily closely and reach the bound itself only at $v=2/\pi$ (appendix~\ref{app:edges}). Near this velocity second-order perturbation theory in $\varpi$ gives a quadratic growth of the least lag, $\mathcal L(v)=\tfrac{\pi^2}{4(3-4\ln2)}(v-2/\pi)^2+O(|v-2/\pi|^3)$. Short-range walls come arbitrarily close to the bound as well, logarithmically in the number of sites of the image source (equation~\eqref{eq:sharpness}).

\begin{figure}[t]
\centering
\includegraphics[width=\linewidth]{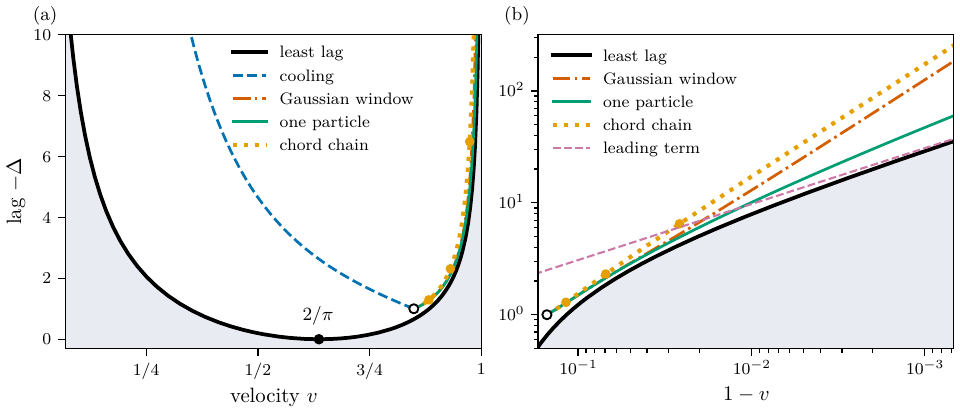}
\caption{Least emission lag $-\Delta$ at the velocity $v$, for energies in the band $[-1,1]$ (solid black), and the lags of four families of states. Along each curve one parameter varies, the inverse temperature for Euclidean evolution of the uniform chain (cooling), the width of a Gaussian energy window centred in the band of the uniform chain, and $q$ for the chord chain of double-scaled SYK at infinite temperature and for the chain of a matter particle with $h=\tfrac12$ and the energy $\cos\theta_R=0$ on the right side of the bridge (section~\ref{sec:matter}). All four curves start from the uniform chain (open circle), at $v=\tfrac8{3\pi}$ and a lag of one site. Circles on the dotted curve mark the chord chain at $q=\tfrac15,\tfrac12,\tfrac45$. (a) The whole range of velocities. The minimum, at $v=2/\pi$, is a site in an infinite uniform chain. (b) The fast end on logarithmic axes, with the leading term of equation~\eqref{eq:speed-ends-lead}. No wall lies in the shaded region.}
\label{fig:speed-cost}
\end{figure}

The bound has a mechanical picture. The lag is a position on the half-line of image sites, and the velocity is a function of the conjugate angle, so $\mathsf N+\varpi\mathsf T$ is the Hamiltonian of a particle on this half-line with the linear potential $\mathsf N$ and the kinetic energy $\varpi\mathsf T$. The slowest optimal packets see the cusp of the velocity at the band edges, a kinetic energy $|p|$, and the fastest see the quadratic maximum of the velocity at the centre of the band, a kinetic energy $p^2$ as for a particle that bounces on a floor under gravity. The least lag therefore diverges at both ends of the range of velocities, with different powers,
\begin{equation}\label{eq:speed-ends-lead}
\mathcal L(v)\simeq\frac{e_0^2}{4v}\quad(v\downarrow0),\qquad
\mathcal L(v)\simeq\frac{2|a_{\rm Ai}|^{3/2}}{3\sqrt{6(1-v)}}\quad(v\uparrow1),
\end{equation}
where $e_0\simeq1.9403$ is the lowest eigenvalue of $y+|{-\ii}\partial_y|$ on the half-line $y>0$, with $|{-\ii}\partial_y|$ acting on the wave function extended by zero to $y<0$ \cite{KKMS2010}, and $a_{\rm Ai}$ is the first zero of the Airy function.\footnote{The next terms are the constants $-\tfrac32$ at the slow end and $-\tfrac32-\tfrac1\pi$ at the fast end (appendix~\ref{app:edges}). At the slow end the constant is followed by $-(v/\pi)\ln(1/v)+O(v)$.} Figure~\ref{fig:speed-cost} sets four families of states against the bound. Euclidean evolution by $\ee^{-\beta H/2}$ on the uniform chain slows the state down, and the lag then grows as $4/(\pi v^2)$ for $v\to0$. A Gaussian energy window, a factor $\ee^{-x^2/2\sigma^2}$ in the energy distribution, speeds the state up, and the lag then grows as $1/[8(1-v)]$ for $v\to1$. The two families from double-scaled SYK are discussed in sections~\ref{sec:exact} and~\ref{sec:matter}.

\subsection{Fluctuations and the approach to the constant}\label{sec:fluctuations}

How sharp is the late-time position, and how soon is the constant reached? The second moment of the image source answers the first question, and the slow components near the band edges answer the second. The subsection ends with the position at every finite time and with walls of longer range.

\paragraph{Fluctuations.}
On the outgoing waves the position acts as the derivative $\ii\partial_\theta$ with respect to the angle. The derivative of $\sqrt f\,\ee^{-\ii(t\cos\theta+\chi)}$ has the squared modulus $(t\sin\theta-\chi')^2f+(\partial_\theta\sqrt f)^2$, and for a short-range wall the second moment of the position, $\avg{\hat n^2}_t=\sum_nn^2|\phi_n(t)|^2$, is at late times (appendix~\ref{app:lag})
\begin{equation}\label{eq:second}
\avg{\hat n^2}_t=\big\langle(t\sin\theta-\chi')^2\big\rangle+\mathcal I+o(1),\qquad\mathcal I=\int_0^\pi\big(\partial_\theta\sqrt f\,\big)^2\,\dd\theta .
\end{equation}
The first term is the mean square of the positions $t\sin\theta-\chi'(\theta)$ at which the energy components sit. The second term is of quantum origin, a quarter of the \emph{Fisher information} of the energy distribution with respect to shifts of the angle. Position and angle are conjugate, so $\mathcal I$ is large when the distribution is narrow. For a density that vanishes at the edges $\mathcal I$ is strictly larger than $1/(4\Var\theta)$, the value approached by a narrow Gaussian. The constant of the second moment, $\avg{\chi'^2}+\mathcal I=\pi\sum_kk^2|D_k|^2$, is the second moment of the image source.

\paragraph{The approach to the constant.}
The constant is approached as $1/t$ (figure~\ref{fig:chains}(b)). The correction comes from the components near the band edges, the last to leave the wall. With $f\simeq f_\pm\theta_{\rm e}^2$ at the distance $\theta_{\rm e}$ from the upper and the lower edge, the mean force of a short-range wall falls off as $\avg{\hat F}_t\simeq(f_++f_-)/(2t^3)$, up to a term that oscillates as $\sin(2t)$, and two integrations in time give
\begin{equation}\label{eq:approach}
K(t)-vt-\Delta=\int_t^\infty(s-t)\,\avg{\hat F}_s\,\dd s=\frac{f_++f_-}{4t}+O(t^{-3}).
\end{equation}
A smooth preparation $Q$ gives the same formula with $f_{Q\pm}=Q(\pm1)^2f_\pm$. Appendix~\ref{app:lag} derives the coefficient from an exact virial identity for the force operator $\hat F$, whose expectation in the standing wave of energy $\cos\theta$ is $\sin^2\theta/(\pi f(\theta))$ across the whole band. The correction enters the variance, because $K(t)^2$ contains the product of this correction and $2vt$. Together equations~\eqref{eq:second} and~\eqref{eq:approach} give, at late times,
\begin{equation}\label{eq:variance}
\begin{gathered}
\avg{\hat n^2}_t-\avg{\hat n}_t^2=t^2\,\Var(\sin\theta)-2t\,\Cov(\sin\theta,\chi')+\sigma_{\rm im}^2-\tfrac12v\,(f_++f_-)+o(1),\\
\sigma_{\rm im}^2=\Var(\chi')+\mathcal I=\pi\sum_{k\ge1}k^2|D_k|^2-\Delta^2 ,
\end{gathered}
\end{equation}
with variances and covariances in the energy distribution. The time-independent term is $\sigma_{\rm im}^2$, the variance of the image source, less a term from the slow components near the band edges. For the uniform chain $\sigma_{\rm im}^2=1$, and the time-independent term is $1-\tfrac{16}{3\pi^2}$. For a state prepared with a smooth $Q$ and followed on the reference chain, the same formula holds with $\Var(\chi')+\mathcal I$ in the place of $\sigma_{\rm im}^2$ and with the averages, $\mathcal I$ and $f_\pm$ taken in the density $f_Q$. The third cumulant follows in the same way (equation~\eqref{eq:thirdcumulant}).\footnote{Threshold resonances behave differently. On the chain without a wall, $f=\tfrac1\pi$, the exact $1/t$ correction to $K(t)$ contains the oscillating piece $-\sin(2t)/(2\pi t)$, which leaves a persistent oscillation $2\sin(2t)/\pi^2$ of order one in the variance.}

\paragraph{Every finite time.}
The image wave also determines the complexity before the constant is reached. For a short-range wall the standing waves $\ket{\chi_m}$ with $m>n$ span the whole chain beyond the site $n$ (appendix~\ref{app:lag}). These standing waves are not orthogonal, and their overlaps contain the Fourier coefficients $R_k$ of the reflection amplitude, the numbers from which discrete inverse scattering reconstructs a chain \cite{CaseKac1973},
\begin{equation}\label{eq:gram}
\avg{\chi_m|\chi_{m'}}=\delta_{mm'}+R_{m+m'},\qquad R_k=\frac1{2\pi}\int_{-\pi}^\pi\ee^{-\ii k\theta}\,\ee^{-2\ii\chi(\theta)}\,\dd\theta .
\end{equation}
With $\hat R^{(n)}$ the matrix of the elements $R_{m+m'}$ for $m,m'>n$, the probability to find the state beyond the site $n$ is a quadratic form in the image wave, and the sum of these probabilities over the sites is the mean position at every time,
\begin{equation}\label{eq:finitetime}
\nbar_Q(t)=\sum_{n\ge0}\;\sum_{m,m'>n}\phi^{\rm im\,*}_m(t)\,\Big[\big(1+\hat R^{(n)}\big)^{-1}\Big]_{mm'}\,\phi^{\rm im}_{m'}(t) ,
\end{equation}
which is $K(t)$ for $Q=1$. The coefficients $R_k$ decay exponentially, so far from the wall only the image wave is left.

\paragraph{Other walls.}
The dispersion relation also covers walls that are not short-ranged (appendix~\ref{app:edges}). An energy that is missing from the state adds to the lag. A node with $\gamma_j<\tfrac12$ also slows the approach, which is then of order $(t\sin\theta_j)^{-2\gamma_j}$ with $\cos\theta_j=\xi_j$. An edge of any exponent $\alpha_\pm>-\tfrac12$ keeps the order $1/t$, with a coefficient in closed form (equation~\eqref{eq:softedge}). A bound state holds a part of the state near the wall, lets the rest leave earlier and raises the constant (section~\ref{sec:bound}). Among the densities considered here a positive constant thus has three possible origins. The position may be measured on the chain of another state (section~\ref{sec:prep}), the chain may have bound states, or a band edge may be more singular than a threshold resonance, $\alpha_\pm<-\tfrac12$. A hopping that approaches its limit as slowly as $b_n\simeq\tfrac12(1-g_{\rm C}/n)$ acts like a repulsive Coulomb potential along the chain, and in the place of a constant the position has the drift $-g_{\rm C}\avg{\sin^{-2}\theta}\ln t$.

\section{Complexity and position of a prepared state}\label{sec:prep}

So far the state was followed on its own chain. The length of a wormhole at finite temperature is a position on the chain of another state, and this section compares the two positions for a general Hamiltonian and a general reference state. Let $\ket{\psi_Q}=Q(H)\ket\psi$, with $\avg{Q^2}=1$, be a state prepared from the reference state $\ket\psi$. The thermofield double has $Q\propto\ee^{-\beta H/2}$, and a state on a distant site is prepared by a polynomial that removes energies. The spread complexity $K(t)=\bra{\psi_Q}\ee^{\ii Ht}\hat K\ee^{-\ii Ht}\ket{\psi_Q}$ is the mean of the position operator $\hat K$ of the state's own Krylov chain. A position with a direct physical meaning, such as the length of a bridge, is the mean $\nbar(t)=\bra{\psi_Q}\ee^{\ii Ht}\hat n\ee^{-\ii Ht}\ket{\psi_Q}$ of the position operator $\hat n$ of the reference chain, the chain of $\ket\psi$.

At each energy the two positions differ by a definite number of sites. On the state's own chain the component of energy $E$ of a thermal state sits $\tfrac\beta2E$ sites farther out than on the reference chain, so a component below the centre of the band is behind. The removal of an energy inside the band lowers the number of every distant site by one. Both statements follow from the count of sites~\eqref{eq:count}, as relations between $\hat K$ and $\hat n$ that hold at every time, and so do the rules for bound states and for several bands (section~\ref{sec:bound}). Energies are measured from the centre of the band.

\subsection{Euclidean evolution and energy filters}\label{sec:cooling}

How far does the complexity of a thermal state fall behind the position of the state on the reference chain? The answer follows from a relation that holds whenever a smooth positive function of $H$ reweights the energies of the state.

\paragraph{A general relation.}
Let a state be prepared from the reference state by the \emph{energy filter} $\ee^{-\eta W(H)/2}$ with a smooth real function $W$ and a strength $\eta$. Euclidean evolution is the case $W=H$ with $\eta=\beta$ the inverse temperature, and $W=(H-E_0)^2$ selects the energies near $E_0$. Let $\ket{K^\eta_n}$ be the Krylov states of the prepared state and $\hat K_\eta$ the position operator of its own chain. The first $B$ sites of this chain span $\ee^{-\eta W(H)/2}$ times the first $B$ sites of the reference chain. A small step $\dd\eta$ applies $-\tfrac12\dd\eta\,W(H)$ to this block, and only the part of $W(H)$ that leads out of the block changes the block, so the projection $P_B$ changes at the rate $-\tfrac12\big[(1-P_B)WP_B+P_BW(1-P_B)\big]$. A matrix element of $W$ between the sites $j$ and $k$ leads out of every block that ends between the two sites. There are $|j-k|$ such blocks, so with $\hat K_\eta=\sum_B(1-P_B)$, equation~\eqref{eq:count},
\begin{equation}\label{eq:filterflow}
\frac{\dd\hat K_\eta}{\dd\eta}=\frac12\sum_{j,k\ge0}|j-k|\,\bra{K^\eta_j}W(H)\ket{K^\eta_k}\,\ket{K^\eta_j}\bra{K^\eta_k}.
\end{equation}
A filter moves the position by the matrix elements of $W$ along the chain, each weighted by the distance between the two sites. The late-time limit follows from the dispersion relation. The filter changes $\tfrac12\ln f$ by $-\tfrac\eta2W$ and the coefficients $c_m$ of equation~\eqref{eq:dispersion} by $-\eta W_m$, with $W_m=\tfrac1\pi\int_0^\pi W(\cos\theta)\cos m\theta\,\dd\theta$. For the complexity $K_\eta$ of the prepared state and its position $\nbar_\eta$ on the reference chain this gives
\begin{equation}\label{eq:filterlate}
K_\eta(t)-\nbar_\eta(t)\longrightarrow\eta\,\Big\langle\sum_{m\ge1}m\,W_m\cos m\theta\Big\rangle_\eta ,
\end{equation}
with the average in the density of the prepared state. This derivation holds for analytic filters and short-range walls. The limit holds more widely, for every analytic filter on a chain without bound states whose density is positive on the band, also when the two positions have no late-time constants (appendix~\ref{app:edges}). For $W=H=\cos\theta$ only $W_1=\tfrac12$ is different from zero, which gives the thermal shift below.

\paragraph{Euclidean evolution.}
The Hamiltonian connects neighbouring sites only, so for $W=H$ the sum is $H$ without its on-site energies,
\begin{equation}\label{eq:coolflow}
\frac{\dd\hat K_\beta}{\dd\beta}=\frac12\big(H-\hat a_\beta\big),\qquad\hat a_\beta=\sum_{n\ge0}a_n(\beta)\,\ket{K^\beta_n}\bra{K^\beta_n},
\end{equation}
with $a_n(\beta)$ the on-site energies of the chain of the state $\ket\beta\propto\ee^{-\beta H/2}\ket\psi$. Equation~\eqref{eq:coolflow} is the operator form of the \emph{Toda flow}, in which the inverse temperature acts as the time that evolves the Lanczos coefficients \cite{DG2020}. We integrate the flow from the reference chain at $\beta=0$ and take the mean in the evolving thermal state,
\begin{equation}\label{eq:coolid}
K_\beta(t)=\nbar_\beta(t)+\frac\beta2\,\avg H_\beta-\frac12\int_0^\beta\avg{\hat a_{\beta'}}_{\beta,t}\,\dd\beta' ,
\end{equation}
where $K_\beta$ is the spread complexity of the thermal state, $\nbar_\beta$ is its position on the reference chain, and $\avg{\cdot}_{\beta,t}$ is the mean in the state $\ee^{-\ii Ht}\ket\beta$. The relation is exact at every time, and the last term collects the on-site energies at the sites that the state occupies. When the reference chain has no bound states and its energy distribution is positive on the band, the on-site energies vanish far along the chain \cite{Denisov2004}, and Euclidean evolution preserves both properties. Each mean, and therefore the integral, then tends to zero once the state has left the start of the chain, and
\begin{equation}\label{eq:coollate}
K_\beta(t)-\nbar_\beta(t)\longrightarrow\frac\beta2\,\avg H_\beta ,\qquad\Delta_\beta=\Dbar_\beta+\frac\beta2\,\avg H_\beta ,
\end{equation}
where the second relation holds whenever both late-time constants exist. When the mean energy of the thermal state lies below the centre of the band, as on a symmetric chain, the complexity lags $\tfrac\beta2|\avg H_\beta|$ sites behind the position on the reference chain. The thermal chain shows why. The first hopping is the width of the energy distribution, $b_1^2=\avg{H^2}_\beta-\avg H_\beta^2$. When Euclidean evolution narrows this distribution, as for a band whose weight sits near the centre, the chain of the thermal state starts with smaller hoppings, and the state needs longer to reach full speed.

\subsection{Removing energies}\label{sec:polyprep}

A state launched from a distant site $r$ of the chain will describe a bridge of fixed length in section~\ref{sec:own}. Such a state arises from the first site when $r$ energies are removed, so we ask what the removal of an energy does to the two positions.

\begin{figure}[t]
\centering
\begin{tikzpicture}[x=0.72cm,y=1cm,>=Stealth,every node/.style={font=\small}]
\def\blockpanel#1#2#3#4#5{%
\begin{scope}[xshift=#1]
\draw[black!45,->] (0,0) -- (8.9,0);
\foreach \s in {0,1,...,8} {\fill (\s,0) circle (1.4pt);}
\foreach \s in {0,2,4,6,8} {\node[above] at (\s,0.02) {$\s$};}
\draw[blue!65!black,very thick] plot[domain=0:8.9,samples=160] (\x,{0.52+0.62*exp(-4.2*(\x-5)*(\x-5))});
\foreach \b in {1,...,#2} {\fill[red!70!black] (-0.3,{-0.12-0.19*\b}) rectangle ({\b-0.7+#4},{-0.01-0.19*\b});}
\foreach \b in {#3} {\fill[black!18] (-0.3,{-0.12-0.19*\b}) rectangle ({\b-0.7+#4},{-0.01-0.19*\b});}
\node[anchor=west] at (-0.35,1.55) {#5};
\end{scope}}
\blockpanel{0cm}{5}{6,7,8}{0}{(a) blocks of the reference chain}
\blockpanel{7.7cm}{4}{5,6,7}{1}{(b) one energy removed}
\node[rotate=90,black!70] at (-0.85,-0.85) {blocks};
\end{tikzpicture}
\caption{Why the removal of an energy puts the complexity one site further behind. The numbers are the sites of the reference chain, and each bar covers the sites that a block occupies, with the block $B=1$ on top. (a) The first $B$ sites of the reference chain. A packet on the site $5$ has left five blocks (dark), so its position is $5$. The grey blocks still contain the packet. (b) The first $B$ sites of the chain of the prepared state fill the first $B+1$ sites of the reference chain, with one standing wave missing, which is not drawn. The same packet has left four blocks, so its position is $4$. Near the wall the packet overlaps with the missing waves, and the difference is smaller than one.}
\label{fig:blocks}
\end{figure}
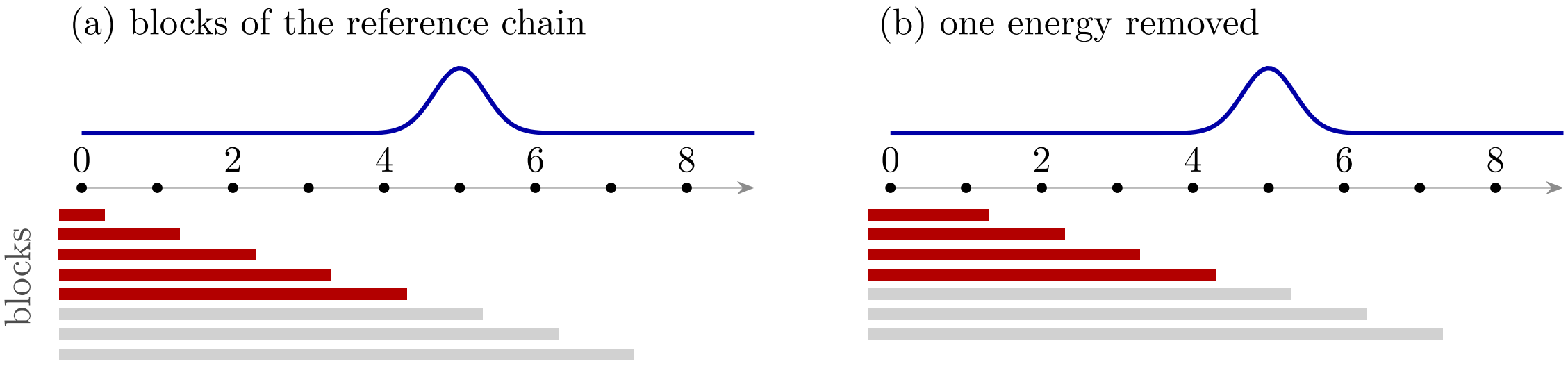

\paragraph{Counting states.}
A polynomial of the Hamiltonian removes from a state the energies at which the polynomial vanishes. Let $Q(H)=\prod_{i=1}^r(H-\xi_i)$ have $r$ distinct zeros, in the units in which the band is $[-1,1]$, and let $\hat K_Q$ be the position operator of the state $Q(H)\ket\psi$ on its own chain. The first $B$ sites of the new chain are the states that polynomials of degree below $B+r$ with zeros at all the $\xi_i$ create from $\ket\psi$. Without the zeros these polynomials span the first $B+r$ sites of the reference chain. Each zero removes one state from this block. In a block of $B$ sites the removed state is the standing wave of energy $\xi_i$, cut off at the end of the block, because $P(\xi)=\sum_{j<B}p_j(\xi)\avg{K_j|P(H)\psi}$ for every polynomial $P$ of degree below $B$,
\begin{equation}\label{eq:eta}
\ket{\xi,B}=\Big(\sum_{j<B}|p_j(\xi)|^2\Big)^{-1/2}\sum_{j<B}\overline{p_j(\xi)}\,\ket{K_j}.
\end{equation}
The first $B$ sites of the new chain are therefore the first $B+r$ sites of the reference chain with the $r$ waves $\ket{\xi_i,B+r}$ removed \cite{CM2026}, and the projection on the new block is $P_{B+r}-E_{B+r}$, where $E_B$ projects on the span of the waves $\ket{\xi_1,B},\dots,\ket{\xi_r,B}$. The sum over all blocks, equation~\eqref{eq:count}, gives
\begin{equation}\label{eq:zeroid}
\hat K_Q=\hat n-r+\sum_{B\ge1}E_B ,
\end{equation}
where $E_B=P_B$ for $B\le r$, because the waves then span the whole block. For a single zero $E_B=\ket{\xi,B}\bra{\xi,B}$. Equation~\eqref{eq:zeroid} is an identity between quadratic forms, valid for every chain, and applies to the evolving state $Q(H)\,\ee^{-\ii Ht}\ket\psi$ at every time at which the mean position is finite. The state sits $r$ sites lower on its own chain, up to the overlap with the standing waves of the removed energies. Figure~\ref{fig:blocks} shows the count for a single energy.

How large the overlap with the removed standing waves stays depends on whether the removed energy lies inside the band. A state of the form $(H-\xi)\ket\phi$, with any $\ket\phi$, contains no component of energy $\xi$, and the recurrence~\eqref{eq:recurrence} reduces the overlap of this state with $\ket{\xi,B}$ to a boundary term at the cut-off,
\begin{equation}\label{eq:overlap}
\bra{\xi,B}(H-\xi)\ket\phi=b_B\,\frac{p_{B-1}(\xi)\,\phi_B-p_B(\xi)\,\phi_{B-1}}{\big(\sum_{j<B}|p_j(\xi)|^2\big)^{1/2}},\qquad\phi_j=\avg{K_j|\phi}.
\end{equation}
For $\xi$ inside the band the standing wave is spread over all $B$ sites and its value at the cut-off is small, of relative size $B^{-1/2}$. Once the state has moved out along the chain the overlap is gone, and each removed energy shifts the position by exactly one site. For $\xi$ outside the band $p_j(\xi)$ grows exponentially with $j$, the standing wave is concentrated at the cut-off, and a passing packet always overlaps with the waves that end near its position. The shift is then less than one site backwards, and can point forwards when the energies of the state lie close to $\xi$.

\begin{proposition}[Removing energies]\label{prop:prep}
Let $Q=Q_{\rm in}Q_{\rm out}$ be a real polynomial, with the zeros of $Q_{\rm in}$ inside the band, edges included, and the real or complex-conjugate zeros of $Q_{\rm out}$ outside the band. Let $K_Q(t)$ be the spread complexity of the prepared state $Q(H)\ket\psi$ and $\nbar_Q(t)$ its mean position on the chain of $\ket\psi$. Zeros are counted with multiplicity, and $\avg{\cdot}_Q$ is the average in the density $f_Q\propto Q(\cos\theta)^2f(\theta)$.
\begin{enumerate}[label=(\alph*)]
\item If the zeros of $Q$ are distinct and none of them is an eigenvalue, the two position operators obey equation~\eqref{eq:zeroid} at every time.
\item Let the energy distribution of $\ket\psi$ have a density supported on the band, with $a_n\to0$ and $b_n\to\tfrac12$, and let $Q=Q_{\rm in}$. Then, as $t\to\infty$,
\begin{equation}\label{eq:relabel}
K_Q(t)-\nbar_Q(t)\longrightarrow-\deg Q .
\end{equation}
\item Let the energy distribution of $\ket\psi$ have the density~\eqref{eq:class}, and let $\xi_j$ now be the zeros of $Q_{\rm out}$. Then $K_Q(t)=v_Qt+\Delta_Q+o(1)$ with
\begin{equation}\label{eq:prep}
\begin{gathered}
\Delta_Q=\Dbar_Q-\deg Q_{\rm in}-\sum_j\Big[1-\Rea\frac{G_Q(\xi_j)}{G_\infty(\xi_j)}\Big],\\
G_Q(\xi)=\Big\langle\frac1{\xi-x}\Big\rangle_Q,\qquad G_\infty(\xi)=\frac1{\sqrt{\xi^2-1}},
\end{gathered}
\end{equation}
where $v_Q$ and $\Dbar_Q$ are the velocity and the constant of $\nbar_Q$. The functions $G_Q$ and $G_\infty$ are the Green's functions at energy $\xi$ of the prepared state and of a site in an infinite uniform chain, with the root that behaves as $\xi$ at large $\xi$.
\end{enumerate}
\end{proposition}

\begin{figure}[t]
\centering
\includegraphics[width=0.97\textwidth]{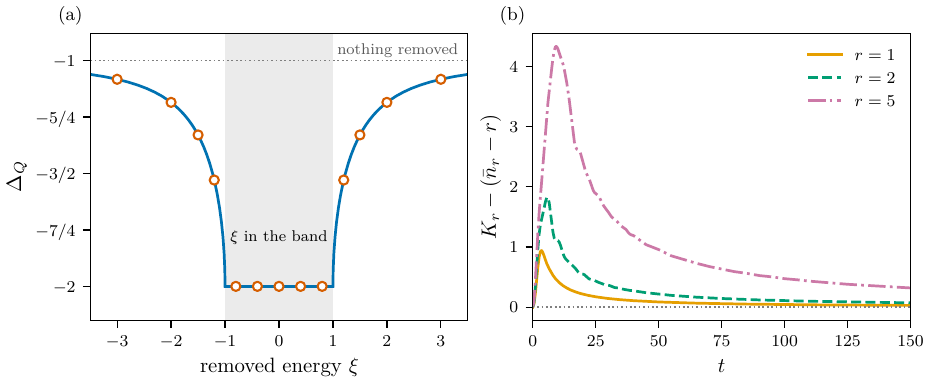}
\caption{Removing energies. (a) Late-time constant of the state $(H-\xi)\ket\psi$ on its own chain, with $\ket\psi$ the first site of the uniform chain ($\Delta=-1$, dotted). The line is equation~\eqref{eq:prep}, and the circles are exact dynamics on the chain of the prepared state. Inside the band the constant does not depend on the removed energy $\xi$. (b) States launched from the sites $r=1,2,5$ of the chain $b_n^2=\tfrac14(1-2^{-n})$, the chain of double-scaled SYK at $q=\tfrac12$. The difference between the complexity $K_r$ and the displacement $\nbar_r-r$ on the reference chain vanishes as $1/t$.}
\label{fig:prep}
\end{figure}

Part (a) is the counting argument above, and appendix~\ref{app:prep} proves parts (b) and (c). Part (b) compares the two positions and needs neither the form of the density nor a rate of convergence. Each energy removed from the band puts the complexity one site further behind, wherever the energy lies in the band (figure~\ref{fig:prep}(a)). The simplest example is $2H\ket0=\ket1$ on the uniform chain, with the energy zero removed. On the reference chain $\chi'=1$ and $\Dbar_Q=-1$ as before. On the chain of $\ket1$ the emission amplitude is proportional to $(1-z^2)(1+z^2)=1-z^4$, so the image source sits on the sites $0$ and $-4$, and $\Delta_Q=-2$. An energy outside the band is absent from the state already, and the corresponding factor of $Q$ only reweights the energies. The cost is then less than one site and can be negative. The cost vanishes when $\xi$ is far from the band, where the two Green's functions agree, and rises to one site when $\xi$ reaches the band. The added projection operators in equation~\eqref{eq:zeroid} are positive, so at every time $K_Q$ is at most one site per zero below $\nbar_Q$.\footnote{For one zero $\xi$ strictly inside a band whose edges have $\alpha_\pm>-\tfrac12$ the limit is approached as $K_Q-\nbar_Q+1\simeq\frac1{2t}\big\langle\frac{1-\xi\cos\theta}{\sin\theta\,(\cos\theta-\xi)^2}\big\rangle_Q$, which follows from equation~\eqref{eq:overlap} with the standing wave~\eqref{eq:szego} and $n=t\sin\theta$. At a square-root band edge the standing wave of energy $\xi$ grows linearly along the chain, and the coefficient is three times as large.} On the reference chain the removal acts only through the energies that remain. The removal changes the velocity and the average lag there and adds no shift. A real power $|x-\xi|^{2\gamma}$ in the energy distribution interpolates between no removal and a full one, with a shift of $-\gamma$ sites on the state's own chain (appendix~\ref{app:edges}).

\paragraph{Launch from a site.}
The state $\ket{K_r}$ on site $r$ of the chain is $p_r(H)\ket\psi$, the reference state with the $r$ energies removed at which $p_r$ vanishes. All these energies lie inside the band, so
\begin{equation}\label{eq:launch}
\nbar_r(t)=v_rt+\Dbar_r+o(1),\qquad\Dbar_r=-\avg{\chi'}_r,\qquad K_r(t)=\nbar_r(t)-r+o(1),
\end{equation}
with averages in the density $p_r^2f$. At late times the complexity of a state launched from site $r$ is the displacement of the state on the reference chain, as figure~\ref{fig:prep}(b) illustrates.

For a short-range wall without bound states the limit of a distant site is universal. As $r$ grows, $p_r^2f$ approaches the energy distribution $\tfrac1\pi$ of a site in an infinite chain, and
\begin{equation}\label{eq:levinson}
\Dbar_r\longrightarrow-\frac1\pi\int_0^\pi\chi'(\theta)\,\dd\theta=-\frac{\chi(\pi)-\chi(0)}\pi=-1 .
\end{equation}
The total phase is the same for every short-range wall, because $D$ is $1-z^2$ times a function without zeros on the closed disk, and only the factor $1-z^2$ changes its phase by $\pi$ across the band. Levinson's theorem relates the total change of a scattering phase across the band to the number of bound states \cite{Yafaev2018}, and equation~\eqref{eq:levinson} is the case without bound states. For the general density~\eqref{eq:class} the same average gives $-\tfrac12(\alpha_++\alpha_-+1)-\sum_j\gamma_j$, since edges and missing energies add constant lags. The state splits into two halves. One half leaves outward along $n=t\sin\theta+r$, the other half runs to the wall and returns along $n=t\sin\theta-r-2\chi'$, equation~\eqref{eq:reflection}, so the mean lag is $\chi'$. The order of the limits matters. As $r\to\infty$ at fixed time the state does not see the wall, its own chain becomes the chain of a site in an infinite uniform chain, and the constant is zero. At fixed $r$ and late times the reflected half has returned, and the constant of $K_r$ approaches $-r-1$ for large $r$.\footnote{The count changes when the hoppings grow without bound. On the Gaussian (Hermite) chain, $b_n=\sqrt n$, the state launched from site $r=1$ has $\nbar_1=t^2+1$ and $K_1=t^2+1-\ee^{-2t^2}$ \cite{CM2026}. The growing hopping in equation~\eqref{eq:overlap} compensates the small value of the standing wave at the cut-off, the overlap tends to one, and the shift disappears. The chain describes a cavity mode driven on resonance, with the photon number as the site and the area of the pulse as the time, and a launch from $r=1$ starts with one photon \cite{CMM2024}.}

\subsection{Bound states, several bands and a table of rules}\label{sec:bound}

States bound at the wall and gaps in the spectrum also change the constant. The phase of the standing wave and the count of states give the change in both cases.

\paragraph{Bound states.}
Let the Lanczos coefficients converge exponentially, and let the chain have bound states at energies $x_j$ outside the band. A part of the state then stays near the wall at all times, and the density $f$ of the energies in the band has an integral smaller than one. With $D$ the amplitude of $f$ the complexity is, at late times (appendix~\ref{app:edges}),
\begin{equation}\label{eq:boundconstant}
K(t)=vt-\int_0^\pi(\arg D)'f\,\dd\theta+\sum_j\frac{G(x_j)}{G_\infty(x_j)}+K_{\rm b}(t)+o(1) ,
\end{equation}
where $v=\int_0^\pi f\sin\theta\,\dd\theta$ is the velocity, $G(x)=\int_0^\pi f\,\dd\theta/(x-\cos\theta)$ the Green's function of the part in the band, $G_\infty$ is defined in equation~\eqref{eq:prep}, and $K_{\rm b}(t)$ is the mean position in the bound part of the state. This position is constant for a single bound state and oscillates with the energy differences when there are several. Every bound state adds a positive term, because the binding holds a part of the packet back and lets the rest leave earlier. On the uniform chain with the energy $a_0$ on the first site the constant is $-1$ for $|a_0|<\tfrac12$. For $|a_0|>\tfrac12$ the first site binds a state, and the constant is $+1/(4a_0^2)$.

A state launched from a distant site has an exponentially small weight in the bound states, and its constant~\eqref{eq:levinson} becomes $-1+N_{\rm b}$ for $N_{\rm b}$ bound states. This count of bound states is Levinson's theorem for emission. A threshold resonance counts as half a bound state, because the resonance turns the exponent $\tfrac12$ of the band edge into $-\tfrac12$. A bound state removes one unit of lag, whereas an energy missing inside the band adds one unit and binds nothing.

\paragraph{Several bands.}
When the spectrum has several bands, the Lanczos coefficients can approach a periodic or quasiperiodic tail \cite{MVW2026}. Let the chain repeat itself after $\nu$ sites beyond a short-range wall, so that there are $\nu$ bands unless a gap is closed. The waves are then Bloch waves $\ee^{\ii kn}\Phi_k(n)$ with a periodic part $\Phi_k$, whose mean square over a cell we set to one, and the standing wave is the real part of $\ee^{\ii(kn+\chi(k))}\Phi_k(n)$. The velocity at the energy $E$ is the group velocity $|\dd E/\dd k|$. The inverse of this velocity is $\pi$ times the density at $E$ of a unit charge in equilibrium on the bands, viewed as conductors \cite{MC2026}. The argument of section~\ref{sec:wall}, applied to every site of the cell, gives the lag
\begin{equation}\label{eq:berry}
\chi'(k)+\frac1\nu\,\Ima\sum_{n=1}^\nu\Phi_k(n)^*\,\partial_k\Phi_k(n) .
\end{equation}
The second term is the Berry connection of the Bloch waves and describes the position inside a cell. Only the sum of the two terms is independent of the choice of phase for $\Phi_k$. For a launch from a distant cell a count of states (appendix~\ref{app:edges}) fixes the average of the constant over the $\nu$ sites of the cell,
\begin{equation}\label{eq:levinsonp}
\frac1\nu\sum_{j=1}^\nu\Dbar_{r+j}\longrightarrow-\frac{\nu+1}2+N_{\rm b}\qquad(r\to\infty) ,
\end{equation}
when no band edge carries a threshold resonance. The simplest case is a chain whose hoppings alternate, $b_n=b_{\rm o}$ for odd $n$ and $b_{\rm e}$ for even $n$, as in the model of Su, Schrieffer and Heeger \cite{SSH1979}. For $b_{\rm o}>b_{\rm e}$ the constant of the first site is $-\tfrac32$ whatever the ratio of the hoppings. For $b_{\rm o}<b_{\rm e}$ a state with the weight $1-b_{\rm o}^2/b_{\rm e}^2$ is bound at the first site, in the gap, and the constant is $+\tfrac32\,b_{\rm o}^2/b_{\rm e}^2$. The sign of the constant thus detects the bound state, while the size of the constant is not universal.

\paragraph{Rules for the two constants.}
Table~\ref{tab:rules} collects what each feature of the energy distribution adds to the two constants. The rules for edges, for missing energies and for the energies that a preparation removes are derived above, and the rules for bound states and real powers in appendix~\ref{app:edges}. All contributions add, because emission amplitudes multiply.

\begin{table}[t]
\centering
\small
\begin{tabular}{@{}lll@{}}
\toprule
Feature of the energy distribution & Adds to $\Delta$, own chain & Adds to $\Dbar$, reference chain\\
\midrule
edge of the reference state, $(1\mp x)^{\alpha_\pm}$ & $-\tfrac12\big(\alpha_\pm+\tfrac12\big)$ & the same\\
smooth factor $\ee^{V}$ of the reference state & $-\avg{\chi_V'}$ & the same\\
missing in the reference state, $|x-\xi|^{2\gamma}$ & $-\gamma$ & the same\\
bound state of the reference state at $x_j$ & $+G(x_j)/G_\infty(x_j)+K_{\rm b}(t)$ & the same\\
removed by the preparation, $|x-\xi|^{2\gamma}$ & $-\gamma$ & none\\
edge factor of $f_Q$, $(1\mp x)^{\delta}$ & $-\tfrac12\delta$ & none\\
zero of $Q$ at $\xi$ outside the band & $-1+\Rea G_Q(\xi)/G_\infty(\xi)$ & none\\
filter $\ee^{-\eta W}$ & $\eta\,\big\langle\sum_mm\,W_m\cos m\theta\big\rangle$ & none\\
Euclidean evolution, $\ee^{-\beta H}$ & $\tfrac\beta2\avg H$ & none\\
\bottomrule
\end{tabular}
\caption{What each feature of the energy distribution adds to the late-time constants of a single band. All averages are taken in the density of the prepared state, which is how a preparation acts on the reference chain. For a bound state, $G$ is the Green's function of the part of the state in the band and $K_{\rm b}(t)$ the mean position of the bound part, constant for a single bound state (equation~\eqref{eq:boundconstant}). The last five rows describe preparations and assume that the reference chain has no bound states. For a short-range wall the two edges have $\alpha_\pm=\tfrac12$ and give $-1$ together. The phase $\chi_V$ of the smooth factor does not change across the band as a whole, $\int_0^\pi\chi_V'\,\dd\theta=0$, so this factor lowers the constant when the state puts its weight where $\chi_V'$ is large.}
\label{tab:rules}
\end{table}

\section{The late-time length of the wormhole in double-scaled SYK}\label{sec:dssyk}

In DSSYK the Krylov chain of the natural initial state is known exactly, and the position on this chain is the length of a wormhole. The general statements of sections~\ref{sec:lag} and~\ref{sec:prep} therefore give the length of this wormhole at late times, at fixed energy and at every temperature. We begin with the classical motion of the bridge, which shows where the constant comes from before any phase is computed. The exact constant and its limit in JT gravity follow, and we then ask whether the length is the complexity of the state. A brane or a matter particle in the bridge changes the wall, and the effect of either is again the derivative of a phase. Table~\ref{tab:constants} at the end of the section collects the results. Every exact entry is an average of phase derivatives of $q$-Gamma functions. The classical column is what a computation with classical geodesics finds, and the last column is what remains at low energy.

\subsection{The bridge and its classical motion}\label{sec:chords}\label{sec:classical}

The chain follows from the rules for chords, and at weak coupling the state moves along the chain like a classical particle.

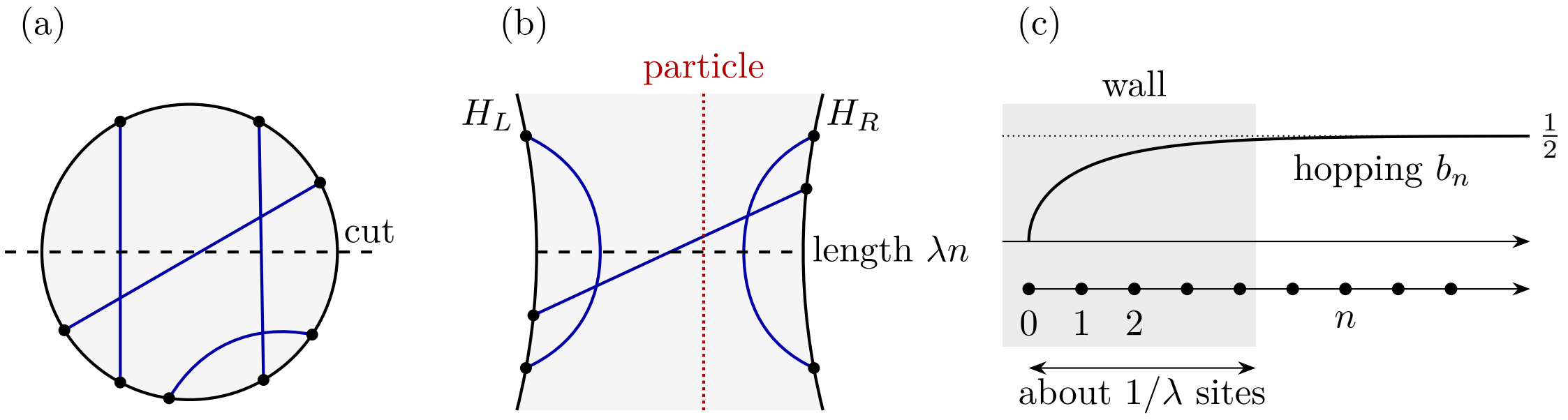
\begin{figure}[t]
\centering
\begin{tikzpicture}[>=Stealth,every node/.style={font=\small}]
\begin{scope}
\node[anchor=west] at (-1.75,2.15) {(a)};
\draw[thick,fill=black!4] (0,0) circle (1.4);
\foreach \a/\b in {212/28,242/118,300/62} {\draw[blue!65!black,thick] (\a:1.4) -- (\b:1.4);}
\draw[blue!65!black,thick] (262:1.4) to[bend left=35] (326:1.4);
\foreach \a in {212,28,242,118,300,62,262,326} {\fill (\a:1.4) circle (1.6pt);}
\draw[dashed,thick] (-1.75,0) -- (1.75,0);
\node[anchor=south west,inner sep=1pt] at (1.42,0.05) {cut};
\end{scope}
\begin{scope}[shift={(4.55,0)}]
\node[anchor=west] at (-1.75,2.15) {(b)};
\fill[black!4] (-1.45,-1.5) .. controls (-1.2,-0.5) and (-1.2,0.5) .. (-1.45,1.5) -- (1.45,1.5) .. controls (1.2,0.5) and (1.2,-0.5) .. (1.45,-1.5) -- cycle;
\draw[blue!65!black,thick] (-1.364,-1.1) to[out=25,in=-90] (-0.66,0) to[out=90,in=-25] (-1.364,1.1);
\draw[blue!65!black,thick] (1.364,-1.1) to[out=155,in=-90] (0.7,0) to[out=90,in=-155] (1.364,1.1);
\draw[blue!65!black,thick] (-1.293,-0.6) -- (1.293,0.6);
\draw[thick] (-1.45,-1.5) .. controls (-1.2,-0.5) and (-1.2,0.5) .. (-1.45,1.5);
\draw[thick] (1.45,-1.5) .. controls (1.2,-0.5) and (1.2,0.5) .. (1.45,1.5);
\foreach \x/\y in {-1.364/-1.1,-1.364/1.1,1.364/-1.1,1.364/1.1,-1.293/-0.6,1.293/0.6} {\fill (\x,\y) circle (1.6pt);}
\draw[thick,dashed] (-1.265,0) -- (1.265,0) node[anchor=west,inner sep=2pt] {length $\lambda n$};
\draw[red!70!black,thick,densely dotted] (0.32,-1.5) -- (0.32,1.5) node[above,inner sep=2pt] {particle};
\node[anchor=east,inner sep=2pt] at (-1.4,1.3) {$H_L$};
\node[anchor=west,inner sep=2pt] at (1.4,1.3) {$H_R$};
\end{scope}
\begin{scope}[shift={(7.95,-0.35)}]
\node[anchor=west] at (-0.25,2.5) {(c)};
\fill[black!8] (-0.25,-0.55) rectangle (2.15,1.75);
\draw[->] (-0.25,0.45) -- (4.75,0.45);
\draw[densely dotted] (-0.25,1.45) -- (4.75,1.45) node[anchor=west,inner sep=2pt] {$\tfrac12$};
\draw[thick] plot[domain=0:2.1794,samples=80] ({\x*\x},{0.45+sqrt(max(0,1-exp(-1.25*\x*\x)))});
\node[anchor=south,inner sep=2pt] at (1.0,1.75) {wall};
\node at (3.35,1.12) {hopping $b_n$};
\draw[->] (0,0) -- (4.75,0);
\foreach \i in {0,...,8} {\fill (0.5*\i,0) circle (1.7pt);}
\node[below] at (0,-0.08) {$0$}; \node[below] at (0.5,-0.08) {$1$}; \node[below] at (1.0,-0.08) {$2$};
\node[below] at (3.0,-0.08) {$n$};
\draw[<->] (0,-0.75) -- (2.15,-0.75) node[midway,below,inner sep=2pt] {about $1/\lambda$ sites};
\end{scope}
\end{tikzpicture}
\caption{Chords, bridge and chain. (a) The average over the couplings joins the insertions of the Hamiltonian (dots) in pairs, and every crossing of two chords carries the weight $q$. A cut through the diagram (dashed) defines a state labelled by the number of crossed chords, here $n=3$. (b) The same cut, with the chords that cross the cut, is a bridge between the two boundaries, on which the Hamiltonians $H_L$ and $H_R$ act, and the length of the bridge is $\lambda n$. A matter particle crosses the bridge on a worldline of its own (dotted), and an end-of-the-world brane replaces one of the two boundaries. (c) The Hamiltonian opens or closes one chord, so the number of chords is the position on a chain. The hopping grows over about $1/\lambda$ sites and then levels off, and this stretch is the wall. A brane or a particle changes the chain near its start.}
\label{fig:chords}
\end{figure}

\paragraph{Chords and length.}
The SYK model describes $N$ fermions with random couplings among groups of $p$ of them \cite{SY1993,MS2016}. In its double-scaled limit $N\to\infty$ while $p$ grows as $\sqrt{\lambda N/2}$ at fixed $\lambda$, and the moments of the Hamiltonian reduce to counting chord diagrams \cite{CGH2017,BNS2018,BINT2019}. A chord pairs two insertions of the Hamiltonian, and each crossing of two chords carries the weight $q=\ee^{-\lambda}$. Cutting a diagram open gives states $\ket n$ with $n$ open chords (figure~\ref{fig:chords}). The state $\ket0$ without chords is the infinite-temperature thermofield double, because $\bra0H^k\ket0$ is the averaged normalized trace of $H^k$. The Krylov chain of $\ket0$ is the chain of chord states. The Hamiltonian opens a new chord or closes one of the $n$ open chords. A chord that crosses $j$ others while closing carries the weight $q^j$, so for a Hamiltonian of unit variance, $\bra0H^2\ket0=1$, the hoppings are $b_n^2=1+q+\dots+q^{n-1}=(1-q^n)/(1-q)$. In units of half the bandwidth, $E_w=2/\sqrt{1-q}$,
\begin{equation}\label{eq:chordchain}
a_n=0,\qquad b_n=\tfrac12\sqrt{1-q^n}\qquad(n\ge1).
\end{equation}
The number of chords measures a length. A particle of weight $h$ that crosses the bridge picks up a factor $q^h$ from every open chord, in all $\ee^{-h\lambda n}$, the weight of a path of length $\lambda n$. In \emph{sine-dilaton gravity}, a two-dimensional dilaton gravity with a periodic potential proposed as the gravitational (bulk) dual of DSSYK, $\lambda\hat n$ is the length of the Einstein--Rosen bridge between the two boundaries, measured in a locally rescaled metric \cite{BMP2025,Lin2022}, and a factor $\lambda$ corresponds to one loop in the bulk.

\paragraph{Units and the origin of the length.}
Energies are measured in units of $E_w$ and times in units of $1/E_w$. Inverse temperatures $\beta$ refer to the Hamiltonian of unit variance, so the thermal weight is $\ee^{-\beta E_w\cos\theta}$. The two boundary Hamiltonians act alike on states without matter, and $t$ is the sum $t_L+t_R$ of the two boundary times. The limit $N\to\infty$ is taken first, so the chain has no end, and late times are $t\gg1/\lambda$, after the bridge has left the wall. Section~\ref{sec:finite} asks what remains of these limits in a finite system. The length is defined up to an additive renormalization. In DSSYK the state without chords fixes the origin, while a computation in the bulk may place the origin elsewhere. We quote the constants of $\hat n$, and multiplication by $\lambda$ gives the constants of the length. Two quantities do not depend on the origin, the growth of the bridge from the moment of time symmetry at $t=0$ and the difference between the constants of two states.

The chain~\eqref{eq:chordchain} has a short-range wall. The hoppings approach $\tfrac12$ as $q^n$. The orthogonal polynomials of this chain are the \emph{continuous $q$-Hermite polynomials}, and the energy distribution is the weight of these polynomials,
\begin{equation}\label{eq:qhermite}
f(\theta)=\frac{(q;q)_\infty}{2\pi}\,\big|(\ee^{2\ii\theta};q)_\infty\big|^2,\qquad (a;q)_\infty=\prod_{k\ge0}(1-aq^k),
\end{equation}
where $(a;q)_\infty$ is the \emph{$q$-Pochhammer symbol}, and $(a;q)_k$ below is the product of its first $k$ factors. The density vanishes like $\sin^2\theta$ at both edges \cite{Ismail2005}. At $q=0$ the chain is uniform and the lag is one site. As $\lambda\to0$ the hoppings grow slowly over a range of order $1/\lambda$ sites, and the constant builds up in this range.

\paragraph{The classical bridge.}
At small $\lambda$ with $\lambda n$ fixed the chord number moves classically. At the energy $\cos\theta=2b(n)\cos k$, with $k$ the lattice momentum, the local velocity is $\dot n=2b(n)\sin k=(4b(n)^2-\cos^2\theta)^{1/2}$, which is $(\sin^2\theta-q^n)^{1/2}$ here. The bridge is shortest at its turning point $n_*=-\tfrac2\lambda\ln\sin\theta$, where $q^n=\sin^2\theta$. The state without chords is real in the chord basis, so the classical motion of each of its energy components is symmetric under time reversal, and at $t=0$ the component is at its turning point.\footnote{Components away from the centre of the band start at $n_*>0$ and have an exponentially small weight in this state.} The trajectory from the turning point and the resulting late-time constant of the length are
\begin{equation}\label{eq:classicalconst}
\begin{gathered}
\lambda\,\big(n(t)-n_*\big)=2\ln\cosh\!\Big(\frac{\lambda t\sin\theta}2\Big)\longrightarrow\lambda t\sin\theta-2\ln2,\\
\lambda\,\Delta_{\rm cl}(\theta)=-2\ln\sin\theta-2\ln2=-2\ln(2\sin\theta).
\end{gathered}
\end{equation}
Both parts of the classical constant are visible. The minimal length $-2\ln\sin\theta$ is the length of the bridge at its time-symmetric moment. The fixed deficit $2\ln2$, the same at every energy and therefore at every temperature, is the length by which the bridge falls behind uniform motion while accelerating through a range of order $1/\lambda$ chords, where the hopping has not yet reached the uniform value. The minimal length and the deficit together make up the classical constant of the length \cite{RSSS2023}. The acceleration region is the wall of section~\ref{sec:wall}, and the turning point is the place from which a classical packet of energy $\cos\theta$ starts. As a time the deficit is $2\ln2/(\lambda\sin\theta)$, and $\lambda\sin\theta$ sets the inverse duration of the acceleration. The constant itself is negative in the middle of the band and positive for $\sin\theta<\tfrac12$, where the bridge starts longer than $2\ln2$.

\subsection{The exact late-time length}\label{sec:exact}\label{sec:temp}

The classical motion gives the constant to leading order in $\lambda$. The phase of the chord chain gives the exact constant, first at one energy and then at infinite and at finite temperature.

\begin{figure}[t]
\centering
\includegraphics[width=\textwidth]{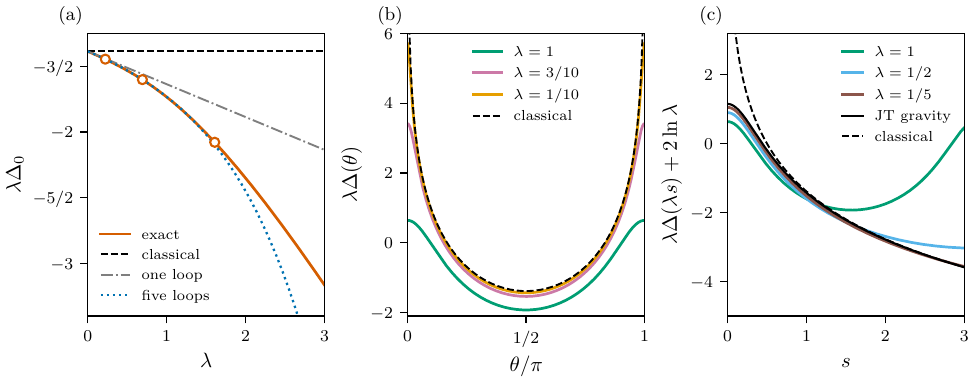}
\caption{The late-time constant of the wormhole length in DSSYK. (a) At infinite temperature, the exact constant of equation~\eqref{eq:c0} (solid), the classical value, the partial sums of equation~\eqref{eq:c0exp} through one and five loops, and exact dynamics at $q=\tfrac15,\tfrac12,\tfrac45$ (circles). (b) At fixed energy, the exact constant $-\chi'$ of equation~\eqref{eq:qdigamma} in units of the length, approaching the classical constant away from the band edges as $\lambda\to0$. (c) At the angle $\lambda s$ from a band edge the shifted constant $\lambda\Delta(\lambda s)+2\ln\lambda$ converges to $-2\,\mathrm{Re}\,\psi(2\ii s)$, minus the lag at the exponential wall of JT gravity, which departs from the classical value $-2\ln(2s)$ at low energy. The curve for $\lambda=1$ turns up at $s=\tfrac\pi2$, where the angle $\lambda s$ reaches the centre of the band.}
\label{fig:dssyk}
\end{figure}

\paragraph{Fixed energy.}
An energy eigenstate does not move, so a constant at fixed energy means the contribution of one energy component, the constant of a wave packet with a narrow range of energies around $\cos\theta$ that is followed on the chord chain. This constant is minus the lag of the chord chain, $\Delta(\theta)=-\chi'(\theta)$. Equation~\eqref{eq:qhermite} gives the emission amplitude $D\propto(z^2;q)_\infty=(1-z^2)(qz^2;q)_\infty$. The first factor is the amplitude of the uniform chain, with the lag of one site. With $\ln(qz^2;q)_\infty=-\sum_{j\ge1}q^jz^{2j}/[j(1-q^j)]$ the second factor adds a series, which sums to $\psi_q$, the logarithmic derivative of the $q$-Gamma function $\Gamma_q(x)=(1-q)^{1-x}(q;q)_\infty/(q^x;q)_\infty$,
\begin{equation}\label{eq:qdigamma}
\Delta(\theta)=-\chi'(\theta)=-1+2\sum_{j\ge1}\frac{q^j}{1-q^j}\cos2j\theta
=-\frac2\lambda\Big[\Rea\psi_q\!\Big(-\frac{2\ii\theta}\lambda\Big)+\ln(1-q)\Big].
\end{equation}
The second form shows what kind of wall the bridge meets. For an exponential potential in ordinary quantum mechanics the reflection amplitude is a ratio of Gamma functions. The hopping $\tfrac12(1-q^n)^{1/2}$ also approaches its limit exponentially, and the reflection amplitude of the chord chain is the same ratio with $q$-Gamma functions, $\ee^{-2\ii\chi}=(1-q)^{-4\ii\theta/\lambda}\,\Gamma_q(-2\ii\theta/\lambda)/\Gamma_q(2\ii\theta/\lambda)$.\footnote{At $z=\ee^{\ii\theta}$ the square $z^2$ is $q^x$ with $x=-2\ii\theta/\lambda$, so $D\propto(1-q)^{2\ii\theta/\lambda}/\Gamma_q(-2\ii\theta/\lambda)$.} Summed over $j$ first, the series is $\Delta(\theta)=-1+2\sum_{n\ge1}\Rea\,(\ee^{n\lambda-2\ii\theta}-1)^{-1}$, and at small $\lambda$ the Euler--Maclaurin formula for the sum over $n$ gives, at a fixed distance from the band edges,
\begin{equation}\label{eq:cexp}
\lambda\,\Delta(\theta)=-2\ln(2\sin\theta)-\frac\lambda2-\frac{\lambda^2}{24\sin^2\theta}-\frac{\lambda^4(3-2\sin^2\theta)}{2880\sin^4\theta}+O(\lambda^6).
\end{equation}
The first term is the classical constant~\eqref{eq:classicalconst}, and the second is a one-loop shift that does not depend on the energy. The shift arises because the hopping $b_n$ sits on the link between the sites $n-1$ and $n$, so the classical motion describes $n+\tfrac12$, and a length renormalized as $\lambda(\hat n+\tfrac12)$ has no such term. The remaining terms come from the curvature of the wall. The expansion breaks down near the band edges, where the exact lag stays finite while the classical one diverges (figure~\ref{fig:dssyk}(b)).

\paragraph{Infinite temperature.}
For the state without chords the constant, which we call $\Delta_0$, is the average of $\Delta(\theta)$ in the density~\eqref{eq:qhermite}. Jacobi's triple product identity expands this density in a Fourier series with $\avg{\cos2m\theta}=\tfrac12(-1)^mq^{m(m-1)/2}(1+q^m)$, and the average of equation~\eqref{eq:qdigamma} collapses to a single series. The image source of proposition~\ref{prop:lag}(b), with $D_{2k}\propto(-1)^kq^{k(k-1)/2}/(q;q)_k$ from Euler's expansion of $(z^2;q)_\infty$, gives a second series,
\begin{equation}\label{eq:c0}
\Delta_0=-1+\sum_{m\ge1}(-1)^m\,q^{m(m+1)/2}\,\frac{1+q^m}{1-q^m}=-(q;q)_\infty\sum_{k\ge1}\frac{k\,q^{k(k-1)}}{(q;q)_k^2}.
\end{equation}
In the second form the image source sits on the sites $0,-2,-4,\dots$, with the weight $\tfrac12(q;q)_\infty\,q^{k(k-1)}/(q;q)_k^2$ on the site $-2k$, and the constant is minus the mean distance of the source, so $\Delta_0<0$ at every $q$. At small $\lambda$ the source is spread over about $1/\sqrt\lambda$ sites around its mean distance $2\ln2/\lambda$. In units of the length the source becomes sharp as $\lambda\to0$, and the bridge grows as if from the initial length $-2\ln2$. The expansion in $\lambda$,
\begin{equation}\label{eq:c0exp}
\lambda\,\Delta_0=-2\ln2-\frac\lambda4-\frac{7\lambda^2}{96}-\frac{\lambda^3}{64}-\frac{211\lambda^4}{46080}-\frac{7\lambda^5}{3072}-\dots,
\end{equation}
agrees with the five loops known before (section~\ref{sec:intro}), and appendix~\ref{app:dssyk} gives every further coefficient. The first two terms of the expansion have a direct origin. At small $\lambda$ the infinite-temperature state sits at the centre of the band with a Gaussian variance $\avg{(\theta-\tfrac\pi2)^2}=\lambda/4$, so the classical constant $-2\ln(2\sin\theta)$ contributes $-2\ln2$ at the centre and $+\lambda/4$ from the variance, and the one-loop shift of equation~\eqref{eq:cexp} adds $-\lambda/2$.

Table~\ref{tab:infinite} compares the lag with its classical value and with the least lag~\eqref{eq:optimal} that any wall allows at the same growth rate. At $q=\tfrac12$ the lag of the bridge exceeds the least lag by a quarter. At weak coupling the excess grows. The growth rate $v$ of the bridge then falls short of one by $1-v\simeq\lambda/8$. At this growth rate equation~\eqref{eq:speed-ends-lead} gives the least lag $4|a_{\rm Ai}|^{3/2}/(3\sqrt{3\lambda})\simeq2.752\,\lambda^{-1/2}$, while the bridge lags by $2\ln2/\lambda$. The excess belongs to the Gaussian distribution of energies at infinite temperature, which is not the distribution with the least lag (figure~\ref{fig:speed-cost}). Figure~\ref{fig:dssyk}(a) compares the exact constant with its expansion and with exact dynamics.

\begin{table}[t]
\centering
\small
\begin{tabular}{@{}cccccc@{}}
\toprule
$q$ & growth rate $v$ & lag $-\Delta_0$ & classical lag $2\ln2/\lambda$ & least lag at $v$ & variance, term of order $t^0$\\
\midrule
$1/5$ & $0.882586$ & $1.291398$ & $0.8614$ & $0.9885$ & $0.8754$\\
$1/2$ & $0.930800$ & $2.310681$ & $2$ & $1.8504$ & $1.8424$\\
$4/5$ & $0.974006$ & $6.479674$ & $6.2126$ & $4.1962$ & $4.8703$\\
\bottomrule
\end{tabular}
\caption{The wormhole at infinite temperature, in units of one chord. The growth rate is the average of $\sin\theta$ (equation~\eqref{eq:velocity}), the lag follows from equation~\eqref{eq:c0}, the least lag at the same growth rate from equation~\eqref{eq:optimal}, and the last column is the time-independent term of the variance~\eqref{eq:lengthvar}.}
\label{tab:infinite}
\end{table}

\paragraph{Finite temperature.}
At inverse temperature $\beta$ the thermofield double $\ket\beta\propto\ee^{-\beta H/2}\ket0$, the Hartle--Hawking state of the bridge, is the infinite-temperature state after Euclidean evolution, and the length of the bridge is measured in the chord basis, the Krylov basis of the reference state $\ket0$. Part (c) of proposition~\ref{prop:lag} applies with $Q\propto\ee^{-\beta E_wx/2}$. The growth rate is $v_\beta=\avg{\sin\theta}_\beta$, and the late-time constant of the chord number is the thermal average of the constant at fixed energy,
\begin{equation}\label{eq:cbeta}
\Dbar_\beta=\avg{\Delta(\theta)}_\beta=-1+2\sum_{j\ge1}\frac{q^j}{1-q^j}\,\avg{\cos2j\theta}_\beta ,\qquad \avg{\cdot}_\beta\propto\int_0^\pi(\cdot)\,\ee^{-\beta E_w\cos\theta}f(\theta)\,\dd\theta ,
\end{equation}
exact at every $q$ and every temperature.\footnote{The same formulas hold in every charge sector of the complex SYK model, whose fermions carry a conserved charge. A sector of charge density $\mathcal Q$, $|\mathcal Q|<\tfrac12$, has a chord chain of the form~\eqref{eq:chordchain} with a rescaled time and the coupling $\lambda_{\mathcal Q}=\lambda_0/(1-4\mathcal Q^2)$, with $\lambda_0$ the coupling at zero charge \cite{BNR2021,FKN2026}. The constant $\Delta_0$ of the sector therefore rises with the charge, from about $-2\ln2/\lambda_0$ at small $\lambda_0$ to the value $-1$ of the uniform chain as $|\mathcal Q|\to\tfrac12$. With a chemical potential the mean chord number averages the sectors, and by the concavity of section~\ref{sec:statement} the complexity of the grand-canonical state on its own chain is at least the average of the complexities of the sectors.} The thermal moments are ratios of sums of modified Bessel functions (appendix~\ref{app:dssyk}). At small $\lambda$ the thermal weight is, to leading order, $\exp\big\{-\tfrac2\lambda\big[\vartheta^2-\beta\sqrt\lambda\,\sin\vartheta\big]\big\}$ with $\vartheta=\theta-\tfrac\pi2$. For fixed $\beta\sqrt\lambda=2u/\cos u$ with $u\in(0,\tfrac\pi2)$ the maximum lies at $\vartheta=u$, the energy $-\sin u$, so that $u$ runs from $0$ at infinite temperature to $\tfrac\pi2$ at the lower edge ($2u/\pi$ is the parameter that interpolates between weak and strong coupling in the SYK model at large $p$ \cite{MS2016}), and
\begin{equation}\label{eq:oneloop}
\begin{aligned}
\lambda\,\Dbar_\beta&=-2\ln(2\cos u)+\lambda\,\Dbar^{(1)}(u)+O(\lambda^2),\\
\Dbar^{(1)}(u)&=-\frac1{4(1+u\tan u)}\Big[\frac1{\cos^2u}+1-\frac1{1+u\tan u}\Big].
\end{aligned}
\end{equation}
The first term is the classical constant~\eqref{eq:classicalconst} at the thermal energy, and $\Dbar^{(1)}(u)$ equals the late-time constant of the one-loop length, which is known as a function of time \cite{AB2026b} from the one-loop two-point function \cite{OS2023,GNV2023}. The exact formula contains every further loop.

For $\beta>0$ the constant $\Dbar_\beta$ increases strictly with $\beta$ (appendix~\ref{app:dssyk}). On cooling the bridge starts longer, and the initial length grows faster than the distance by which the bridge falls behind. As $\beta\to\infty$ the constant tends to the edge value $\Delta(\pi)=-1+2\sum_{j\ge1}q^j/(1-q^j)$, which is positive for $q$ above the root $q_c\simeq0.2783$ of $2\sum_{j\ge1}q^j/(1-q^j)=1$. For $q>q_c$ the constant therefore vanishes at one finite temperature, where the initial length of the bridge makes up for the distance lost while the bridge accelerates. For $q=\tfrac12$, where $E_w=2\sqrt2$, the constant vanishes at $\beta\simeq8.400$. The constant can be positive because the thermal state is followed here on the chain of the infinite-temperature state, while proposition~\ref{prop:lag}(b) bounds the constant of a state on its own chain.

\paragraph{The force on the bridge.}
In DSSYK the force of the wall is itself an observable. Since $b_{n+1}^2-b_n^2=\tfrac14(1-q)\,q^n$, the equation of motion~\eqref{eq:force} becomes a Liouville equation for operators \cite{AB2026},
\begin{equation}\label{eq:liouville}
\frac{\dd^2\hat n}{\dd t^2}=\tfrac12(1-q)\,q^{\hat n}.
\end{equation}
The right side contains $\ee^{-\lambda\hat n}$, whose thermal mean $G_\beta(t)=\avg{q^{\hat n}}_{\beta,t}$ is the two-point function of a matter operator with one insertion at each end of the bridge. The chord of this operator crosses every chord of the bridge with the factor $q$ \cite{BINT2019}. In the notation of section~\ref{sec:matter} this probe has the weight $h=1$, the weight of a chord of the Hamiltonian. The correlator of this probe accelerates the bridge, and the growth rate and the late-time constant of the bridge are moments of the correlator,
\begin{equation}\label{eq:probe}
v_\beta=\tfrac12(1-q)\int_0^\infty G_\beta(t)\,\dd t,\qquad\Dbar_\beta-\nbar_\beta(0)=-\tfrac12(1-q)\int_0^\infty t\,G_\beta(t)\,\dd t .
\end{equation}
The second relation does not depend on the origin of the length and says how far the bridge falls behind free motion from the moment of time symmetry. Section~\ref{sec:jt} evaluates this deficit in the quantum regime.\footnote{The initial length $\lambda\nbar_\beta(0)$ is a sum over chord states whose expansion in $\lambda$ is known through three loops \cite{AB2026b}.} The force is positive, so the growth rate increases monotonically to $v_\beta$ at every temperature, and the length approaches the line $v_\beta t+\Dbar_\beta$ from above. At infinite temperature $f_\pm=\tfrac2\pi(q;q)_\infty^3$, and by equation~\eqref{eq:approach} the remaining distance at late times is $(q;q)_\infty^3/(\pi t)$. At small $\lambda$ the factor $(q;q)_\infty^3$ is exponentially small, and the constant is reached as soon as the bridge has left the wall.

\paragraph{Fluctuations of the length.}
The image source also says how sharp the length is. By equation~\eqref{eq:variance} the variance of the chord number at late times is
\begin{equation}\label{eq:lengthvar}
\begin{gathered}
\avg{\hat n^2}_t-\avg{\hat n}_t^2=\Big(\frac{3+q}4-v^2\Big)\,t^2+2\,\Cov\big(\sin\theta,\Delta(\theta)\big)\,t+\sigma_{\rm im}^2-\frac{2v}\pi\,(q;q)_\infty^3+o(1),\\
\sigma_{\rm im}^2=2\,(q;q)_\infty\sum_{k\ge1}\frac{k^2\,q^{k(k-1)}}{(q;q)_k^2}-\Delta_0^2 ,
\end{gathered}
\end{equation}
exact for $0<q<1$. The time-independent term (last column of table~\ref{tab:infinite}) is the variance of the image source less a term from the band edges, which is exponentially small at small $\lambda$, of the order $\ee^{-\pi^2/2\lambda}$ that a loop expansion does not see. At small $\lambda$ the variance of the source is $\sigma_{\rm im}^2=\tfrac1\lambda+\tfrac38+\tfrac\lambda{16}-\tfrac{\lambda^3}{192}+O(\lambda^4)$, and the leading term is the least value that the Gaussian energy distribution of variance $\tfrac\lambda4$ allows. The expansion of equation~\eqref{eq:lengthvar} at small $\lambda$ contains the four loops of the variance known before, and equation~\eqref{eq:thirdcumulant} contains the three loops of the third cumulant (section~\ref{sec:intro}). The length $\lambda\hat n$ of the bridge is therefore sharp up to fluctuations of order $\sqrt\lambda$, the width of the image source, until the ballistic term takes over at times of order $\lambda^{-3/2}$. At finite temperature equation~\eqref{eq:variance} applies with thermal averages, and the term from the band edges is no longer small for a cold state.

\subsection{JT gravity}\label{sec:jt}

At low energies the chord chain becomes a particle that meets an exponential wall. Here the quantum nature of a cold bridge changes the constant most.

\paragraph{The exponential wall.}
DSSYK reduces to JT gravity near the lower edge of the band, $\theta=\pi-\lambda s$ with $\lambda\to0$ at fixed $s$. The renormalized length of JT gravity is $\ell=\lambda\hat n+2\ln\lambda$, so that $b_n\simeq\tfrac12-\tfrac14\lambda^2\ee^{-\ell}$. We write $p_n=(-1)^n\varphi(\ell)$, where $\varphi$ is the wave function of the length at a fixed energy. The chord recursion becomes $(1+\cos\theta)\,\varphi=\tfrac12\lambda^2\,(-\varphi''+\ee^{-\ell}\varphi)$, the Schr\"odinger equation with the Hamiltonian $H_{\rm JT}=-\partial_\ell^2+\ee^{-\ell}$ at the energy $s^2$, a particle that meets an exponential wall. The function $\psi_q$ becomes the digamma function $\psi$, and since $\Delta(\pi-\theta)=\Delta(\theta)$ an Euler--Maclaurin summation of equation~\eqref{eq:qdigamma} gives (appendix~\ref{app:DS})
\begin{equation}\label{eq:jt}
\lambda\,\Delta(\lambda s)+2\ln\lambda=-2\Rea\psi(2\ii s)-\frac\lambda2+\lambda^2\Big(\frac{s^2}3-\frac1{72}\Big)+O(\lambda^4).
\end{equation}
The leading term is minus the lag of the exponential wall. Far from the wall the eigenfunctions of $H_{\rm JT}$, the modified Bessel functions $K_{2\ii s}(2\ee^{-\ell/2})$, tend to $\tfrac12\big[\Gamma(2\ii s)\,\ee^{\ii s\ell}+\Gamma(-2\ii s)\,\ee^{-\ii s\ell}\big]$, so the outgoing wave has the lag $\partial_s\arg\Gamma(2\ii s)=2\Rea\psi(2\ii s)$. The reflection amplitude $\Gamma(2\ii s)/\Gamma(-2\ii s)$ and the matrix elements that fix the constant are known in JT gravity \cite{HJ2018,Yang2018,IMS2021}, as are the position of a single energy component \cite{Basu2026}, the mean length with its topological corrections \cite{Sato2025} and the variance of the length \cite{IMS2021,ABK2022}. Equation~\eqref{eq:jt} identifies the constant as minus the lag of an emission from the exponential wall and gives the corrections at finite $\lambda$. At low energies the quantum constant departs from the classical value $-2\ln(2s)$, which has been used for the late-time length \cite{SY2022}, and tends to $2\gamma_{\rm E}$, with $\gamma_{\rm E}$ Euler's constant, while the classical value diverges (figure~\ref{fig:dssyk}(c)). The lag also counts states in the continuum. With the eigenfunctions $\varphi_s(\ell)$ of $H_{\rm JT}$ at the energy $s^2$, normalized to $\delta(s-s')$,
\begin{equation}\label{eq:jtcount}
\pi\int_{-\infty}^{\ell}\varphi_s(\ell')^2\,\dd\ell'=\ell+2\Rea\psi(2\ii s)+\frac{\sin\big[2s\ell+2\arg\Gamma(2\ii s)\big]}{2s}+O(\ee^{-\ell}),
\end{equation}
which is equation~\eqref{eq:friedel} for the exponential wall. The states with a bridge shorter than $\ell$ exceed a uniform count by the lag of the wall.

\paragraph{A cold bridge.}
At finite temperature the constant is averaged over the thermal distribution of JT gravity, with the density of states $s\sinh(2\pi s)$ of the \emph{Schwarzian theory}, the boundary description of JT gravity \cite{SW2017},
\begin{equation}\label{eq:jtbeta}
\lambda\,\Dbar_\beta+2\ln\lambda\longrightarrow\Dbar_{\rm JT}(\beta_{\rm J})=\int_0^\infty\big(-2\Rea\psi(2\ii s)\big)\,\rho_{\rm JT}(s)\,\dd s,\qquad\beta_{\rm J}=\beta\lambda^{3/2},
\end{equation}
where $\rho_{\rm JT}(s)=Z_{\rm JT}(\beta_{\rm J})^{-1}\,s\sinh(2\pi s)\,\ee^{-\beta_{\rm J}s^2}$ is the normalized distribution and $Z_{\rm JT}(\beta_{\rm J})=\tfrac12(\pi/\beta_{\rm J})^{3/2}\ee^{\pi^2/\beta_{\rm J}}$. A hot bridge, $\beta_{\rm J}\ll1$, has the classical constant $2\ln(\beta_{\rm J}/2\pi)$ of its thermal energy $s=\pi/\beta_{\rm J}$. For a cold bridge, $\beta_{\rm J}\gg1$, the constant approaches $2\gamma_{\rm E}$ as $2\gamma_{\rm E}-12\,\zeta(3)/\beta_{\rm J}$. Appendix~\ref{app:DS} gives the corrections through second order in $\lambda$.

\begin{figure}[t]
\centering
\includegraphics[width=0.62\textwidth]{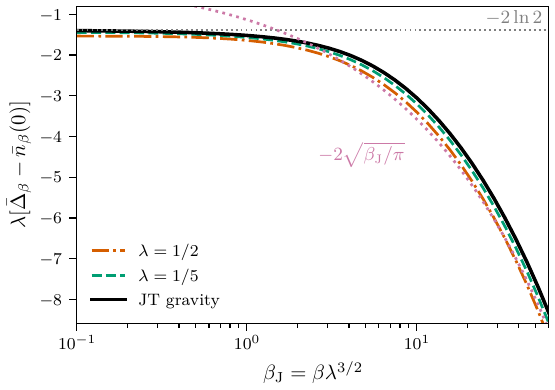}
\caption{Minus the distance by which the wormhole falls behind free motion from the moment of time symmetry, $\lambda[\Dbar_\beta-\nbar_\beta(0)]$, against the inverse temperature in JT units. The deficit does not depend on how the length is renormalized. A hot bridge has the classical deficit $2\ln2$ (grey), and a cold bridge falls behind by $2\sqrt{\beta_{\rm J}/\pi}$, the leading part of its quantum-mechanical initial length (dotted, equation~\eqref{eq:deficit}). The solid line is JT gravity and the other two are DSSYK at $\lambda=\tfrac12$ and $\tfrac15$, from exact diagonalization of the chord chain.}
\label{fig:deficit}
\end{figure}

The growth of the bridge from $t=0$ shows where the classical picture fails. A hot bridge starts at rest at its turning point and ends $2\ln2$ behind free motion. A cold bridge is a quantum object already at $t=0$. Beyond the wall the components of low energy have the waves $\sin s(\ell-2\gamma_{\rm E})$, with the amplitudes $\sqrt{\rho_{\rm JT}}\propto s\,\ee^{-\beta_{\rm J}s^2/2}$, and add up to the wave function $\propto(\ell-2\gamma_{\rm E})\,\ee^{-(\ell-2\gamma_{\rm E})^2/2\beta_{\rm J}}$, with the mean length $2\gamma_{\rm E}+2\sqrt{\beta_{\rm J}/\pi}$ and a spread of the same order $\sqrt{\beta_{\rm J}}$. Half of this wave first moves towards the wall and has to be reflected, so the bridge falls behind by $2\sqrt{\beta_{\rm J}/\pi}$, the leading part of the initial length at large $\beta_{\rm J}$,
\begin{equation}\label{eq:deficit}
\Dbar_{\rm JT}(\beta_{\rm J})-\avg\ell_{t=0}\longrightarrow
\begin{cases}
-2\ln2 & (\beta_{\rm J}\to0),\\[2pt]
-2\sqrt{\beta_{\rm J}/\pi} & (\beta_{\rm J}\to\infty)
\end{cases}
\end{equation}
to leading order in each limit. The deficit is twice the classical $2\ln2$ at $\beta_{\rm J}\simeq8.376$ and four times the classical value at $\beta_{\rm J}\simeq28.79$ (figure~\ref{fig:deficit}). By equation~\eqref{eq:probe} the deficit is also a moment of the correlator of a probe, so the growth of the deficit measures how much longer a cold bridge remains within reach of the wall.

JT gravity itself gives the same constants without a limit $\lambda\to0$ (appendix~\ref{app:DS}). In the JT time $\tau=\tfrac12\lambda^2t$, conjugate to $s^2$, the mean length grows with twice the thermal mean $\avg s_{\beta_{\rm J}}$ of $s$ and approaches its asymptote as
\begin{equation}\label{eq:jtapproach}
\avg{\ell(\tau)}-2\avg s_{\beta_{\rm J}}\tau-\Dbar_{\rm JT}(\beta_{\rm J})\simeq\frac\pi{4\,Z_{\rm JT}(\beta_{\rm J})\,\tau}.
\end{equation}
The remaining distance grows as the bridge is cooled, so a cold bridge also reaches its constant later. The variance of the length in JT gravity is given in appendix~\ref{app:DS} (equation~\eqref{eq:jtvar}).

\subsection{Complexity against length}\label{sec:fixed}\label{sec:own}

Is the length of the bridge the complexity of its state? The answer depends on the state from which complexity is counted.

\begin{figure}[t]
\centering
\includegraphics[width=0.94\textwidth]{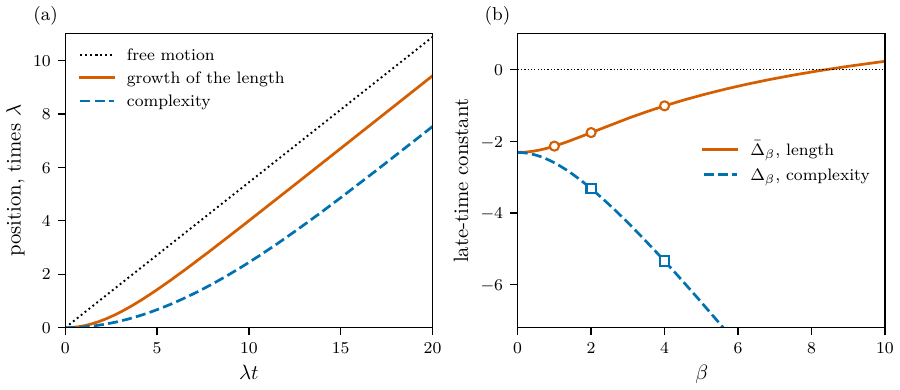}
\caption{Complexity against length. (a) Growth of the bridge, $\lambda[\nbar_\beta(t)-\nbar_\beta(0)]$, and spread complexity of the thermofield double on its own chain, $\lambda K_\beta(t)$, at $\lambda=\tfrac1{10}$ and $u=1$, that is $\beta\sqrt\lambda=2/\cos1$, from exact dynamics. The dotted line is free motion at the velocity $v_\beta$. Length and complexity both grow at this rate, and the complexity stays behind. (b) The constants $\Dbar_\beta$ of the length (equation~\eqref{eq:cbeta}) and $\Delta_\beta$ of the complexity (equation~\eqref{eq:coollate}) at $q=\tfrac12$ against the inverse temperature. Lines are the closed forms, circles and squares exact dynamics. The line of the complexity continues below the frame.}
\label{fig:ens}
\end{figure}

\paragraph{The thermofield double.}
At infinite temperature the spread complexity of the thermofield double is the chord number, and in this sense complexity is length. At finite temperature the answer depends on the reference state. Counted from the infinite-temperature state, with the Euclidean preparation included, the complexity is the position $\nbar_\beta$ in the chord basis and equals the length \cite{HPS2025}. The complexity of the thermofield double on its own Krylov chain is a different quantity, whose growth in the classical limit was computed numerically in \cite{BFHRS2026}. Equation~\eqref{eq:coolid} relates the two complexities at every time, and at late times the constants differ by $\Delta_\beta-\Dbar_\beta=\tfrac\beta2\avg H_\beta$, with the energy measured from the centre of the band. For $\beta>0$ the mean energy is negative, and the complexity lags behind the chord number. The difference is already classical, $\lambda(\Delta_\beta-\Dbar_\beta)\to-2u\tan u$, and grows as the state is cooled. Compared with the growth of the bridge since $t=0$, the complexity ends lower by $2(u\tan u+\ln\cos u)$ in units of the length, and the two curves of figure~\ref{fig:ens}(a) become parallel at this distance. The reason is, as in section~\ref{sec:cooling}, the smaller first hopping of the thermal chain, whose square is reduced classically by the factor $\cos^2u/(1+u\tan u)$. Figure~\ref{fig:ens}(b) shows both constants at $q=\tfrac12$.

In JT gravity the two positions grow with different powers of the time. The JT Hamiltonian has no upper band edge, and the thermal weight of the high energies falls off exponentially. The hoppings and the on-site energies of the state's own chain then rise linearly without end, and the velocity of each energy component rises as the square root of the depth. The complexity therefore grows quadratically \cite{BCMW2022}, while the length grows linearly. DSSYK shows how the contrast arises. The hoppings of the thermal chain grow at first as $\lambda^2n/(2\beta_{\rm J})$ and level off only after a number of sites of order $\beta_{\rm J}/\lambda^2$, and the constants differ by $\lambda(\Delta_\beta-\Dbar_\beta)\simeq-\beta_{\rm J}/\lambda$, which diverges as $\lambda\to0$. In gravity the complexity of the thermofield double is therefore a length only as a position on the chain of a common reference state, the infinite-temperature state, which JT gravity by itself does not contain. The two constants also respond differently to a change of the state. By equation~\eqref{eq:dispersion} the constant of the length is linear in the energy distribution of the state, and the constant of the complexity depends on the logarithm of this distribution.

\paragraph{Bridges of fixed length.}
A state $\ket r$ with exactly $r$ chords is a bridge of fixed initial length. The complexity of this state at late times is the growth of the bridge, $K_r=\nbar_r-r+o(1)$ by equation~\eqref{eq:launch}, so here complexity and length agree again. The complexity of a longer bridge rises faster at first and more slowly at late times, because the energies of the state are spread more widely over the band, while the length rises more slowly at both stages \cite{MC2026b}. The constant of the length is $\Dbar_r=\avg{\Delta(\theta)}_r$, with moments that are finite sums (equation~\eqref{eq:rogers}). At small $\lambda$ with $\lambda r$ fixed the length follows the classical orbits that pass through $\lambda r$ at $t=0$ with a random velocity (equation~\eqref{eq:classical-launch}). The constant is the average of the classical constant~\eqref{eq:classicalconst} over these orbits, $\lambda\Dbar_r\to-2\ln(1+\ee^{-\lambda r/2})$. In units of the length the constant thus rises from $-2\ln2$ for the infinite-temperature state to zero for a long bridge. One chord remains as a correction of order $\lambda$, because equation~\eqref{eq:levinson} gives $\Dbar_r\to-1$. The state is a superposition of a growing and a shrinking bridge, and the shrinking part meets the wall and returns.

\begin{figure}[t]
\centering
\includegraphics[width=0.97\textwidth]{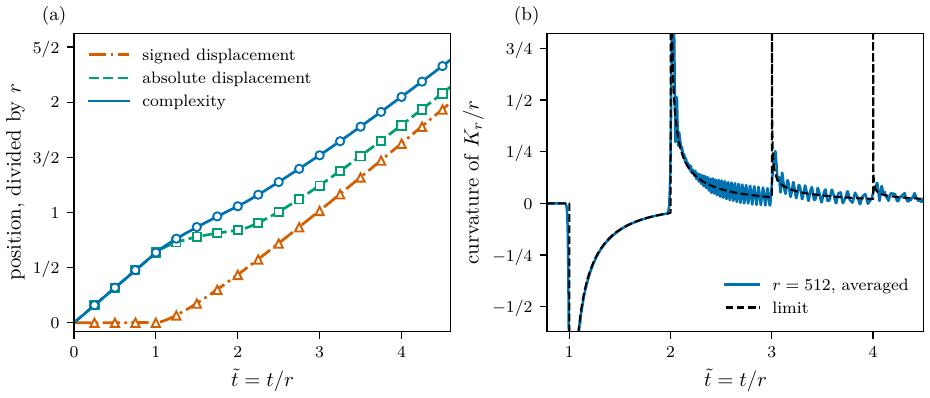}
\caption{A launch from the site $r$ in the scaling $\tilde t=t/r$. (a) The signed displacement $(\nbar_r-r)/r$, the absolute displacement $\langle|\hat n-r|\rangle/r$ and the complexity $K_r/r$ on the state's own chain. Lines are the limiting means in equations~\eqref{eq:chord-crossover} and~\eqref{eq:rebuilt-limit}, and markers are exact evolution on the chord chain at $q=\tfrac12$ with $r=512$. (b) The curvature of $K_r/r$ with respect to $\tilde t$, averaged at finite $r$ over a smooth window of width $20$ in $t$ (solid), and the curvature of the limit (dashed). The limit diverges on approach from the right to each integer, downwards at $\tilde t=1$ and upwards at the later integers, and at finite $r$ the divergence is rounded.}
\label{fig:scaled-reflection}
\end{figure}

\paragraph{A long bridge.}
The agreement of complexity and length holds at fixed $r$ and late times. What happens when the initial length grows with the time of observation? Let $r\to\infty$ with $t/r\to\tilde t$ at a fixed wall. The energies of the state are then distributed as at a site of an infinite chain, and the velocity $X$ along the chain has the arcsine density $1/(\pi\sqrt{1-X^2})$ on $(-1,1)$. Let $A_{\tilde t}(a)=\avg{\max(\tilde tX-a,0)}$, which vanishes for $\tilde t\le a$ and equals $[\sqrt{\tilde t^2-a^2}-a\arccos(a/\tilde t)]/\pi$ for $\tilde t>a$. The change in length and the mean absolute displacement, which also counts the part that moves towards the wall, have the limits (appendix~\ref{app:DS})
\begin{equation}\label{eq:chord-crossover}
 \frac{\nbar_r(t)-r}{r}\longrightarrow 2A_{\tilde t}(1),\qquad
 \frac{1}{r}\avg{|\hat n-r|}_{r,t}\longrightarrow
 \frac{2\tilde t}{\pi}-2A_{\tilde t}(1)+2A_{\tilde t}(2) ,
\end{equation}
and the complexity, the position on the state's own chain, has the limit
\begin{equation}\label{eq:rebuilt-limit}
 \frac{K_r(t)}r\longrightarrow
 \frac{2\tilde t}{\pi}-A_{\tilde t}(1)+4\sum_{2\le k<\tilde t}\frac{A_{\tilde t}(k)}{k(k^2-1)} .
\end{equation}
The length starts to grow once, when the front of the packet reaches the wall at $\tilde t=1$. The complexity grows from the beginning as on an infinite uniform chain, and has a threshold proportional to $(\tilde t-k)^{3/2}$ at every integer $k$, although the bridge reflects only once (figure~\ref{fig:scaled-reflection}). The state's own chain explains the thresholds. This chain is uniform except near the sites $r,2r,3r,\dots$ (appendix~\ref{app:DS}), where its hoppings are disturbed, and each of these places reflects part of the packet when the front arrives. Agreement of two late-time constants does not make complexity and length the same function of time.

\paragraph{Resolving the energy of the bridge.}
At every fixed $u$ the thermal distribution keeps a width of order $\sqrt\lambda$ in the angle. Does a narrower distribution bring the two positions together? A Gaussian window in the energy answers the question. In the band $[-1,1]$ take the weight of the state proportional to $\exp[-(x-x_0)^2/(2\sigma^2)]$ times the reference density. The window is the filter of section~\ref{sec:cooling} with $W=(x-x_0)^2$ and strength $1/(2\sigma^2)$, whose cosine coefficients are $W_1=-x_0$ and $W_2=\tfrac14$, and equation~\eqref{eq:filterlate} gives the difference of the constants,
\begin{equation}\label{eq:gauss-offset}
\Delta_{\rm G}-\Dbar_{\rm G}
=\frac{2\avg{x(x-x_0)}_{\rm G}-1}{4\sigma^2}.
\end{equation}
For a window inside the band the difference is $-1/(4\sigma^2)+\tfrac12[1+x_0(\ln f_x)'(x_0)]+O(\sigma^2)$, with $f_x$ the reference density per unit energy.\footnote{Near the lower edge take $x_0=-1+\kappa_{\rm e}\sigma$ with $\kappa_{\rm e}$ fixed, and $f_x=(1+x)^\alpha\,\Omega(x)$ with $\alpha>-1$ and $\Omega$ smooth and positive at the edge. The scaled energy $\tilde x=(1+x)/\sigma$ then has the limiting density $\propto\tilde x^\alpha\ee^{-(\tilde x-\kappa_{\rm e})^2/2}$ on $\tilde x>0$, and with averages in this density $\Delta_{\rm G}-\Dbar_{\rm G}=-\frac1{4\sigma^2}-\frac{\avg{\tilde x-\kappa_{\rm e}}_0}{2\sigma}+\frac{\alpha+1}2-\frac{\Omega'(-1)}{2\Omega(-1)}\Var_0(\tilde x)+O(\sigma)$.} A narrow window moves the complexity away from the length, by the uncertainty between position and angle that also makes the Fisher term of equation~\eqref{eq:second} large.

\subsection{Branes at the end of the bridge}\label{sec:branes}

A brane at the end of the bridge changes both the energies of the state and the wall. We ask which of the two changes moves the constant, and when the brane binds the bridge, so that the bridge stops growing. The JT limit shows first which walls occur.

\paragraph{Walls in JT gravity.}
In JT gravity the length obeys a Schr\"odinger equation, and a brane changes the potential. Without matter the potential is the exponential wall $\ee^{-\ell}$. An end-of-the-world brane, which replaces one side of the bridge, turns the wall into the Morse potential $\tfrac14\ee^{-2\ell_{\rm b}}+(\mu-\tfrac12)\,\ee^{-\ell_{\rm b}}$ for the one-sided length $\ell_{\rm b}=\lambda\hat n+\ln\lambda$, renormalized at one end only, with $\mu$ the brane tension plus $\tfrac12$ \cite{GJK2021}. For a matter particle of weight $h$ in a bridge with the energy $s_R^2$ on the right side the position is $\hat n$ on the chain of the one-particle state. In the coordinate $\varrho$ defined by $\ee^{\lambda\hat n}-1=\sinh^2(\varrho/2)$ this position obeys a Schr\"odinger equation of the same form, again at the energy $s^2$, with the P\"oschl--Teller potential
\begin{equation}\label{eq:pt}
\frac{(2h-1)^2-\tfrac14}{4\sinh^2(\varrho/2)}+\frac{4s_R^2+\tfrac14}{4\cosh^2(\varrho/2)}
\end{equation}
(appendix~\ref{app:DS}). The brane is a scatterer for the one-sided length, and the particle is a scatterer for the position on its own chain. In both cases the emission delay is half of the time delay of a wave that runs against the scatterer. DSSYK realizes both scatterers at finite $\lambda$ on chains whose phase is known.

\paragraph{The chains.}
A brane adds the on-site energies $a_n=\tfrac y2q^n$ to the chord chain, a potential near the wall whose strength $y$ is set by the brane tension \cite{Ok2023brane,AG2025}. Branes and matter belong to one family of chains, the chains of the \emph{Askey--Wilson polynomials}, whose energy distributions are divided by further $q$-Pochhammer symbols. With up to four parameters $y_i$, $|y_i|<1$, real or in conjugate pairs,
\begin{equation}\label{eq:awdensity}
f(\theta)=\frac1{2\pi Z_0}\,\frac{\big|(\ee^{2\ii\theta};q)_\infty\big|^2}{\prod_i\big|(y_i\ee^{\ii\theta};q)_\infty\big|^2},\qquad D\propto\frac{(z^2;q)_\infty}{\prod_i(y_iz;q)_\infty}.
\end{equation}
All these chains have short-range walls (appendix~\ref{app:DS}), and $Z_0$ normalizes the density. The phases of the new factors add, so the late-time constant on the chain is
\begin{equation}\label{eq:aw}
\Delta=-1+2\sum_{j\ge1}\frac{q^j}{1-q^j}\avg{\cos2j\theta}-\sum_{j\ge1}\frac{\sum_iy_i^j}{1-q^j}\avg{\cos j\theta}.
\end{equation}
The last sum is the lag that the parameters add. Each $y_i$ enters $D$ only in the product $y_iz$, so at each energy the added lag is half the derivative of $\ln(Z_0f)$ with respect to $\ln y_i$, summed over $i$. In a state at inverse temperature $\beta$ the average of the added lag is therefore the response of the partition function $Z_\beta=Z_0\avg{\ee^{-\beta H}}$ to the parameters,
\begin{equation}\label{eq:addedlag}
\sum_{j\ge1}\frac{\sum_iy_i^j}{1-q^j}\,\avg{\cos j\theta}_\beta=\frac12\sum_iy_i\,\frac{\partial\ln Z_\beta}{\partial y_i},\qquad
Z_0=\frac{(y_1y_2y_3y_4;q)_\infty}{(q;q)_\infty\prod_{i<j}(y_iy_j;q)_\infty},
\end{equation}
where $Z_0$ is the Askey--Wilson integral.

\paragraph{The effect of a brane.}
A brane changes the lag of the wall and also the energy distribution of the state without chords. For a single parameter $Z_0$ does not depend on $y$, so by equation~\eqref{eq:addedlag} the added lag averages to zero at infinite temperature, and the brane acts only through the energies of the state. The constant $\Delta(\theta)$ is the same at the energies $x$ and $-x$, so only the sum of the two weights matters. A brane of either sign moves this weight from the centre of the band to the edges, where $\Delta(\theta)$ is larger (appendix~\ref{app:dssyk}). The constant rises, classically from $-2\ln2$ to $-\ln(4-y^2)$.

At finite temperature the brane also adds a lag of its own when $y<0$, where the potential attracts the cold state, and an advance when $y>0$. For a cold state and an attractive brane the added lag outweighs the change of the energies. For $y=-\tfrac7{10}$ at $q=\tfrac12$ and $\beta=4$ the changed energies would raise the constant from $-1.01$ to $-0.33$, and the added lag of $1.32$ lowers the constant to $-1.65$. The effect of an attractive brane on the constant therefore changes sign as the state is cooled. In the JT regime at the lower edge of the band, with $y=-q^\mu$, the constant at fixed energy obeys $\lambda\Delta+\ln\lambda\to-2\Rea\psi(2\ii s)+\Rea\psi(\mu+\ii s)$. One logarithm remains, because such a bridge has one asymptotic end.\footnote{In JT gravity the response is a Euclidean length. For $\mu>0$ the brane overlap is $Z_{\rm b}\propto\int_0^\infty s\sinh(2\pi s)|\Gamma(\mu+\ii s)|^2\ee^{-\beta_{\rm J}s^2}\dd s$, and with $H_{\rm JT}$ as above the squared Gamma function \cite{GJK2021} comes from $\int_{\mathbb R}\ee^{-\mu\ell}K_{2\ii s}(2\ee^{-\ell/2})\,\dd\ell=\tfrac12|\Gamma(\mu+\ii s)|^2$. The finite part of the added lag, $-\tfrac12\partial_\mu\ln Z_{\rm b}=-\avg{\Rea\psi(\mu+\ii s)}_{\rm b}$ in the normalized integrand of $Z_{\rm b}$, is half the mean of the length that the derivative with respect to $\mu$ inserts.}

\paragraph{A brane that binds the bridge.}
The formulas above hold for $|y|<1$, at $|y|=1$ a band edge carries a threshold resonance, and a stronger potential binds the bridge. For $|y|>1$ the chain has a bound state at the energy $\tfrac12\big(yq^k+1/(yq^k)\big)$, outside the band, for every $k\ge0$ with $|y|q^k>1$. In the deepest bound state, $k=0$, the recursion is solved by $p_n=y^{-n}(q;q)_n^{-1/2}$, and the chord number has the distribution
\begin{equation}\label{eq:bound}
P(n)=(y^{-2};q)_\infty\,\frac{y^{-2n}}{(q;q)_n},\qquad\sum_{n\ge0}n\,P(n)=\sum_{k\ge0}\frac1{y^2q^{-k}-1},
\end{equation}
so the bridge keeps a finite length at all times. If this bound state is the only one, the state without chords is caught with the probability $(y^{-2};q)_\infty$. With the remaining probability the bridge escapes and grows, and equation~\eqref{eq:boundconstant} gives the late-time constant. The two signs of $y$, for $|y|>1$, behave differently in the low-energy limit. For $y<-1$ the potential is attractive and binds states below the band, which survive in JT gravity ($y=-q^\mu$) for $\mu<0$. These branes have a tension below $-\tfrac12$, and their bound states describe a naked brane without a black hole \cite{GJK2021}. In the Morse potential the bound states have the energies $-(\mu+k)^2$, $0\le k<-\mu$, relative to the edge. For $y>1$ the bound states sit above the upper band edge and decouple in the JT limit.

\subsection{A matter particle and the scrambling delay}\label{sec:matter}

A particle that crosses the bridge delays the growth of complexity by a scrambling time. The phase of the one-particle chain gives this delay exactly, at every coupling.

\paragraph{The chain of the particle.}
A particle of weight $h$ in the bridge is a matter operator, of conformal dimension $h$ in the infrared, represented by a chord that crosses the Hamiltonian chords with weight $q^h$. The left and right boundary Hamiltonians $H_L$ and $H_R$ then act differently and commute with each other \cite{LS2023}. At a fixed energy $\cos\theta_R$ of the right boundary the action of $H_L$ is a problem in one variable. The state with the particle and no other chords evolves under $H_L$ on a chain of the Askey--Wilson family with $y_{1,2}=q^h\ee^{\pm\ii\theta_R}$ \cite{VHVX2025,CR2025}, which has the coefficients $a_n=q^{n+h}\cos\theta_R$ and $b_n^2=\tfrac14(1-q^n)(1-q^{n+2h-1})$ \cite{Ismail2005}. The mean position on this chain is the complexity of the one-particle state, and in sine-dilaton gravity this complexity has been identified with a one-sided length, the length of a geodesic from the left boundary that ends at a right angle on the worldline of the particle \cite{CR2025}. The states of this chain are superpositions of chord configurations, so the position is not a count of the chords on one side. The length of the whole bridge, the total number of chords on both sides of the particle, does not commute with $H_R$ and is not a position on a single chain at fixed right energy, so the constant of this length needs more than the phase of one chain.

In the constant at left energy $\cos\theta$ the factors $1-q$ of the $q$-Gamma functions cancel,
\begin{equation}\label{eq:matter}
\Delta_h(\theta)=-\frac2\lambda\Rea\psi_q\!\Big(-\frac{2\ii\theta}\lambda\Big)+\frac1\lambda\Rea\Big[\psi_q\!\Big(h-\frac{\ii(\theta+\theta_R)}\lambda\Big)+\psi_q\!\Big(h-\frac{\ii(\theta-\theta_R)}\lambda\Big)\Big].
\end{equation}
In the JT regime, with both energies at the distances $\lambda s$ and $\lambda s_R$ in angle from the same edge and $h$ fixed,
\begin{equation}\label{eq:matterjt}
\lambda\,\Delta_h\longrightarrow-2\Rea\psi(2\ii s)+\Rea\psi\big(h+\ii(s+s_R)\big)+\Rea\psi\big(h+\ii(s-s_R)\big).
\end{equation}
The added terms are the derivative with respect to $s$ of the phase of $\Gamma(h+\ii(s+s_R))\,\Gamma(h+\ii(s-s_R))$, an amplitude whose squared modulus couples the energies of the two boundaries in the JT two-point function of the particle. On this chain the position is measured from the particle. In the classical JT limit (large $s$, $s_R$ and $h$) the position obeys $\ee^{\lambda n}-1=h\,\ee^{\ell_h}$, where $\ell_h$ is the renormalized length of the geodesic from the left boundary to the worldline of the particle (appendix~\ref{app:DS}), so at late times $\lambda n$ is this length plus $\ln h$.

\begin{table}[t]
\centering
\footnotesize
\begin{tabular}{@{}llll@{}}
\toprule
State & Exact & Classical part, times $\lambda$ & JT regime, times $\lambda$\\
\midrule
energy $\cos\theta$ & \eqref{eq:qdigamma} & $-2\ln(2\sin\theta)$ & $-2\Rea\psi(2\ii s)-2\ln\lambda$\\
with a brane & \eqref{eq:aw} & $-2\ln(2\sin\theta)+\ln|1-y\,\ee^{\ii\theta}|$ & $-2\Rea\psi(2\ii s)+\Rea\psi(\mu+\ii s)-\ln\lambda$\\
with a particle & \eqref{eq:matter} & $-2\ln(2\sin\theta)+\sum_\pm\ln|1-q^h\ee^{\ii\theta_\pm}|$ & $-2\Rea\psi(2\ii s)+\sum_\pm\Rea\psi(h+\ii s_\pm)$\\
infinite temperature & \eqref{eq:c0} & $-2\ln2$ & ---\\
thermal, length & \eqref{eq:cbeta} & $-2\ln(2\cos u)$ & $\Dbar_{\rm JT}(\beta_{\rm J})-2\ln\lambda$\\
thermal, complexity & \eqref{eq:coollate} & $-2\ln(2\cos u)-2u\tan u$ & $-\beta_{\rm J}/\lambda+O(\ln\lambda)$\\
fixed length $r$ & \eqref{eq:rogers} & $-2\ln(1+\ee^{-\lambda r/2})$ & ---\\
\bottomrule
\end{tabular}
\caption{Late-time constants in double-scaled SYK, with the equation that contains the exact form. The constants belong to the chord number, except for the particle and the thermal complexity, where the position is measured on the Krylov chain of the state itself. The first three rows hold at one energy $\cos\theta$. The classical part is the limit $\lambda\to0$ at fixed energy, fixed $u\in(0,\tfrac\pi2)$ with $\beta\sqrt\lambda=2u/\cos u$, fixed $\lambda r$, $|y|<1$ and fixed $q^h$ with $h>0$, where $\theta_\pm=\theta\pm\theta_R$. In the JT regime, taken after $t\to\infty$, angles are measured from the lower edge as $\lambda s$ and $\lambda s_R$, with $s_\pm=s\pm s_R$, $y=-q^\mu$, and $h>0$, $\mu>0$ and $\beta_{\rm J}=\beta\lambda^{3/2}$ fixed. A dash marks states outside this regime.}
\label{tab:constants}
\end{table}

\begin{figure}[t]
\centering
\includegraphics[width=0.96\textwidth]{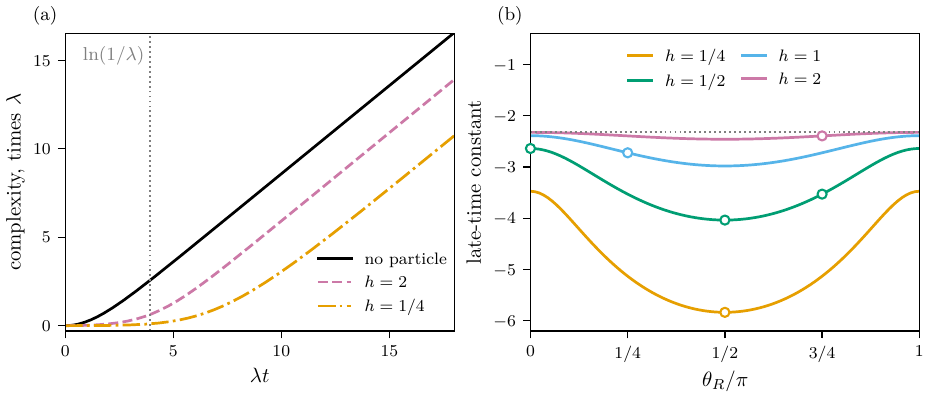}
\caption{A matter particle in the bridge. (a) Complexity of the state without chords (solid) and of the one-particle state on its own chain for the weights $h=2$ and $h=\tfrac14$, times $\lambda$, at $\lambda=\tfrac1{50}$ and right energy zero, $\theta_R=\tfrac\pi2$, from exact dynamics. The dotted line marks $\lambda t=\ln(1/\lambda)$. The position grows exponentially at first and then linearly, and the exponential stretch is longer for the lighter particle. (b) The late-time constant of the one-particle state at $q=\tfrac12$ against the angle $\theta_R$ of the right energy. Lines are equation~\eqref{eq:matter} averaged over the state, circles exact dynamics, and the dotted line is $\Delta_0$, the value without a particle.}
\label{fig:particle}
\end{figure}

\paragraph{The scrambling delay.}
Near the start of the one-particle chain, at $1\ll n\ll1/\lambda$, the coefficients are $2b_n\simeq\lambda n$ and $a_n\simeq(1-\lambda n)\cos\theta_R$. The state has the mean energy $a_0\simeq\cos\theta_R$ with a spread $b_1$ of order $\lambda$. At this energy the velocity $[4b_n^2-(\cos\theta_R-a_n)^2]^{1/2}\simeq\lambda n\sin\theta_R$ is proportional to $n$, and the position grows exponentially, at the rate $\lambda\sin\theta_R$. The growth becomes linear only at $n\sim1/\lambda$, after the scrambling time $\ln(1/\lambda)/(\lambda\sin\theta_R)$. This time is known for operators in DSSYK in the classical limit \cite{ARSSS2024,AG2025b,ARS2025} and causes the \emph{switchback effect}, the delayed growth of the complexity of a black hole after a small perturbation \cite{SS2014}. Free motion at the velocity $\sin\theta_R$ covers $\tfrac1\lambda\ln\tfrac1\lambda$ sites meanwhile, and this distance is the leading part of the lag. The exact phase gives the whole lag. Let $\chi_h$ be the phase that the factors of $y_1$ and $y_2$ add to the phase of the empty bridge. Averaged over the one-particle state, the added lag follows from equation~\eqref{eq:addedlag} at $\beta=0$ with $y_1y_2=q^{2h}$,
\begin{equation}\label{eq:particlelag}
\avg{\chi_h'}=\sum_{k\ge0}\frac{q^{2h+k}}{1-q^{2h+k}}=-\frac1\lambda\Big[\psi_q(2h)+\ln(1-q)\Big]\simeq\frac1\lambda\Big[\ln\frac1\lambda-\psi(2h)\Big],
\end{equation}
exact at every $q$ and $h>0$, with the last form at small $\lambda$ and fixed $h$. The leading lag does not depend on the energy of the right boundary, because the scrambling time is proportional to $1/\sin\theta_R$ and the velocity is $\sin\theta_R$. The exact added lag~\eqref{eq:particlelag}, averaged over the one-particle state, does not depend on this energy either. The dependence on $\theta_R$ in figure~\ref{fig:particle}(b) comes from the energies over which the lag of the wall is averaged. At a finite temperature of the left boundary the added lag is again a response of the norm of the state (appendix~\ref{app:DS}).

How close does a particle bring the state to the least lag of section~\ref{sec:fixes}? A particle is light when the weight $h$ stays fixed as $\lambda\to0$. At $\theta_R=\tfrac\pi2$ the energies of the one-particle state spread over a range of order $\lambda$ only, with $1-v\simeq h\lambda^2/4$, and the least lag at this speed is $4|a_{\rm Ai}|^{3/2}/(3\lambda\sqrt{6h})$. The lag of the state is $\tfrac1\lambda\big[\ln\tfrac1\lambda+2\ln2-\psi(2h)\big]$ and exceeds the least lag only by a factor of order $\ln(1/\lambda)$, the logarithm in the scrambling time (figure~\ref{fig:speed-cost}(b)).

The classical delay is $\tfrac1\lambda[\ln\tfrac1\lambda-\ln2h]$, the form that equation~\eqref{eq:particlelag} takes for large $h$, and the quantum correction $\tfrac1\lambda[\ln2h-\psi(2h)]$ is positive. For $h\ll1$ the first hopping of the chain is weak, $b_1\propto\sqrt h$, and the lag grows as $1/(2\lambda h)$, as for a sharp resonance. For a heavy particle $\psi_q(2h)+\ln(1-q)\to0$ as $q^h\to0$ and the delay disappears. Figure~\ref{fig:particle}(a) shows the delay in the dynamics at $\lambda=\tfrac1{50}$. The particle with $h=\tfrac14$ adds a lag of $294$ sites to the $70$ sites of the empty bridge. At fixed JT energies the particle adds $+2\ln\lambda$ to $\lambda\Delta_h$, which cancels the $-2\ln\lambda$ of the bridge in equation~\eqref{eq:jt}, so equation~\eqref{eq:matterjt} contains no logarithm of $\lambda$.

\section{The loop expansion and finite systems}\label{sec:robust}

Two questions remain. Does the expansion of the length in the gravitational coupling determine the constant, and for how long does a finite system show the constant? The same small number enters both answers, the weight that the infinite-temperature state gives to the edges of the band.

\subsection{The loop expansion}\label{sec:series}

We first ask how much of the constant the loop expansion of gravity contains.

\paragraph{The loop series.}
A bulk computation of the length of the bridge is an expansion in $\lambda$, the loop expansion of sine-dilaton gravity. The infinite-temperature constant $\Delta_0$ is the best test case, since the series, the Borel sums and the exact value can all be compared. The series follows from equation~\eqref{eq:c0} by expanding each term in $\lambda$ and summing over $m$ in the sense of Abel, and has the form $\Delta_0\sim-2\ln2/\lambda+\sum_{\nu\ge1}\Delta_0^{(\nu)}\lambda^{\nu-1}$ with rational coefficients, given in closed form in appendix~\ref{app:dssyk}. The coefficients are negative at large order and grow factorially,
\begin{equation}\label{eq:growth}
\Delta_0^{(\nu)}\simeq-\frac{\sqrt\pi}4\,\Gamma\big(\nu-\tfrac32\big)\Big(\frac2{\pi^2}\Big)^{\nu-1} .
\end{equation}
The Borel transform of the series, $\mathcal B(\zeta)=\sum_{\nu\ge1}\Delta_0^{(\nu)}\,\zeta^{\nu-1}/\Gamma(\nu)$, therefore has a singularity at $\zeta=\pi^2/2$ on the positive real axis, the series is not Borel summable, and the corresponding exponentially small scale is $\ee^{-\pi^2/2\lambda}$. This scale comes from the band edges. At small $\lambda$ the energy distribution of the infinite-temperature state is a Gaussian in the angle, $f\propto\ee^{-2(\theta-\pi/2)^2/\lambda}$, and $\ee^{-\pi^2/2\lambda}$ is the weight of the band edge relative to the band centre. The constant averages $-2\ln(2\sin\theta)/\lambda$ over this Gaussian, the logarithm diverges at the edges, and an expansion around the centre that does not see the edges produces factorial growth at a rate set by the distance to the edges. The Gaussian comes with a factor $\sin\theta$, which vanishes at the edges and lowers the growth from $\Gamma(\nu-\tfrac12)$ to $\Gamma(\nu-\tfrac32)$. The scale is also known from the partition function of DSSYK \cite{Ok2025,Verlinde2024}, where the scale appears because the exact density is a sum of Gaussians centred at all images of the band centre, and the leading non-perturbative correction to the late-time velocity has the same exponential size \cite{AB2026}. The scale equals $\qt^{1/8}$ with $\qt=\ee^{-4\pi^2/\lambda}$.

\begin{figure}[t]
\centering
\includegraphics[width=\textwidth]{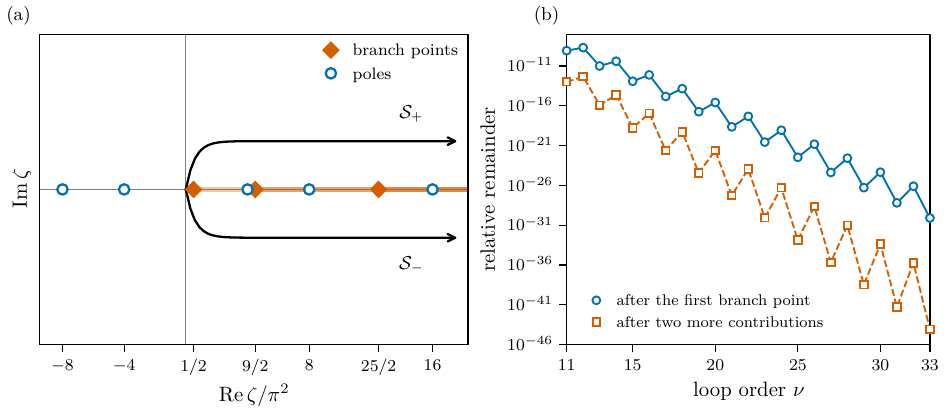}
\caption{The loop series of $\Delta_0$. (a) Singularities of the Borel transform in the plane of the Borel variable $\zeta$, whose Laplace integral with $\ee^{-\zeta/\lambda}$ gives back the constant (appendix~\ref{app:stokes}). Branch points with their cuts lie at $\tfrac12(2k+1)^2\pi^2$, the images of the band edge, and poles at multiples of $4\pi^2$. The sums $\Sl_\pm$ run above and below the positive axis, and their mean is the exact constant. (b) Large orders. Circles are the exact coefficients $\Delta_0^{(\nu)}$ after subtraction of the contribution of the branch point at $\tfrac12\pi^2$, squares the same after subtraction of the pole at $4\pi^2$ and the branch point at $\tfrac92\pi^2$ as well, both divided by $\Delta_0^{(\nu)}$ and in absolute value. Lines are the predictions of equation~\eqref{eq:largeorder} for what remains, which the markers follow over thirty orders of magnitude.}
\label{fig:series}
\end{figure}

\paragraph{The median sum.}
A singularity on the positive axis leaves two natural sums of the series, the \emph{lateral Borel sums} $\Sl_\pm=\frac1\lambda\int_0^{\infty\pm\ii0}\ee^{-\zeta/\lambda}\,\mathcal B(\zeta)\,\dd\zeta$, taken just above and just below the axis. The two are complex conjugates of each other (figure~\ref{fig:series}(a)), and their mean, the \emph{median sum}, is real. The median sum is the exact constant,
\begin{equation}\label{eq:median}
\Delta_0(\lambda)=-\frac{2\ln2}\lambda+\Rea\Sl_\pm(\lambda),
\end{equation}
without any further exponentially small term. Appendix~\ref{app:stokes} derives this equality from an exact integral representation. Poisson's formula turns the sum over $m$ in equation~\eqref{eq:c0} into a sum of Fourier integrals. Each Fourier integral has the form of the Laplace integral above, and the integrals of positive and negative frequency pass the singularities on opposite sides, so the two lateral sums enter the exact constant with equal weight. The imaginary parts of the lateral sums, which measure what the series leaves ambiguous, are sums of powers of $\qt$,
\begin{equation}\label{eq:stokes}
\Ima\Sl_\pm(\lambda)=\pm\Big[A(\lambda)\,\qt^{1/8}\sum_{k\ge0}(-1)^k\,\qt^{\,k(k+1)/2}+\frac{4\pi}\lambda\sum_{j\ge1}c_j\,\qt^{\,j}\Big],
\end{equation}
with $A(\lambda)\simeq-\sqrt{\pi\lambda/8}$ at small $\lambda$ and integers $c_j$, both given in appendix~\ref{app:stokes}. The first sum comes from the images of the band edges, and the exponents $k(k+1)/2$ are the same as in the series~\eqref{eq:c0} for the constant itself, with $\qt$ in the place of $q$. The second sum comes from the poles of the Borel transform at multiples of $4\pi^2$. One after the other these terms correct the growth~\eqref{eq:growth} of the coefficients at large order (figure~\ref{fig:series}(b)).

A bulk expansion that reproduces $\Delta_0^{(\nu)}$ to all orders determines the constant, once the Borel sum of the expansion is taken in the median sense. At fixed energy the corresponding series is the series of a $q$-Pochhammer symbol, whose \emph{resurgence}, the relation between the growth of the coefficients at large order and the exponentially small terms, is known \cite{FR2026,AM2026}.

\paragraph{Finite temperature.}
At fixed $u$ the thermal constant has a loop expansion as well, $\lambda\,\Dbar_\beta\sim-2\ln(2\cos u)+\sum_{\nu\ge1}\Dbar^{(\nu)}(u)\,\lambda^\nu$, which begins with equation~\eqref{eq:oneloop}. The thermal factor is regular in the angle, so the singularities of the Borel transform still come from the images of the band edge. The temperature changes the distance of these images from the centre of the distribution, which lies at the angle $\tfrac\pi2+u$ and moves towards the edge on cooling. By the thermal weight of section~\ref{sec:temp}, taken at $\vartheta=\tfrac\pi2$ and at $\vartheta=u$, the weight of the edge relative to the centre is now $\ee^{-\zeta_u/\lambda}$, and the coefficients grow for $0<u<\tfrac\pi2$ as
\begin{equation}\label{eq:thermalgrowth}
\begin{gathered}
\Dbar^{(\nu)}(u)\simeq-\frac1{\sqrt{32\pi}}\,\frac{\sqrt{1+u\tan u}}{\cos u}\;\ee^{\,u\tan(\frac\pi4-\frac u2)}\;\Gamma\big(\nu-\tfrac32\big)\,\zeta_u^{\,3/2-\nu},\\
\zeta_u=\frac{\pi^2}2-2u^2-4u\tan\Big(\frac\pi4-\frac u2\Big).
\end{gathered}
\end{equation}
At infinite temperature the two edges are equally far from the centre, which doubles the growth and gives equation~\eqref{eq:growth} back. The terms of the series shrink up to an order of about $\zeta_u/\lambda$, and this order is the number of loops that improve the constant. On cooling this number approaches $\pi^2/\beta_{\rm J}$, and for $\beta_{\rm J}$ above about $2\pi^2$ even the best partial sum misses the constant by an amount of order one. A few loops are then not enough to describe the bridge. The constant itself is known at every temperature from equation~\eqref{eq:cbeta}, and the complete series still determines the constant. At finite temperature the median sum is exact for $\lambda<2\pi$ and every $u$ below $u_*\simeq1.167$ (appendix~\ref{app:stokes}). At each energy the positive and the negative frequencies of Poisson's formula pass the singularities on opposite sides, as at infinite temperature. The average over the energies keeps this property as long as the thermal weight, continued from the band to all real angles, has a single maximum. At lower temperatures further maxima appear, images of the first maximum, and add terms of relative size $\ee^{-27/\lambda}$ or smaller that the loop series does not contain. These terms vanish in the limit of JT gravity, where the median sum gives equation~\eqref{eq:jtbeta} back at every temperature, even where no partial sum is of use. The Borel sums of the first $50$ coefficients agree with the exact thermal constant at $\lambda=\tfrac12$ to better than $10^{-9}$ at three temperatures (appendix~\ref{app:stokes}).

\subsection{Finite chains and finitely many levels}\label{sec:finite}

For how long does a finite system show the constant? The chain of a finite system ends, and the energies are discrete.

\begin{figure}[t]
\centering
\includegraphics[width=0.94\textwidth]{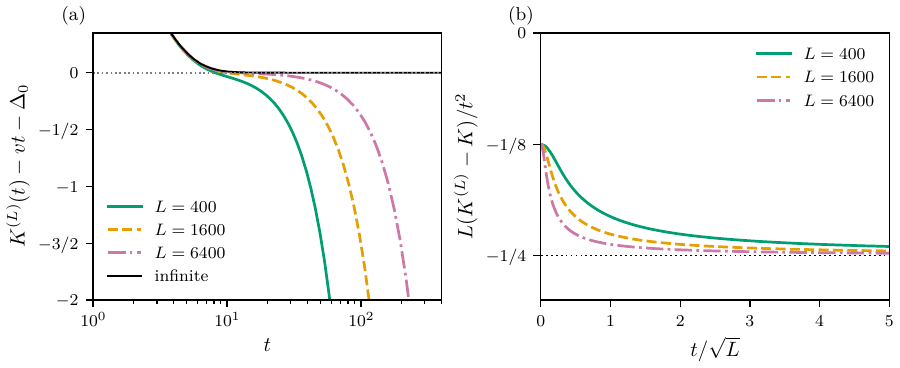}
\caption{A finite chain. (a) $K^{(L)}(t)-vt-\Delta_0$ for the chain $b_n^2=\tfrac14(1-2^{-n})(1-n/L)$ and for the infinite chain. A finite chain follows the infinite one until $t\sim\sqrt L$. (b) The scaled deviation $L(K^{(L)}-K)/t^2$ against $t/\sqrt L$ approaches $-\tfrac14$ (dotted), the constant deceleration of equation~\eqref{eq:descent}.}
\label{fig:finite}
\end{figure}

\paragraph{A finite chain.}
The limit $t\to\infty$ in all the statements above is taken on an infinite chain. The Krylov chain of SYK with $N$ fermions agrees with the chord chain near the first site, the hoppings then descend, and the complexity finally saturates \cite{BMNW2026}. The constant of the length is therefore a property of an intermediate regime, after the state has left the wall and before the descent slows the state down. Take a chain with a linear descent, $b_n^2=\tfrac14(1-q^n)(1-n/L)$ with an integer $L$, which ends at the site $L-1$, and let $K^{(L)}(t)$ be the complexity of the state that starts on the first site. The force of equation~\eqref{eq:force} is the force on the infinite chain plus a constant $-1/(2L)$ and a term of order $1/L$ at the wall, and the wave near the wall changes by the same order, up to a logarithm of the time. Two integrations in time give, at fixed $q$ and uniformly for $0\le t\le C L^{2/3}$ with fixed $C$ (appendix~\ref{app:micro}),
\begin{equation}\label{eq:descent}
K^{(L)}(t)-K(t)=-\frac{t^2}{4L}+O_{q,C}(t/L).
\end{equation}
The state leaves the wall after a time of order $1/\lambda$ at small $\lambda$, and of order one otherwise. The constant is visible after this time and for $t\ll\sqrt L$. Exact dynamics on chains of $400$ to $6400$ sites collapses onto equation~\eqref{eq:descent} (figure~\ref{fig:finite}). In general, if $|a^{(L)}_n-a_n|+|b^{(L)}_n-b_n|\le Cn/L$, the deviation is at most a constant times $(t+t^3)/L$, by appendix~\ref{app:micro}.

\paragraph{Finitely many levels.}
On the infinite chord chain length and complexity agree at infinite temperature, but the two differ when the system has a finite number $M$ of energy levels. A model shows how. Suppose that $M$ levels with equal weights follow the density~\eqref{eq:qhermite} and repel each other as the eigenvalues of a random Hermitian matrix, the unitary class.

The length is the chord number, which becomes a matrix between the levels. The matrix element between two nearby levels is proportional to the inverse square of the distance between the two. Ballistic growth needs pairs of nearby levels, and levels that repel each other are rarely closer than the mean spacing, so the growth stops at the \emph{Heisenberg time} $t_{\rm H}=2\pi Mf_x$, $2\pi$ times the density of the levels, with $f_x=f/\sin\theta$ the density per unit of the energy $x=\cos\theta$. At each energy the bridge obeys $\ddot n=-(2\sin\theta/t_{\rm H})(1-t/t_{\rm H})$ until the bridge comes to rest at $t_{\rm H}$, as was found in JT gravity \cite{IMS2021}.\footnote{Between nearby energies $x$ and $x'$ the matrix elements of the position are $-\sin\theta/(\pi f_x\,(x-x')^2)$, the singularity that describes ballistic growth. Two derivatives in time remove the factor $(x-x')^{-2}$ and leave the Fourier transform of the pair correlation. For distinct levels of density $Mf_x$ the connected part of the pair correlation is $-[\sin(\pi Mf_x(x-x'))/\pi(x-x')]^2$, with the Fourier transform $-(Mf_x-t/2\pi)$ for $t<t_{\rm H}$.} The first correction, $-t^2\sin\theta/t_{\rm H}$, needs only the sum rule of the pair correlation and holds in every symmetry class, while the cubic term and the time at which the bridge comes to rest belong to the unitary class. The average of this first correction over the infinite-temperature state is $-\frac{t^2}{2\pi M}\int_{-1}^1\sqrt{1-x^2}\,\dd x=-\frac{t^2}{4M}$, whatever the density of the levels. Near the band edges $t_{\rm H}$ is short, and the components that have already come to rest change the average by a relative amount of order $(t/M)^3$ at fixed $q$.

The complexity is the position on the chain that the Lanczos algorithm builds from the same levels. A slowly varying chain has the density of levels $Mf_x(x)=\sum_n\big[\pi\sqrt{4b_n^2-x^2}\,\big]^{-1}$, summed over the sites with $2b_n>|x|$, and the relation can be inverted \cite{BMW2022}. For a symmetric band the hoppings of the descending part obey, to leading order in their slow variation,
\begin{equation}\label{eq:abel}
n=2M\int_{2b_n}^1\frac{x\,f_x(x)\,\dd x}{\sqrt{x^2-4b_n^2}},\qquad 4b_n^2=1-\frac nL+\dots,\qquad L=M\,(q;q)_\infty^3 .
\end{equation}
The few levels near the band edges are used up first. There $f_x\simeq\tfrac2\pi(q;q)_\infty^3\sqrt{1-x^2}$ by equation~\eqref{eq:qhermite}, and the integral gives $n=M(q;q)_\infty^3\,(1-4b_n^2)$, a descent with the slope $1/L$, steeper than $1/M$. The deficit of the complexity is therefore $-t^2/4L$ to leading order. One correction is visible in practice. The next term in equation~\eqref{eq:abel} is $(\pi^2/2\lambda^2)(n/L)^2$ at small $\lambda$, so $\sqrt L$ has to be large against $\pi^2/2\lambda^2$.

\paragraph{The window of the constant.}
The two quadratic deficits differ by the factor $M/L=(q;q)_\infty^{-3}$, which is $41.5$ at $q=\tfrac12$ and $\ee^{\pi^2/2\lambda}$ up to powers of $\lambda$ at small $\lambda$. The small weight of the band edge sets both this factor and the scale of the loop series. The constant is visible in the complexity of such a system for $1/\lambda\ll t\ll\sqrt L$, with $L\gg\pi^4/4\lambda^4$ at small $\lambda$, and in the length defined on the levels for $1/\lambda\ll t\ll\sqrt M$. In JT gravity $L$ corresponds to $\ee^{S_0}/\lambda^3$ up to a number, where $\ee^{S_0}$ normalizes the density of states at the edge, so the entropy at the edge sets the window of the complexity. When the length is defined as a matrix between the energy levels, as here, both windows are exponentially long in the number of fermions. A length measured by the size of an operator in the microscopic model has a shorter window, as we show next.

\subsection{Microscopic SYK}\label{sec:micro}

Does a single sample of the SYK model show the constant, and for how long?

\paragraph{Size as length.}
In SYK with $N$ Majorana fermions the chord number has a microscopic counterpart, the size of an operator \cite{RSS2018,QS2019}. In the space of operators with the normalized trace as inner product the identity represents the infinite-temperature thermofield double, and the operator $\ee^{-(\beta/2+\ii t)H}$ represents the thermofield double at inverse temperature $\beta$ and time $t$. On a product $\Gamma_A$ of distinct Majoranas let $\hat S\,\Gamma_A=(|A|/p)\,\Gamma_A$, with $p$ the number of Majoranas in each interaction. A chord that crosses a cut leaves a string of $p$ Majoranas, and coincident Majoranas cancel in pairs, so $\hat S$ counts the open chords up to their overlaps, and at any fixed time the size follows the chord number as $N\to\infty$ \cite{Lin2022}. The question is then for how long the size of $\ee^{-(\beta/2+\ii t)H}$ follows the chord chain in a single sample.

\paragraph{Corrections at finite $N$.} Three effects limit the agreement, and each can be estimated by counting powers of $N$ in the double scaling $p\simeq\sqrt{\lambda N/2}$.
\begin{enumerate}
\item Two random strings share on average $p^2/N=\lambda/2$ Majoranas, which gives the weight $q$ of a crossing, and three strings share $p^3/N^2=(\lambda/2)^{3/2}N^{-1/2}$. The chord rules therefore hold up to corrections of relative order $N^{-1/2}$.\footnote{For independent subsets the weight of a crossing is $q_N=\ee^{-2p^2/N}(1-4p^3/N^2+\dots)$, and three mutually crossing chords have the weight $q_N^3(1-8p^3/N^2+\dots)$, in agreement with the expansion of the moments at fixed $p$ \cite{GJV2018}. If the velocity changes by such an amount the position drifts by order one at $t\sim\sqrt N$, and a velocity fitted to the finite system removes this drift within the fitted interval.}
\item Majoranas shared by several strings cancel in pairs, which reduces the size.
\item Fluctuations from sample to sample are suppressed by the number of couplings and are exponentially small in $\sqrt N\ln N$.
\end{enumerate}
The second effect can be computed for independent strings. For $k$ independent uniform subsets of $p$ fermions the size of the symmetric difference, divided by $p$, has the exact mean
\begin{equation}\label{eq:independent-size}
 \frac{N}{2p}\big[1-(1-2p/N)^k\big]
 =k-\frac pN\,k(k-1)+O\big(k^3p^2/N^2\big),
\end{equation}
since a given fermion occurs an odd number of times, and survives, with the probability $\tfrac12[1-(1-2p/N)^k]$. The second term reaches order one at the depth $k\sim N^{1/4}$. In a Krylov packet the signs of the strings and the cancellations inside each Lanczos polynomial change the weights of the overlaps. The reduction is then a sum of terms of both signs, and $N^{1/4}$ is the earliest depth at which the size can deviate from the chord number by order one.

\paragraph{A window that grows with $N$.}
These corrections have to be summed over the many chords of a late state. Estimated term by term, the error at site $n$ would grow exponentially with $n$, because the coefficients of the $n$th Lanczos polynomial do, and the agreement would be limited to times of order $\ln N$. This growth is spurious, since the polynomial itself grows only as a power of $n$ on the band. If the powers of $H$ between two corrected chords are first summed into such polynomials, the error grows as a power of $n$, and the window as a power of $N$. Appendix~\ref{app:micro} carries out this argument for independent Gaussian couplings, with $N$ and $p$ even, $p=\sqrt{\lambda N/2}+O(1)$ at fixed $\lambda>0$, and the limiting half-bandwidth as the unit of energy. Let $S_{N,\beta}(t)$ be the mean size of $\ee^{-(\beta/2+\ii t)H}$, $K_{N,\beta}(t)$ the complexity on the state's own chain and $G_{N,\beta}(t)$ the two-sided correlator of an independent Gaussian $p$-body probe of unit mean square. The estimates hold for every exponent $0<\kappa<\tfrac1{128}$. At fixed $\beta\ge0$, with probability tending to one and uniformly for $0\le t\le\tfrac18N^\kappa$,
\begin{equation}\label{eq:finite-window}
\begin{gathered}
 |S_{N,\beta}(t)-\nbar_\beta(t)|+|K_{N,\beta}(t)-K_\beta(t)|
 +|G_{N,\beta}(t)-G_\beta(t)|=O(N^{16\kappa-1/8}),\\
 S''_{N,\beta}(t)=\tfrac12(1-q)\,G_{N,\beta}(t)+O(N^{16\kappa-1/8}).
\end{gathered}
\end{equation}
These exponents are small, so the window opens at very large $N$. Equation~\eqref{eq:finite-window} is therefore a statement about the limit of many fermions. In this limit length, complexity and correlator of a single sample share a regime that becomes arbitrarily long, in which all three show the constants of the chord chain. The second line is the force on the bridge~\eqref{eq:liouville} in a single sample, so the size and the force measure the same constant of the length. For any $T\to\infty$ inside the window,
\begin{equation}\label{eq:finite-intercept}
 \begin{aligned}
 S_{N,\beta}(T)-v_\beta T &= \Dbar_\beta+O(T^{-1}+N^{16\kappa-1/8}),\\
 S_{N,\beta}(0)-\frac{1-q}{2}\int_0^T tG_{N,\beta}(t)\,\dd t
 &=\Dbar_\beta+O(T^{-1}+(1+T^2)N^{16\kappa-1/8}),
 \end{aligned}
\end{equation}
while the complexity of the thermal state gives $\Delta_\beta$. The size also limits the window from above. A string has at most $N$ Majoranas, so $\|\hat S\|\le N/p$, while the chord number grows as $v_\beta t$, and the two cannot agree to order one beyond a time of order $\sqrt N$. The size therefore keeps the constant of the length over an interval of times that grows at least as a small power of $N$ and at most as $\sqrt N$, and the depth $N^{1/4}$ at which overlaps can first act lies in between. The ballistic stretch needs a large $p$. The size of a random operator saturates at $N/2p=p/\lambda$ chords, while the wall has the range $1/\lambda$, and with $p=4$ or $6$, as in samples that can be diagonalized, little room is left between the two.

\section{Discussion}\label{sec:discussion}

This paper asked what remains of the complexity $K(t)=vt+\Delta$ when the ballistic growth is subtracted. The group velocity at each energy is fixed by the chain far from the first site. The start of the chain fixes the weight of each energy and the phase that sets the constant $\Delta$. Each energy component falls behind by half the distance that a reflection costs, because a state launched from the first site passes the wall once. The phase follows from the position of the image source, from the energy distribution of the state, from the number of states near the wall or from the force of the wall (section~\ref{sec:lag}). The constant of a ballistic spread is therefore a scattering observable, and the tools of scattering theory apply. For a wall of short range the image source and the reflection amplitude determine the complexity at every finite time. Bound states enter as in Levinson's theorem, and at a given speed an emission has a least lag.

The constant also sharpens the comparison of complexity with length. Both are positions on a Krylov chain, the complexity on the chain of the state itself and the length on the chain of a reference state, and the operator relations of section~\ref{sec:prep} convert one into the other at every time. The two agree at infinite temperature. For a bridge that starts with a definite length the complexity equals, at late times, the growth of the length since the launch. For other preparations the two differ. The complexity stays behind, by $\tfrac\beta2|\avg H_\beta|$ sites for a thermal state and by $1/(4\sigma^2)$ sites for a Gaussian energy window of small width $\sigma$. In JT gravity the energies have no upper edge, the hoppings of the state's own chain never level off, and the distance between complexity and length grows without bound. The dispersion relation shows the reason. The chain of a state depends on the logarithm of its energy distribution, while a position on the reference chain depends on the distribution linearly. A small change of the state therefore leaves the length almost intact and can move the complexity, since the logarithm of a small probability changes much more than the probability itself. A dictionary between complexity and geometry is therefore incomplete until the reference state is named, and in DSSYK the geometry selects the infinite-temperature state.

For the wormhole the number that remains when the linear growth is removed is minus the distance that the bridge loses at the wall. Counted from the moment of time symmetry, this distance does not depend on how the length is renormalized. A hot bridge loses $2\ln2$, the distance of a classical acceleration. A cold bridge loses, to leading order, its own initial length, because half of its wave function first runs into the wall. For a bridge that is a quantum object already at $t=0$ no finite number of loops gives this distance. All loop orders together determine the constant, once the divergent series is summed as in equation~\eqref{eq:median}, apart from exponentially small terms that appear at low temperature and vanish in the limit of JT gravity. In the limit of many fermions the size of an operator in a typical sample of SYK follows the chord number over times up to a small power of $N$, and the two-point function of a probe measures the force on the bridge. Over these times the constant of the length is a property of the microscopic model as well.

The emission lag is an observable outside gravity too. In a waveguide array or another lattice with prescribed couplings, a packet launched from the end should lag behind free propagation by $-\Delta$ sites. With $b_1^2=\tfrac1{10}$ for the first coupling, in units in which the others are $\tfrac12$, the packet ends $1/(4b_1^2)=\tfrac52$ waveguides behind. A change of the first coupling alone moves the constant across every value below $-\tfrac12$ (equation~\eqref{eq:defect}), and couplings that alternate in strength change the sign of $\Delta$ when a state bound at the end of the array appears (section~\ref{sec:bound}).

The results raise new questions, and the following five seem to us the most promising.
\begin{itemize}
\item \emph{Extremal states.} Which state gets farthest in a given time? At late times and at a prescribed velocity the least lag of equation~\eqref{eq:optimal} gives the answer. At a finite time the answer needs estimates that hold uniformly in time for the walls that approach the bound.
\item \emph{Microscopic SYK.} Our estimates give a window that grows as $N^\kappa$ with $\kappa<\tfrac1{128}$ (appendix~\ref{app:micro}), and sharper estimates of the overlapping chords should raise the power. We expect the size to keep the constant of the length up to the depth $N^{1/4}$, where fermions shared by different chords first change the size noticeably. The evolved operator is a sum of products of fermions with both signs, and the cancellations between these products should decide whether the size keeps the constant further, up to the bound $\sqrt N$ that the largest size sets. The finite number of energy levels sets further windows for the length and for the complexity (section~\ref{sec:finite}), and all these windows give targets for larger samples.
\item \emph{The wall at finite $\lambda$.} In the JT limit the wall and the brane scatter the length of the bridge as the Liouville and Morse potentials do, and the particle scatters the position on its own chain as the P\"oschl--Teller potential does. At finite $\lambda$ the phases of all three become phases of $q$-Gamma functions. A derivation of these phases from sine-dilaton gravity, the proposed gravitational dual of DSSYK, would show which geometry lies behind the scattering and would extend the geodesic picture of appendix~\ref{app:DS} from classical orbits to quantum scattering. Such a derivation should also give the late-time constant for the whole length of a bridge with a particle. No single chain at fixed right energy describes this length.
\item \emph{The longest bridge.} A system with finitely many energy levels has room for finitely many independent lengths. In JT gravity the spectrum of lengths has been estimated to end where the bridge arrives after half the Heisenberg time, which is $2\pi$ times the density of energy levels \cite{Miyaji2025}. The count of equation~\eqref{eq:jtcount} supports this estimate and suggests that the late-time constant enters the estimate as well. The states with a bridge shorter than $\ell$ number $[\ell+2\Rea\psi(2\ii s)]/\pi$ per unit of $s$, up to an oscillation, and these states can be independent only while this number stays below the density $2s\,\rho(s^2)$ of the levels in $s$, where $\rho$ is the density of the levels in the energy $s^2$. The number and the density become equal at $\ell=2s\cdot\tfrac12t_{\rm H}-2\Rea\psi(2\ii s)$ with $t_{\rm H}=2\pi\rho(s^2)$, which is the length that the bridge reaches after exactly half the Heisenberg time, with the constant included. We therefore expect the lag that the bridge acquires while still short to fix also where the lengths end. The next question is how far the fluctuations of the levels blur this end.
\item \emph{Gaps in the spectrum.} How does the constant of a thermal state change with the temperature when the spectrum has gaps? With several bands the constant contains a Berry connection and counts the states bound in the gaps (section~\ref{sec:bound}), and for a smooth energy distribution the Krylov chain approaches a periodic or quasiperiodic chain far from the first site \cite{MVW2026}. The possible tails form a torus with one angle for each gap. Euclidean evolution keeps the band edges and moves the Lanczos coefficients by a Toda flow (section~\ref{sec:cooling}), and Toda flows run along straight lines on such a torus. We therefore expect the tail of the chain of a thermal state to move along a straight line as the temperature changes, and the constant to follow this motion through the Berry connection.
\end{itemize}
Far from the start of the chain every state moves like a free particle. The speed is an average over the energies of the state, and the distance by which the state runs late is the only trace of the start in the late-time mean position. For a wave packet on a lattice the first couplings set this distance. For the wormhole of double-scaled SYK the distance was set when the bridge was short.

\acknowledgments
A.C. acknowledges the support and hospitality of the International Centre for Theoretical Sciences (ICTS), Bengaluru, during participation in the programs \emph{Refinements in Enumerative Geometry and Physics 2026} (ICTS/REGP2026/06) and \emph{Monopole Moduli 2026} (ICTS/MM2026/09). A.C. also acknowledges support from the AI and High Performance Computing Research Centre (AHRC), IIT Bhubaneswar, through the project \emph{Geometric and Symmetry-Aware AI for Quantum Characterization and Control} (R/PR/2026-2027/346).

\paragraph{Use of large language models.}
The authors acknowledge the use of the free versions of ChatGPT (GPT-6 series), Claude (Claude-5 series) and Gemini (Gemini 4 series) for assistance with organizing the literature, secondary numerical cross-checking, and LaTeX formatting. All primary research, derivations, and conclusions remain the sole work of the authors, who retain full responsibility for the manuscript.

\paragraph{Data availability.}
The programs and data supporting the findings of this study are available from the authors upon reasonable request.

\appendix

\section{The late-time lag and the removal of energies}\label{app:lag}\label{app:prep}

This appendix proves proposition~\ref{prop:lag}, derives the complexity at every finite time, the approach to the constant and the cumulants of section~\ref{sec:fluctuations}, and proves parts (b) and (c) of proposition~\ref{prop:prep}. The image wave is treated first, for all densities of the class~\eqref{eq:class} at once. The step from the image wave to the chain is short for short-range walls, and the other walls follow from a lower and an upper bound.

\paragraph{The image wave at late times.}
The first term on the right of equation~\eqref{eq:imagelag} is $\frac1{16\pi}\iint_{-\pi}^\pi|\Psi_t(\theta)-\Psi_t(\theta')|^2\sin^{-2}\frac{\theta-\theta'}2\,\dd\theta\,\dd\theta'$, a double integral as in equation~\eqref{eq:dispersion}. The integral converges, because $QD$ vanishes as a power at the nodes and at the soft edges and is smooth elsewhere. With $a=t(\cos\theta-\cos\theta')$ and a prime for the argument $\theta'$ this square is
\begin{equation}\label{eq:splitting}
|\Psi_0-\Psi_0'|^2\cos a+\big(|\Psi_0|^2+|\Psi_0'|^2\big)(1-\cos a)+2\sin a\,\Ima\big(\Psi_0^*\Psi_0'\big) .
\end{equation}
The last term is odd under a change of sign of both angles and drops out. The first term vanishes at late times by the Riemann--Lebesgue lemma. The second term gives $\int_0^\pi Q^2f\,\mathcal M_t\,\dd\theta$ with a function that is the same for all states,
\begin{equation}\label{eq:universal}
\begin{aligned}
\mathcal M_t(\theta)&=\frac1\pi\int_{-\pi}^\pi\frac{1-\cos a}{4\sin^2\frac{\theta-\theta'}2}\,\dd\theta' ,\\
\partial_t^2\mathcal M_t(\theta)&=\cos(t\cos\theta)\,J_0(t)-\cos\theta\,\sin(t\cos\theta)\,J_1(t) .
\end{aligned}
\end{equation} Integrated over all times the second derivative gives $|\sin\theta|$, the speed of free motion, so $\mathcal M_t$ grows as $t|\sin\theta|$. The difference $\mathcal M_t-t|\sin\theta|$ is concentrated within a distance of order $t^{-1/2}$ from the band edges, equally at both edges, and is of order $t^{-1/2}\theta_{\rm e}^{-2}$ at larger distances $\theta_{\rm e}$. The integral of this difference over the circle vanishes at late times, because the uniform density $f=\tfrac1\pi$ has the exact position $t^2(J_0^2+J_1^2)-tJ_0J_1=2t/\pi+O(1/t)$, and therefore the integral against every density that is bounded and continuous at the edges vanishes as well. The image wave thus has the mean position
\begin{equation}\label{eq:imagemean}
\sum_{m\ge1}m\,|\phi^{\rm im}_m(t)|^2=v_Qt-\avg{\chi'}_Q+o(1) .
\end{equation}

\paragraph{Proof of proposition~\ref{prop:lag} for short-range walls.}
Let $D=(1-z^2)h$ with $h$ analytic and free of zeros on the closed unit disk, let the chain have no bound states, and let $Q$ be real, smooth and normalized. With $1/h(z)=\sum_{j\ge0}\tilde h_jz^j$ the standing wave has the form
\begin{equation}\label{eq:wavetosite}
\frac{\chi_n(\theta)}{\sqrt{f(\theta)}}=\sqrt{\frac2\pi}\;\Rea\frac{\ee^{\ii n\theta}}{D(\ee^{-\ii\theta})}=\frac1{\sqrt{2\pi}}\sum_{j\ge0}\tilde h_j\,\frac{\sin\big((n+1-j)\theta\big)}{\sin\theta} .
\end{equation}
The terms with $j\le n$ form a polynomial of degree $n$ in $\cos\theta$, and the remaining terms are of order $\ee^{-n/n_{\rm w}}$ in the norm of the state, because $\sqrt f/\sin\theta$ is bounded. (In this appendix the range $n_{\rm w}$ of the wall is chosen large enough for all the estimates.) The wave $\ket{\chi_n}$ therefore lies within $O(\ee^{-n/n_{\rm w}})$ of the first $n+1$ sites, and by equation~\eqref{eq:orth} is orthogonal to the first $n$ sites. The squared norm of $\ket{\chi_n}$ is $1+R_{2n}$ by equation~\eqref{eq:gram}, where $R_k$ decays exponentially, since $\ee^{-2\ii\chi}=D(1/z)/D(z)$ is analytic in an annulus around the unit circle. Hence $\|K_n-\chi_n\|\le C\ee^{-n/n_{\rm w}}$, with the sign fixed by $\tilde h_0>0$. The amplitudes $\phi_n$ and $\phi^{\rm im}_n$ differ by at most this amount at every time, which proves the first statement of part (b). At fixed $n$ both amplitudes vanish as $t\to\infty$, so the sums $\sum_nn^k|\phi_n|^2$ and $\sum_nn^k|\phi^{\rm im}_n|^2$ with $k=1,2$ differ by $o(1)$, and equation~\eqref{eq:imagemean} gives parts (a) and (c). Equation~\eqref{eq:imagelag} at $t=0$ and $Q=1$ gives $\avg{\chi'}=\pi\sum_kk|D_k|^2$, which vanishes only for a constant $D$.\qed

\paragraph{Proof of proposition~\ref{prop:lag} for the general class.}
Softer edges and nodes make the wall long-ranged, and slow components stay close to the wall. The image source then bounds the position from below, and the concavity of the complexity gives the bound from above. Let $\mathcal P_n(t)$ be the probability of the evolving state $\psi_t=\ee^{-\ii Ht}Q(H)\ket\psi$ beyond the site $n$, so that the mean position is $\sum_{n\ge0}\mathcal P_n$. By equation~\eqref{eq:orth} the vector $\ket{v_n}=\sum_{m>n}\phi^{\rm im}_m\ket{\chi_m}$ has no component on the first $n+1$ sites. Completing the square with the overlaps~\eqref{eq:gram} gives
\begin{equation}\label{eq:pn}
\begin{gathered}
\mathcal P_n=\sum_{m>n}|\phi^{\rm im}_m|^2-\mathcal R_n+\big\|(1-P_{n+1})\psi_t-v_n\big\|^2,\\
\mathcal R_n=\sum_{m,m'>n}R_{m+m'}\,\phi^{\rm im\,*}_m\phi^{\rm im}_{m'} .
\end{gathered}
\end{equation}
The sum of the first term over $n$ is the mean position~\eqref{eq:imagemean} of the image wave, and the last term is positive. The term $\mathcal R_n$ is the interference of the emitted wave with the reflected wave. The coefficients $R_k$ decay only as a power of $k$, because the reflection amplitude is singular at the soft edges and the nodes. Moving the contour of $R_k$ into the disk turns $\mathcal R_n$ into integrals over products of two sums $\sum_{m>n}z^m\phi^{\rm im}_m$, one of them with the complex conjugate amplitudes, where $z$ runs along a radius that ends at a singular energy. By Parseval's theorem the sum over $n$ is bounded by the integral of $Q^2f$ divided by the distance from this energy, and this integral is finite, because the density vanishes there as a power. The terms with $n>M$ carry the additional factor $|z|^{2M}$, so the sum of $|\mathcal R_n|$ converges uniformly in time, each term of the sum vanishes at late times by the Riemann--Lebesgue lemma, and the mean position is at least $v_Qt-\avg{\chi'}_Q+o(1)$.

The upper bound uses the minimal property~\eqref{eq:variational}, by which the mean position is a functional of the density,
\begin{equation}\label{eq:functional}
\mathcal K_t[f]=\sum_{n\ge0}\min_{\deg p\le n}\int_0^\pi\big|Q\,\ee^{-\ii t\cos\theta}-p(\cos\theta)\big|^2f\,\dd\theta .
\end{equation}
This functional is concave and homogeneous of degree one. Hence $\mathcal K_t[f]\le\mathcal K_t[f+\varepsilon]-\mathcal K_t[\varepsilon]$ for every constant $\varepsilon>0$. For the constant density the lag vanishes, and by the lower bound the second term is at least $\varepsilon t\int_0^\pi Q^2\sin\theta\,\dd\theta+o(1)$. The first term belongs to a positive density, and for a positive density the lower bound is an equality. The standing waves with $m>n$ then span everything beyond the site $n$, so the last vector in equation~\eqref{eq:pn} is a combination of these waves with the overlaps $-\sum_{m'>n}R_{m+m'}\phi^{\rm im}_{m'}$, and the sum over $n$ of the squared norms is controlled in the same way as the sum of $\mathcal R_n$. The density $f+\varepsilon$ no longer vanishes at the singular energies, but the reflection amplitude of $f+\varepsilon$ is continuous at these energies. The jump of this amplitude across the radius vanishes as a power at the circle, and this power, in the place of the vanishing density, makes the integrals converge. The norms follow from the overlaps, because $\big\|\sum_{m>n}u_m\ket{\chi_m}\big\|^2\ge\rho\sum_{m>n}|u_m|^2$ at every $n$, where $\rho$ is the ratio of the least to the largest value of $f+\varepsilon$. (In this norm the functions $D(z)U(z)$ and $D(z^{-1})U(z^{-1})$, with $U=\sum_{m>n}u_mz^m$, have no common Fourier mode.) The terms linear in the time combine to $v_Qt$, and with the phase $\chi_\varepsilon$ of $f+\varepsilon$
\begin{equation}\label{eq:upper}
\limsup_{t\to\infty}\big(\mathcal K_t[f]-v_Qt\big)\le-\int_0^\pi\chi_\varepsilon'\,Q^2(f+\varepsilon)\,\dd\theta .
\end{equation}
As $\varepsilon\to0$ the right side tends to $-\avg{\chi'}_Q$ by the double integral of equation~\eqref{eq:dispersion}, in which the differences of $\ln(f+\varepsilon)$ are at most as large as the differences of $\ln f$. The lower and the upper bound together prove parts (a) and (c).

For part (b) a comparison of leading coefficients gives $\avg{\chi_n|K_n}=\sqrt{2\pi}\,D_0\prod_{i\le n}(2b_i)^{-1}$, which tends to one, because $\prod_{i\le n}2b_i\to\sqrt{2\pi}\,D_0$ by Szeg\H o's theorem, and $\avg{\chi_n|\chi_n}=1+R_{2n}\to1$. The amplitudes $\phi_n$ and $\phi^{\rm im}_n$ differ by at most $\|K_n-\chi_n\|$ at every time, and this norm therefore tends to zero.\qed

\paragraph{The complexity at every finite time.}
Equation~\eqref{eq:finitetime} holds because the standing waves with $m>n$ are a basis of the chain beyond the site $n$. Let an even amplitude $g\sqrt f$ be orthogonal to all these waves. Then $z^ngD$ has no negative Fourier modes, and dividing by $h$ shows that $A=(1-z^2)g$ has no modes below $-n$. The symmetry $A(z^{-1})=-z^{-2}A(z)$ bounds the degree of $A$ above by $n+2$ and forces $A(\pm1)=0$, so $g$ is a polynomial of degree at most $n$ in $\cos\theta$. The waves are independent as well, since a null combination with $U(z)=\sum_{m>n}u_mz^m$ would give $D(z)U(z)+D(z^{-1})U(z^{-1})=0$ for two summands without a common Fourier mode. The matrix $\hat R^{(n)}$ is compact by exponential decay, so $1+\hat R^{(n)}$ has a bounded inverse. Each term of the sum over $n$ is one minus a ratio of two Fredholm determinants, $\det\big(1+\hat R^{(n)}-\ket{\phi^{\rm im,(n)}}\bra{\phi^{\rm im,(n)}}\big)/\det\big(1+\hat R^{(n)}\big)$, where $\ket{\phi^{\rm im,(n)}}$ denotes the tail vector with $m>n$.

\paragraph{The second moment.}
The operator $\mathsf P=-\ii\partial_\theta$ is $-m$ on the mode $\ee^{-\ii m\theta}$ of $\Psi_t$, so the sum $\sum_{m\ge1}m^2|\phi^{\rm im}_m|^2$ is half the difference of the means of $\mathsf P^2$ and $\mathsf P|\mathsf P|$ in $\Psi_t$. The first mean is the integral of $(t\sin\theta+\chi')^2Q^2f+\big(\partial_\theta(Q\sqrt f)\big)^2$ over the circle. The second mean $g(t)$ is the real part of the integral of $(\mathsf P\Psi_t)^*\,|\mathsf P|\Psi_t$, in which the derivative acts on the factor $\ee^{-\ii t\cos\theta}$ or on $\Psi_0$. The first part is $\tfrac12t\,\dot g$, because $\ii[\cos\theta,\mathsf P|\mathsf P|]=\sin\theta\,|\mathsf P|+|\mathsf P|\sin\theta$, so that $\dot g$ is twice the real part of the integral of $(\sin\theta\,\Psi_t)^*\,|\mathsf P|\Psi_t$. The second part is a double integral of the form of equation~\eqref{eq:splitting}, with $\chi'Q^2f$ in the place of $Q^2f$, and tends to $2t\avg{\sin\theta\,\chi'}_Q$ by the property of $\mathcal M_t$. Hence
\begin{equation}\label{eq:secondode}
g=\tfrac12t\,\dot g+2t\avg{\sin\theta\,\chi'}_Q+o(1),\qquad\text{so that}\qquad g=4t\avg{\sin\theta\,\chi'}_Q+o(1) .
\end{equation}
A term proportional to $t^2$, which solves the homogeneous equation, is absent, because to leading order the mode number is $t\sin\theta$ and the contributions of $\theta$ and $-\theta$ to $g$ cancel. Together
\begin{equation}\label{eq:secondproof}
\avg{\hat n^2}_{Q,t}=\big\langle(t\sin\theta-\chi')^2\big\rangle_Q+\int_0^\pi\big(\partial_\theta(Q\sqrt f)\big)^2\,\dd\theta+o(1) ,
\end{equation}
which is equation~\eqref{eq:second}. For $Q=1$ the constant is half the integral of $|\partial_\theta D|^2$ over the circle, $\pi\sum_kk^2|D_k|^2$.

\paragraph{Approach to the constant and variance.}
Equation~\eqref{eq:approach} follows from an exact identity for the force, for a short-range wall and a smooth preparation $Q$. For any chain with $b_0=0$ and any solution $p_n(x)$ of the recurrence~\eqref{eq:recurrence}, define $W_{-1}(x)=0$ and, for $n\ge0$,
\begin{equation}\label{eq:virial}
W_n(x)=2b_{n+1}^2\big(p_n^2+p_{n+1}^2\big)+2b_{n+1}(a_{n+1}-x)\,p_np_{n+1} .
\end{equation}
Multiplying $b_{n+1}p_{n+1}+b_np_{n-1}=(x-a_n)p_n$ by $2(b_{n+1}p_{n+1}-b_np_{n-1})$ shows that the differences of these functions are the matrix elements of the force operator~\eqref{eq:force},
\begin{equation}\label{eq:virialdiff}
W_n(x)-W_{n-1}(x)=2\big(b_{n+1}^2-b_n^2\big)\,p_n(x)^2+2b_{n+1}(a_{n+1}-a_n)\,p_n(x)\,p_{n+1}(x) .
\end{equation}
Summed over all sites, these matrix elements give $\bra{p(x)}\hat F\ket{p(x)}$ with $\ket{p(x)}=\sum_np_n(x)\ket{K_n}$. The sum is the limit of $W_n$, which follows from $p_n(\cos\theta)\to\sqrt{2/(\pi f(\theta))}\cos(n\theta+\chi(\theta))$,
\begin{equation}\label{eq:virialF}
\bra{p(\cos\theta)}\hat F\ket{p(\cos\theta)}=\frac{\sin^2\theta}{\pi f(\theta)},\qquad\bra{p(\pm1)}\hat F\ket{p(\pm1)}=\frac1{\pi f_\pm},
\end{equation}
with the edge values by continuity. The force acts on the first sites only, and at late times the amplitude $\phi_n^Q(t)=\bra{K_n}\ee^{-\ii Ht}Q(H)\ket\psi$ there comes from the two band edges, where $f\simeq f_\pm\theta_{\rm e}^2$ at the distance $\theta_{\rm e}$ and $\int_0^\infty\theta_{\rm e}^2\,\ee^{\pm\ii t\theta_{\rm e}^2/2}\,\dd\theta_{\rm e}=\sqrt{\pi/2}\;\ee^{\pm3\ii\pi/4}\,t^{-3/2}$,
\begin{equation}\label{eq:edgewave}
\phi_n^Q(t)\simeq\sqrt{\frac\pi2}\;t^{-3/2}\sum_\pm\ee^{\mp\ii t\pm3\ii\pi/4}\,Q(\pm1)\,p_n(\pm1)\,f_\pm .
\end{equation}
Equation~\eqref{eq:virialF} then gives
\begin{equation}\label{eq:forcetail}
\avg{\hat F}_{Q,t}=\frac{f_{Q+}+f_{Q-}}{2t^3}+\frac{C_{\rm osc}\sin(2t+\phi_0)}{t^3}+O(t^{-4}) ,
\end{equation}
where $f_{Q\pm}=Q(\pm1)^2f_\pm$ and the oscillating term, with a constant amplitude $C_{\rm osc}$ and a constant phase $\phi_0$, is the interference of the two edges. The $t^{-4}$ term oscillates as well, because the two successive coefficients at each edge have a relative factor $\pm\ii$ for a real $Q$ and $\hat F$ is real symmetric. An oscillating term gains no power of $t$ under integration, so $\nbar_Q(t)-v_Qt-\Dbar_Q=\int_t^\infty(s-t)\avg{\hat F}_{Q,s}\,\dd s$ equals $(f_{Q+}+f_{Q-})/(4t)+O(t^{-3})$. With the square of this mean position subtracted, equation~\eqref{eq:secondproof} gives the variance~\eqref{eq:variance} and its DSSYK form~\eqref{eq:lengthvar}.

\paragraph{The third cumulant.}
Write $n_t(\theta)=t\sin\theta-\chi'(\theta)$ and $\mu_t=\avg{n_t}$, and let $C_1=\tfrac14(f_++f_-)$ and $C_2=-\tfrac12\big(f_+\chi'(0)+f_-\chi'(\pi)\big)$ be the coefficients of $1/t$ in the first and the second moment. For a short-range wall
\begin{equation}\label{eq:third}
\avg{\hat n^3}_t=\big\langle n_t^3\big\rangle+3\int_0^\pi n_t\,\big(\partial_\theta\sqrt f\,\big)^2\,\dd\theta+\int_0^\pi n_t'f'\,\dd\theta+o(1) ,
\end{equation}
and the third cumulant through its constant term is
\begin{equation}\label{eq:thirdcumulant}
\begin{aligned}
\kappa_3(\hat n)_t={}&\avg{(n_t-\mu_t)^3}
+3\int_0^\pi(n_t-\mu_t)[(\sqrt f)']^2\,\dd\theta
+\int_0^\pi n_t'f'\,\dd\theta\\
&+\frac{3C_1}{t}\big(2\mu_t^2-\avg{n_t^2}\big)-\frac{3C_2\mu_t}{t}+o(1).
\end{aligned}
\end{equation}
The third moment is half the mean of $|\mathsf P|^3-\mathsf P^3$ in the image wave. With the sign of $\sin\theta$ in the place of the sign of $\mathsf P$ the cubic form of a packet with the real amplitude $r$ and the phase slope $k$ is the integral of $k^3r^2+3k(r')^2+k'(r^2)'$, which gives equation~\eqref{eq:third}. The slow components, at distances of order $t^{-1/2}$ from the band edges, contribute at order one, but equally in the two forms. In the variable $y$, $\sqrt t$ times the distance from the edge, the packet of these components is $y\,\ee^{\pm\ii y^2/2}$, and the cubic moment of the modulus of the modes equals the signed cubic form, because the amplitude vanishes linearly at the edge. The coefficient $C_2$ follows as $C_1$ did, from the operator $-[H,[H,\hat n^2]]-2(1-H^2)$, which decays exponentially along the chain, and from the polynomials at the edges $x=s=\pm1$, which are $s^n(A_sn+B_s)$ up to exponentially small terms, with $A_s^2=2/(\pi f_s)$ and $B_s/A_s$ equal to the lag $\chi'$ at the edge. For the uniform chain $C_1=1/\pi$ and $C_2=-2/\pi$, in agreement with an exact sum rule.

\paragraph{Proof of proposition~\ref{prop:prep}(b), zeros in the band.}
Write $\Sigma_B=\sum_{j<B}p_j(\xi)^2$. By equation~\eqref{eq:overlap} and the Cauchy--Schwarz inequality,
\begin{equation}\label{eq:overlapbound}
\big|\bra{\xi,B}(H-\xi)\ket\phi\big|^2\le b_B^2\,\frac{p_{B-1}(\xi)^2+p_B(\xi)^2}{\Sigma_B}\,\big(|\phi_{B-1}|^2+|\phi_B|^2\big).
\end{equation}
The ratio on the right tends to zero for every $\xi$ in the band, a property known as \emph{Nevai's condition} \cite{BLS2010}. Over any fixed number $k$ of consecutive sites far along the chain $p_j(\xi)$ is, up to normalization, close to a solution of the uniform recurrence, which oscillates inside the band and is a linear function of $j$ at the edges, up to signs. In both cases the sum of the $k$ squares exceeds the last two by a factor that grows without limit with $k$.

The evolving prepared state is $(H-\xi)\ket{\phi(t)}$ with $\ket{\phi(t)}=\ee^{-\ii Ht}\ket{\phi(0)}$ and a fixed normalizable $\ket{\phi(0)}$, since the preparation commutes with the evolution. For an energy distribution with a density each amplitude $\phi_n(t)$ vanishes as $t\to\infty$ by the Riemann--Lebesgue lemma. In the sum of equation~\eqref{eq:overlapbound} over $B$ the terms up to any fixed $B$ therefore vanish at late times, and the terms at larger $B$ are bounded, uniformly in time, by the largest value of the ratio at these $B$. The mean of the last term of equation~\eqref{eq:zeroid} tends to zero, which proves equation~\eqref{eq:relabel} for one zero.

Several zeros are applied one at a time. On its own chain the state $(H-\xi)\ket\psi$ has the Lanczos coefficients $(b_n^\xi)^2=b_{n+1}^2\,\Sigma_n\Sigma_{n+2}/\Sigma_{n+1}^2$ and $a_n^\xi=a_{n+1}+b_{n+2}\,p_{n+1}p_{n+2}/\Sigma_{n+2}-b_{n+1}\,p_np_{n+1}/\Sigma_{n+1}$, with $\Sigma_n=\sum_{j<n}p_j^2$ and all polynomials at $\xi$. The new chain is the original chain moved by one site, with corrections that vanish because $p_n^2/\Sigma_{n+1}\to0$, so the new coefficients have the limits $0$ and $\tfrac12$ again and the argument applies to the next zero. The state that evolves is $Q(H)\ket\psi$ throughout. For each zero $\xi_i$ this state has the form $(H-\xi_i)\ket\phi$ with the fixed vector $\ket\phi=\prod_{k\ne i}(H-\xi_k)\ket\psi$, so the positions on successive chains differ by one at late times. The shifts add, which proves part (b).\qed

\paragraph{Proof of proposition~\ref{prop:prep}(c), zeros outside the band.}
The density $Q^2f$ is again of the form~\eqref{eq:class}, with the zeros of $Q_{\rm in}$ added to the zeros of $f$, so proposition~\ref{prop:lag}(a) gives the constant of the prepared state on its own chain. Let $z_j$ be the solution of $\tfrac12(z+z^{-1})=\xi_j$ inside the unit disk. Then
\begin{equation}\label{eq:qout}
Q_{\rm out}(\cos\theta)^2\propto\prod_j\big|1-z_j\ee^{\ii\theta}\big|^2\,\big|1-z_j\ee^{-\ii\theta}\big|^2=\prod_j\big|1-z_j\ee^{\ii\theta}\big|^4,
\end{equation}
where the last step uses that the zeros are real or come in conjugate pairs. The emission amplitude of the prepared state is therefore $D\prod_j(1-z_jz)^2$ times the factors of the zeros in the band. Each zero in the band adds $1$ to the lag at every energy (appendix~\ref{app:edges}), and each zero outside adds
\begin{equation}\label{eq:poissonlag}
2\,\frac{\dd}{\dd\theta}\arg\big(1-z_j\ee^{\ii\theta}\big)=1-\Rea\frac{1+z_j\ee^{\ii\theta}}{1-z_j\ee^{\ii\theta}} .
\end{equation}
The density is even in $\theta$, and the mean of $(1+z\ee^{\ii\theta})/(1-z\ee^{\ii\theta})$ over $\pm\theta$ is $(z^{-1}-z)/(2\xi-2\cos\theta)=\sqrt{\xi^2-1}/(\xi-x)$, so the average of equation~\eqref{eq:poissonlag} is $1-\Rea G_Q(\xi_j)/G_\infty(\xi_j)$. By part (c) of proposition~\ref{prop:lag} the remaining average $-\avg{\chi'}_Q$ is the constant $\Dbar_Q$ on the reference chain.\qed

\section{Edges, filters, bound states and several bands}\label{app:edges}

The first half of this appendix treats the band edges and the least lag of section~\ref{sec:fixes}, and the second half filters of the energy, bound states and chains with several bands.

\paragraph{Edges and nodes.}
Emission amplitudes multiply, so every factor of the energy distribution adds its own phase. The density~\eqref{eq:class} has the amplitude
\begin{equation}\label{eq:Dproduct}
D(z)=(1-z)^{\alpha_++\frac12}\,(1+z)^{\alpha_-+\frac12}\prod_j2^{-\gamma_j}\big(1-2\xi_jz+z^2\big)^{\gamma_j}\;\ee^{V_D(z)},
\end{equation}
where $V_D$ is analytic in the disk with the real part $\tfrac12V$ on the circle (the factor $2^{-\gamma_j}$ accounts for $|1-2\xi_j\ee^{\ii\theta}+\ee^{2\ii\theta}|=2|\cos\theta-\xi_j|$). With $\xi_j=\cos\theta_j$ and $\chi_V=\Ima V_D$, the phase of $D$ for $0<\theta<\pi$ is $\tfrac12(\alpha_++\tfrac12)(\theta-\pi)+\tfrac12(\alpha_-+\tfrac12)\,\theta+\chi_V(\theta)$ plus $\gamma_j\theta$ for each zero, with a jump by $-\pi\gamma_j$ at $\theta_j$. The jumps sit where the density vanishes and do not contribute to averages, which gives equation~\eqref{eq:lagrules}. For the rotors equation~\eqref{eq:lagrules} gives the constant $-\tfrac{d-1}2$ of section~\ref{sec:wall}.

\paragraph{Softer edges and nodes.}
The constant keeps the value~\eqref{eq:lagrules} for every density of the class~\eqref{eq:class}, and what changes is how the constant is reached. An edge of any exponent $\alpha_\pm>-\tfrac12$ keeps the order $1/t$. With exponents other than $\tfrac12$ the coefficients have a tail \cite{KMVV2004}, $a_n\simeq(\alpha_-^2-\alpha_+^2)/4n^2$ and $b_n\simeq\tfrac12-(\alpha_+^2+\alpha_-^2-\tfrac12)/8n^2$ on a chain without nodes, and the velocity $[4b_n^2-(\cos\theta-a_n)^2]^{1/2}$ of the component at the energy $\cos\theta$ still differs from $\sin\theta$ when the component has reached the site $n\simeq t\sin\theta$. The distance that remains to be gained or lost after the time $t$ is the integral of the difference of the two velocities from $t$ to infinity along $n=s\sin\theta$. Averaged over the energies this distance is
\begin{equation}\label{eq:softedge}
K(t)-vt-\Delta\simeq\frac1{4t}\int_0^\pi\frac{f(\theta)}{\sin\theta}\,\Big[\frac{\alpha_+^2-\tfrac14}{1-\cos\theta}+\frac{\alpha_-^2-\tfrac14}{1+\cos\theta}\Big]\,\dd\theta .
\end{equation}
Where the integral diverges at an edge, for $\alpha_\pm\le\tfrac12$, the integral stands for the analytic continuation in the exponent. At $\alpha_\pm=\tfrac12$ the zero of $\alpha_\pm^2-\tfrac14$ cancels the pole of the integral, and the continuation gives equation~\eqref{eq:approach}. On chains with edge exponents between $-\tfrac25$ and $2$ exact evolution confirms the coefficient of $1/t$ within $3\times10^{-3}$. For the rotors, with $\alpha_\pm=\alpha$, the right side is $v\,\alpha(\alpha+1)/2t$ and vanishes on $S^2$.

A node of non-integer power gives the image source a tail in which the weights fall off as $k^{-2-2\gamma_j}$. At the time $t$ the part of the source farther than $t\sin\theta_j$ behind the first site has not yet arrived, where $\sin\theta_j$ is the velocity at the energy $\xi_j=\cos\theta_j$ of the node. The mean position of the image wave therefore stays above $vt+\Delta$ by an amount of order $(t\sin\theta_j)^{-2\gamma_j}$, and the passage from the image wave to the sites of the chain adds a term of the same order. For $\gamma_j<\tfrac12$ this approach is slower than the $1/t$ of a short-range wall. With the energy distribution $\propto|x|^{1/2}(1-x^2)^{1/2}\,\dd x$, a node of power $\gamma=\tfrac14$ at the centre of the band, exact evolution gives an excess of the order $t^{-1/2}$, and the image wave accounts for a little more than half of this excess. An energy that a preparation removes has $\gamma=1$. The corresponding factor $1-2\xi z+z^2$ in $D$ is a polynomial, the source ends two sites farther behind, and the approach stays of order $1/t$.

A hopping that approaches its limit from below as slowly as $b_n\simeq\tfrac12(1-g_{\rm C}/n)$ acts like a repulsive Coulomb potential along the chain. The mean force $g_{\rm C}\avg{\sin^{-2}\theta}/t^2$ then decays so slowly that its first moment diverges, and in the place of a constant the position has the drift $-g_{\rm C}\avg{\sin^{-2}\theta}\ln t$.\footnote{On the chain $b_n^2=\tfrac{n(n+1)}{(2n+1)(2n+3)}$, with $g_{\rm C}=\tfrac12$, the average is the Green's function at the edge of the band, and the slope in $\ln t$ approaches the predicted value $-g_{\rm C}\avg{\sin^{-2}\theta}=-\tfrac32\int_0^\infty\frac{u\,\ee^{-u}}{1+u}\,\dd u$.}

\paragraph{The least lag at a prescribed speed.}
Write $F=\sqrt\pi D$, a unit vector of nonnegative Fourier modes on the circle with the measure $\dd\theta/(2\pi)$. For every real $\varpi$ the lag and the velocity obey $-\Delta+\varpi v=\avg{\mathsf N+\varpi\mathsf T}_F\ge E(\varpi)$, and maximizing over $\varpi$ gives the inequality~\eqref{eq:optimal}. The bound is sharp because the ground state is itself the amplitude of a wall. The resolvent of $\mathsf N+\varpi\mathsf T$ is compact, so a ground state $F$ exists. Suppose that $F=IF_0$ with an \emph{inner factor} $I$, a function that is analytic in the disk with unit modulus on the boundary. Then $F_0$ has the same energy distribution and the same velocity, and a smaller mean mode number, since multiplication by $I$ moves a wave to higher modes. The ground state therefore has no such factor, and in particular no zeros in the disk. The ground state is unique up to a phase, since two ground states would have a combination that vanishes at $z=0$, and is even in $z$. Perturbation theory gives $E'=v$ with $E$ strictly concave. Packets concentrated at the centre of the band and at the band edges show that $E'$ runs from $1$ at $\varpi\to-\infty$ to $0$ at $\varpi\to\infty$, so every velocity in $(0,1)$ is reached. The amplitudes $F(rz)$ with $r<1$ belong to walls with threshold resonances and approach $F$ as $r\to1$, and a small change of $\varpi$ restores the speed. The least value $\mathcal L(v)$ is therefore the infimum over the class~\eqref{eq:class}.

A wall of this class attains the bound only at $v=2/\pi$. Near $z=1$ the amplitude is $F=(1-z)^\delta h$ with $\delta=\alpha_++\tfrac12$ and $h$ analytic and nonzero there. In the ground-state equation $(\mathsf N+\varpi\mathsf T-E)F=0$ the term $\mathsf NF=zF'$ contains the power $(1-z)^{\delta-1}$ if $\delta$ is not an integer, and $\mathsf TF$ contains the logarithm of $P_+|\sin\theta|=[1+(z^{-1}-z)\operatorname{artanh}z]/\pi$ if $\delta$ is an integer. No other term can cancel the power or the logarithm. Hence $\varpi=0$, and $F$ is constant.
Near free emission the cost is quadratic. The cosine series of $|\sin\theta|$ gives $E(\varpi)=2\varpi/\pi-C\varpi^2+O(\varpi^3)$ with $C=2\pi^{-2}\sum_{j\ge1}1/[j(4j^2-1)^2]=(3-4\ln2)/\pi^2$, hence $\mathcal L(v)=(v-2/\pi)^2/(4C)+O(|v-2/\pi|^3)$.

\paragraph{The slowest and the fastest walls.}
At the two ends of the range the optimal packet is long in the image coordinate $y$, and the problem becomes one on a continuous half-line. For $\varpi\to\infty$ the packet sits at the band edges, where $|\sin\theta|\simeq|p|$ with $p$ conjugate to $y$. The energy of $y+\varpi|p|$ is $e_0\sqrt\varpi$ by scaling, and the maximum of $e_0\sqrt\varpi-\varpi v$ is $e_0^2/4v$. For $\varpi\to-\infty$ the packet sits at the centre of the band, where $|\sin\theta|\simeq1-\tfrac12p^2$. Then $E-\varpi\simeq|a_{\rm Ai}|(|\varpi|/2)^{1/3}$, and maximizing against $|\varpi|(1-v)$ gives the second formula~\eqref{eq:speed-ends-lead}.

The next terms fix the origin of the coordinate $y$, which depends on the first image sites. Only even modes $z^{2j}$ occur, and in the variable $w=z^2$ the operator $\mathsf T$ has the symbol $\tfrac12|1-w|$. At the slow end the amplitude near the wall is annihilated by this operator. The solution is $(1-w)^{-3/2}$, because $|1-w|(1-w)^{-3/2}=-\bar w(1-\bar w)^{-1/2}$ contains negative modes only. The coefficients $\Gamma(j+\tfrac32)/\Gamma(j+1)\simeq(j+\tfrac34)^{1/2}$ of this solution continue the behaviour $y^{1/2}$ of the continuum solution, with the origin at the mode number $2j=-\tfrac32$, so $E\simeq e_0\sqrt\varpi-\tfrac32$. At the fast end $1-|\sin\theta|=|1+w|^2g$ with $g=1/[4(1+|\sin\theta|)]$, and the amplitude near the wall is $1/[(1+w)^2g_+(w)]$, where $g=|g_+|^2$ on the circle with $g_+$ analytic and free of zeros in the disk. The coefficients of this amplitude grow as $j+1+\kappa_g$ with
\begin{equation}\label{eq:fast-shift}
\kappa_g=\frac1\pi\int_0^{\pi/2}\frac{\ln\cos(\phi/2)}{\sin^2\phi}\,\dd\phi=-\frac14+\frac1{2\pi},
\end{equation}
which places the origin at $2j=-2(1+\kappa_g)=-\tfrac32-\tfrac1\pi$. At the next order the energy acts as a source near the wall. The source produces a logarithm of the mode number, which is cut off at the length $\sqrt\varpi$ of the packet, and at the slow end the origin moves by $-\tfrac{e_0}{4\pi}\,\varpi^{-1/2}\ln\varpi$. The ground-state energy changes by the same amount and the least lag by $-\tfrac v\pi\ln\tfrac1v$. The constants agree with numerical evaluation to six digits, and the ground-state energies at $\varpi=400$, $1600$ and $6400$ give the coefficient $-\tfrac1\pi$ of the logarithm within one per cent.

\paragraph{Short-range walls and the bound.}
How closely can a short-range wall come to the bound? The square-root edges of such a wall require zeros of the emission amplitude at $z=\pm1$, where the ground state $F_v$ of the bound does not vanish. Let the image source have sites up to $k_{\max}$. Then $F$ is a polynomial of this degree, and we require real coefficients, simple zeros at $z=\pm1$ and no other zeros on the closed disk. The Jost function is then analytic and free of zeros on a neighbourhood of the disk, so the wall is short-ranged by the theorem quoted below equation~\eqref{eq:class}. The least lag of these walls at the speed $v$ is
\begin{equation}\label{eq:sharpness}
\mathcal L(v)+\frac{2\,F_v(1)^2}{\ln k_{\max}}+O\big((\ln k_{\max})^{-2}\big),
\end{equation}
with $F_v$ normalized on the circle and $F_v(1)\ne0$ at every speed. At $v=2/\pi$ the coefficient is exactly $2$. A short-range wall thus comes arbitrarily close to the bound, logarithmically in the number of image sites. A related problem, the largest speed of a state confined to the first sites of the uniform chain, is solved in \cite{LC2026}.

Equation~\eqref{eq:sharpness} is the value of a minimum with one linear constraint. An amplitude $F_v+h$ exceeds the least lag at the same speed by the quadratic form of $\mathsf N+\varpi\mathsf T-E$ in $h$. The zeros at $z=\pm1$ fix the overlap $\avg{e|h}=-F_v(1)$ of the even part of $h$ with the vector $\ket e=\sum_{2j\le k_{\max}}z^{2j}$. The normalization makes $h$ orthogonal to $F_v$ up to terms of second order, and on this complement the form has an inverse. The least excess is therefore $F_v(1)^2$ divided by the matrix element of this inverse in $\ket e$. At high modes the form is $\mathsf N$ up to a bounded operator, and the matrix element is $\sum_{2j\le k_{\max}}(2j+1)^{-1}+O(1)=\tfrac12\ln k_{\max}+O(1)$. The optimal correction spreads over all scales up to $k_{\max}$ with the amplitudes $1/k$, which is why a zero at one point of the circle costs nothing in the limit. The least excess is attained by an admissible amplitude, the product of $F_v$, cut off at $z^{2m}$ with $m=\lfloor k_{\max}/4\rfloor$, and $1-H_m^{-1}\sum_{j=1}^mz^{2j}/j$ with $H_m=\sum_{j=1}^m1/j$. The second factor has simple zeros at $z=\pm1$ and no others on the closed disk, and small changes that restore the speed and remove zeros of the first factor cost $O(H_m^{-2})$.

The value $F_v(1)$ does not vanish. For $\varpi>0$ the elements of $\mathsf N+\varpi\mathsf T$ between different even modes are negative, so the coefficients of $F_v$ are positive, and at $\varpi=0$ the ground state is constant. For $\varpi<0$ a zero at $z=1$ would give $F_v'(1)=-\tfrac\varpi\pi\int_0^1F_v(r)\,\dd r>0$ by the ground-state equation, since the elements of $\mathsf T$ in the column of $z^{2j}$ add up to $1/[\pi(2j+1)]$, in contradiction to $F_v>0$ inside the disk.

\paragraph{General filters.}
Let $W$ be analytic on the band. The matrix element of $W$ between the sites $j$ and $k$ vanishes when $W$ is a polynomial of degree lower than $|j-k|$, so the error of the best polynomial approximation bounds the matrix element by $C\ee^{-|j-k|/m_W}$, with a range $m_W$ that depends on $W$ only and is the same on every chain. Far along the chain the elements depend only on the distance $m=|j-k|$ and approach the Fourier coefficients $W_m=\tfrac1\pi\int_0^\pi W(\cos\theta)\cos m\theta\,\dd\theta$, with $H$ in the units in which the band is $[-1,1]$. The operator in equation~\eqref{eq:filterflow} therefore differs from the function $\sum_{m\ge1}m\,W_m\cos m\theta$ of the Hamiltonian, $H=\cos\theta$, only by an operator that is confined to the start of the chain, up to an arbitrarily small remainder. The mean of the confined operator vanishes once the state has left, and the mean of the function is conserved. Integration over the strength $\eta$ of the filter gives equation~\eqref{eq:filterlate}. The argument needs only that $a_n\to0$ and $b_n\to\tfrac12$ at every strength. The limit therefore holds for every reference state without bound states whose density is positive on the band \cite{Denisov2004}, also when the two positions have no late-time constants.

\paragraph{Real powers of a zero.}
The filter $W=-\ln(x-\xi)^2$ with strength $\eta=\gamma$ multiplies the density by $|x-\xi|^{2\gamma}$. For $\xi=\cos\theta_\xi$ in the band $W_m=\tfrac2m\cos m\theta_\xi$, the weight $m$ cancels the decay, and the sum in equation~\eqref{eq:filterlate} is $-1$ plus delta functions at the energy of the zero. A state that avoids this energy sees only the $-1$. The factor $|x-\xi|^{2\gamma}$ therefore lowers the position on the state's own chain by $\gamma$ sites for every real $\gamma>0$, as parts (a) and (c) of proposition~\ref{prop:lag} prove for $Q=|x-\xi|^\gamma$. At a band edge $W=-\ln(1\mp x)$ with strength $\eta=\delta$ has $W_m=(\pm1)^m/m$, and a factor $(1\mp x)^\delta$ lowers the position by $\tfrac\delta2$.

\paragraph{Bound states.}
With bound states the Jost function has zeros $z_j$ inside the unit disk, with $\tfrac12(z_j+z_j^{-1})=x_j$. In the band the states are still the standing waves~\eqref{eq:szego} up to exponentially small terms \cite{DS2006b}, but their phase is now
\begin{equation}\label{eq:boundphase}
\chi=\arg D-\sum_j\arg\frac{z-z_j}{1-z_jz} .
\end{equation}
The part of the state in the band leaves the wall with the lag $\chi'$, by equation~\eqref{eq:imagelag}, which uses only the symmetry $\chi(-\theta)=-\chi(\theta)$, and the interference with the bound part dies out once the packet has left. Equation~\eqref{eq:poissonlag} gives the derivative of the new terms, and the average of this derivative is the sum in equation~\eqref{eq:boundconstant}. On the uniform chain with $|a_0|>\tfrac12$ on the first site the bound state has the weight $1-1/(4a_0^2)$. The lag of the continuous part then averages to zero, and the constant $+1/(4a_0^2)$ comes from the bound part alone. A first hopping with $b_1^2>\tfrac12$ binds two states, and the part in the band contributes $+1/(4b_1^2)$, the constant~\eqref{eq:defect} with the opposite sign. For the brane of section~\ref{sec:branes} with $1<|y|<q^{-1}$ the factor $(yz;q)_\infty$ of equation~\eqref{eq:awdensity} turns into $(1-z/y)(yqz;q)_\infty$ in $D$, and equation~\eqref{eq:bound} gives the bound part.

\paragraph{Several bands.}
Equation~\eqref{eq:levinsonp} follows from a count of states, as equation~\eqref{eq:levinson} does. Each of the first $n+1$ sites holds one state. In the count~\eqref{eq:friedel}, integrated over all quasimomenta, the oscillating term takes one quarter of a state at each of the $2\nu$ band edges, unless the edge carries a threshold resonance, and $N_{\rm b}$ states are bound. The mean lag over all quasimomenta is therefore $\tfrac{\nu+1}2-N_{\rm b}$, and each resonant edge adds $+\tfrac12$ to the constant. A state launched from a distant site weights the quasimomenta by $|\Phi_k|^2$ at this site, and averaged over the sites of a cell the weights are uniform. For a distant launch on the alternating chain both sites of the cell have this average value. The exact standing waves of this chain give the lag $\tfrac12+\tfrac12\,\partial_k\arg\big(b_{\rm e}+b_{\rm o}\ee^{2\ii k}\big)$, whose phase has a winding number that distinguishes the two phases of the model. Averaged over the energy distribution of the first site, this lag gives the constant $-\tfrac32$ for $b_{\rm o}>b_{\rm e}$. For $b_{\rm o}<b_{\rm e}$ the part of the state in the bands contributes $-\tfrac12b_{\rm o}^2/b_{\rm e}^2$, and the bound part contributes its weight times its mean position, $2b_{\rm o}^2/b_{\rm e}^2$. At $b_{\rm o}=b_{\rm e}$ the chain is uniform and the constant is $-1$, which neither side approaches, because the late-time limit is taken before the gap closes.

\section{Formulas for DSSYK, Askey--Wilson and Jacobi chains}\label{app:dssyk}\label{app:DS}\label{app:sumrule}

This appendix contains the computations behind section~\ref{sec:dssyk}, for the constants at infinite and finite temperature, bridges of fixed length, JT gravity, branes and the chain of one particle. The last paragraph derives an exact sum rule for rotors and Jacobi chains.

\paragraph{Density and constants at infinite temperature.}
By the Jacobi triple product, $(q;q)_\infty|(\ee^{2\ii\theta};q)_\infty|^2=2+2\sum_{k\ge1}(-1)^kq^{k(k-1)/2}(1+q^k)\cos2k\theta$, which gives the moments $\avg{\cos2m\theta}$ used in section~\ref{sec:exact}. Substituting the moments in equation~\eqref{eq:qdigamma} gives the first form of equation~\eqref{eq:c0}. Euler's expansion $(z^2;q)_\infty=\sum_k(-1)^kq^{k(k-1)/2}z^{2k}/(q;q)_k$ with the normalization $\pi\sum_k|D_k|^2=1$ gives the second form. The density itself is $f=\tfrac2\pi\sin\theta\sum_{m\ge0}(-1)^mq^{m(m+1)/2}\sin(2m+1)\theta$, another form of the triple product. The average of $\sin\theta$ in this density is the growth rate of the length, which was computed to all orders in $\lambda$ before (section~\ref{sec:intro}) and increases from $\tfrac8{3\pi}$ at $q=0$ to $1$ as $q\to1$,
\begin{equation}\label{eq:velocity}
v=\avg{\sin\theta}=\frac8\pi\sum_{m\ge0}\frac{(-1)^{m+1}\,q^{m(m+1)/2}}{(2m-1)(2m+1)(2m+3)} .
\end{equation}

\paragraph{Thermal moments and the one-loop term.}
With the Fourier coefficients $f_k=(-1)^kq^{k(k-1)/2}(1+q^k)$ of the density and $\int_0^\pi\cos(n\theta)\ee^{-\beta E_w\cos\theta}\dd\theta=\pi(-1)^nI_n$, where the Bessel functions $I_n$ have the argument $\beta E_w$,
\begin{equation}\label{eq:bessel}
\begin{aligned}
\avg{\cos2j\theta}_\beta&=\frac{I_{2j}+\tfrac12\sum_{k\ge1}f_k\big(I_{2k+2j}+I_{2|k-j|}\big)}{I_0+\sum_{k\ge1}f_kI_{2k}} .
\end{aligned}
\end{equation}
At small $\lambda$ the weight is $\exp\big\{\lambda^{-1}[-2\vartheta^2+4u(1+\tfrac\lambda4)\tfrac{\sin\vartheta}{\cos u}]+\ln\cos\vartheta\big\}$ in $\vartheta=\theta-\tfrac\pi2$, up to corrections of relative order $\lambda^2$ and exponentially small terms. The weight has its maximum at $\vartheta=u+\lambda\frac{u-\tan u}{4(1+u\tan u)}+O(\lambda^2)$ with variance $\sigma^2=\frac\lambda{4(1+u\tan u)}$ and third derivative $-4u/\lambda$ of the exponent, which moves the mean of $\vartheta$ from the maximum by $-2u\sigma^4/\lambda$. Laplace's method for the function $-2\ln(2\cos\vartheta)-\tfrac\lambda2$ of equation~\eqref{eq:cexp} gives equation~\eqref{eq:oneloop}. The exact formula reproduces $\Dbar^{(1)}(u)$ for $u$ between $\tfrac3{10}$ and $\tfrac65$ to within $5\times10^{-6}$ after extrapolation in $\lambda$.

\paragraph{Series coefficients.}
Expanding $\coth(\lambda m/2)$ and $\ee^{-\lambda m(m+1)/2}$ in equation~\eqref{eq:c0} and summing over $m$ with the Abel sums $\sum_{m\ge1}(-1)^mm^k=-\eta(-k)$ gives
\begin{equation}\label{eq:ap}
\Delta_0^{(\nu)}=-\delta_{\nu,1}+\sum_{\substack{i,j\ge0\\j+2i=\nu}}\frac{(-1)^j\,2B_{2i}}{2^j\,j!\,(2i)!}\sum_{k=0}^j\binom jk\big[-\eta(1-j-k-2i)\big],
\end{equation}
with Bernoulli numbers $B_{2i}$ and the Dirichlet eta function, $\eta(-k)=(2^{k+1}-1)B_{k+1}/(k+1)$ for $k\ge1$ and $\eta(0)=\tfrac12$. The summation is asymptotic by Boole's version of the Euler--Maclaurin formula \cite{BCM2009}. The first coefficients are
\begin{equation}\label{eq:aplist}
\begin{gathered}
\Delta_0^{(\nu)}=-\tfrac14,\quad-\tfrac7{96},\quad-\tfrac1{64},\quad-\tfrac{211}{46080},\quad-\tfrac7{3072},\\
-\tfrac{12539}{7741440},\quad-\tfrac{1097}{737280},\quad-\tfrac{591101}{353894400},\quad-\tfrac{182827}{82575360}
\end{gathered}
\end{equation}
for $\nu=1,\dots,9$.

\paragraph{Monotonicity of the thermal constant.}
Expand $q^j/(1-q^j)$ as a geometric series in equation~\eqref{eq:qdigamma}. Summing over harmonics at fixed $q^k$ gives a function strictly increasing in $\cos 2\theta=2x^2-1$. Folding the thermal measure onto $z=|x|$ multiplies the infinite-temperature weight by $\cosh(\beta E_w z)$. The derivative of the thermal average with respect to $\beta$ is the covariance of the increasing constant $\Delta(\theta)$ with $E_wz\tanh(\beta E_wz)$ and is positive. The factor $1/|(y\ee^{\ii\theta};q)_\infty|^2$ of a brane, averaged over $x$ and $-x$, is the product of $\prod_{k\ge0}[(1+y^2q^{2k})^2-4y^2q^{2k}x^2]^{-1/2}$ and the hyperbolic cosine of a function that is odd and monotonic in $x$. The averaged factor grows with $|x|$ as well, so at infinite temperature a brane raises the constant for either sign of $y$.

\paragraph{States of fixed length.}
The state $\ket r$ has the density $p_r^2f$ with the normalized $q$-Hermite polynomial $p_r=H_r(\cdot|q)/\sqrt{(q;q)_r}$, whose zeros are simple and lie inside the band. Rogers' expansion $H_r(\cos\theta|q)=\sum_k\binom rk_q\ee^{\ii(r-2k)\theta}$, with the $q$-binomial coefficients $\binom rk_q=(q;q)_r/[(q;q)_k(q;q)_{r-k}]$, turns averages in the state $\ket r$ into averages at infinite temperature,
\begin{equation}\label{eq:rogers}
\begin{aligned}
\avg{\cos2j\theta}_r=\frac1{2(q;q)_r}\sum_{i,k=0}^r\binom ri_q\binom rk_q\Big[\avg{\cos2(r-i-k+j)\theta}
+\avg{\cos2(r-i-k-j)\theta}\Big].
\end{aligned}
\end{equation}

\paragraph{A launch at a distant site.}
This paragraph derives the limits~\eqref{eq:chord-crossover} and~\eqref{eq:rebuilt-limit}. By equation~\eqref{eq:reflection} the state $\ket r$ acts as a source on the site $r$ and a second source on the site $-r$ with the phase $\ee^{2\ii\chi}$. Each source sends out a free wave with uniformly distributed $\theta$ and the velocity $\sin\theta$. The interference of the two waves carries the factor $\ee^{2\ii r\theta}$ and drops out as $r\to\infty$, so in this limit the position divided by $r$ has the probability distribution of $|1+\tilde tX|$. This distribution is normalized to one, so no probability is missed near the wall, where the standing waves are inaccurate. The means converge as well, since the norm of $(\hat n-r)\,\ee^{-\ii Ht}\ket r$ is at most of order $t$, and give equation~\eqref{eq:chord-crossover}. Bounds that hold at every time place the absolute displacement between $\nbar_r-r$ and $K_r$ \cite{CM2026}.

The uniform chain shows where the thresholds come from, because the state's own chain is explicit in this case. The density of $\ket r$ is $\tfrac2\pi\sin^2(r+1)\theta$, and its orthogonal polynomials, known as \emph{sieved ultraspherical polynomials} \cite{AAA1984}, have the hoppings
\begin{equation}\label{eq:sieved}
4b_n^2=1-\frac1{k+1}\quad\text{at }n=k(r+1)\ge1,\qquad
4b_n^2=1+\frac1{k+1}\quad\text{at }n=k(r+1)+1,
\end{equation}
with $k=0,1,2,\dots$, and $4b_n^2=1$ on all other links. The first link, $4b_1^2=2$, is the same as for a site in an infinite chain. Each later pair of changed links reflects the amplitude $-1/(k+1)$ at every energy. The front reaches the $k$th pair at $\tilde t\simeq k$, and beyond the $l$th pair the front has the probability $\prod_{k=1}^{l}[1-(k+1)^{-2}]=(l+2)/(2l+2)$. For other walls Lanczos iteration gives disturbed places that are a few sites wide and lie near the same multiples of $r$.

For any fixed wall the limit follows from the variational form~\eqref{eq:variational}, which asks how well polynomials of degree $yr$ reproduce $\ee^{-\ii t\cos\theta}$ in the weight $\pi p_r^2f\to1+\Rea U$ with $U=\ee^{2\ii r\theta+2\ii\chi}$. The weight couples the target only to its sidebands $U^j\ee^{-\ii t\cos\theta}$ with integer $j$. A sideband oscillates with the local mode number $r(\tilde t\sin\theta+2j)$, so the allowed polynomials reproduce the sideband at the angles with $|\tilde t\sin\theta+2j|<y$ and miss the sideband at all other angles. At each angle the least error is the distance of the target from the available sidebands in the metric $\delta_{jk}+\tfrac12\delta_{|j-k|,1}$. With $w=\tilde t|\sin\theta|$ the error vanishes for $y>w$. For $y<w$ the error equals one until a neighbouring sideband becomes available at $y=|w-2|$, and from there on equals $1-L/[2(L+1)]$ for a block of $L=\lfloor(w+y)/2\rfloor$ sidebands, whose inverse metric has the corner element $2L/(L+1)$. As $r\to\infty$ no other polynomial does better. The error of the best combination, multiplied by the weight, contains no available sideband and is therefore orthogonal to the allowed polynomials, up to terms that vanish with $1/r$. A polynomial added to this combination can lower the error only if the polynomial is small in the weight and large elsewhere. The weight excludes this case, being bounded from below on a set that fills a fixed fraction of every arc of length $A/r$, with a constant $A$, and a trigonometric polynomial of degree $yr$ cannot avoid such a set, by the theorem of Logvinenko and Sereda \cite{EV2020}. Integrated over $y$ the error is $w$ for $w\le1$ and
\begin{equation}\label{eq:sideband-mean}
 F(w)=w-1+\frac{1-s}{l}+\frac{s}{l+1}\qquad(w=l+s\ge1,\ l=\lfloor w\rfloor).
\end{equation}
The slope of $F$ jumps by $-\tfrac12$ at $w=1$ and by $2/[k(k^2-1)]$ at each integer $k\ge2$, and the average over the arcsine distribution gives equation~\eqref{eq:rebuilt-limit}. At $\tilde t=\tfrac52$, for example, $K_r/r\to\big[6-\tfrac12\sqrt{21}+\arccos\tfrac25-\tfrac43\arccos\tfrac45\big]/\pi$, and exact evolution at $q=\tfrac12$ and $r=512$ agrees with this value within $10^{-4}$. Both limits hold for every fixed wall of the class~\eqref{eq:class}, because the standing waves converge on every arc that avoids the edges and the nodes, as the uniform estimates of the Riemann--Hilbert analysis show \cite{KMVV2004,Vanlessen2003}.

The jumps of the error in $y$ are the probabilities of the scaled position at fixed $w>1$. On the state's own chain the front at $y=w$ carries the probability $(l+2)/(2l+2)$ found for the uniform chain, while the absolute displacement is $w$ or $|w-2|$ with equal probability.\footnote{The rest of the probability on the state's own chain sits at $|w-2|$, with the weight $(l-1)/(2l)$, and at $2l-w$, with the weight $1/[2l(l+1)]$. The raw second moment of the scaled position exceeds the second moment of the scaled absolute displacement by $2(2\tilde t/\pi-\avg Y)$, with $Y$ the scaled position on the state's own chain.} The two means approach each other slowly, as $\tfrac2{\pi\tilde t}\big[\ln(2\tilde t)+\gamma_{\rm E}-1\big]$ for $\tilde t\to\infty$, and the variance on the state's own chain falls below the variance of the absolute displacement by $\tfrac8{\pi^2}\big[\ln(2\tilde t)+\gamma_{\rm E}-1\big]-2$, a difference that grows without bound. Agreement of two means does not imply agreement of the fluctuations.

\paragraph{A launch while the hopping is still rising.}
In a complementary joint limit the initial depth $r$ sees a hopping below its plateau. For $\lambda r\to a\ge0$ and $\lambda t\to\varsigma$ with $a,\varsigma$ fixed, the measured length $\lambda\hat n$ converges on the reference chord chain to the distribution of
\begin{equation}\label{eq:classical-launch}
 a+2\ln\!\left(\cosh\frac{\omega\varsigma}{2}+\frac{V}{\omega}\sinh\frac{\omega\varsigma}{2}\right),\qquad
 V=\sqrt{1-\ee^{-a}}\,X,\qquad \omega^2=V^2+\ee^{-a}.
\end{equation}
A state at a fixed site has no preferred local momentum, so the limiting velocity $V$ has an arcsine distribution, with both outgoing and incoming components. An incoming component turns at the length $-\ln\omega^2$. At $a=0$ the initial velocity collapses to zero, and the classical bridge is launched at its shortest moment.

The classical motion becomes exact because all commutators are of order $\lambda$. The operators $\hat L(\varsigma)=\lambda\,\hat n(\varsigma/\lambda)$ and $\hat J=\hat L'(0)=\ii[H,\hat n]$ with $\|\hat J\|\le1$ obey $\hat L''=\tfrac{1-q}{2\lambda}\,\ee^{-\hat L}$ by equation~\eqref{eq:liouville}, and since this force is bounded, $[\hat L(\varsigma),\hat J]$ has a norm of order $\lambda$ at fixed $\varsigma$. Equation~\eqref{eq:classical-launch} with $\hat J$ in place of $V$ solves the classical equation $\ddot L=\tfrac12\ee^{-L}$ with the same initial velocity. Acting on $\ket r$, the operator $\hat L(\varsigma)$ and this solution differ at $\varsigma=0$ by $\lambda r-a$ and in their forces by $O(\lambda)$, so their difference stays of order $|\lambda r-a|+\lambda$ at every fixed $\varsigma$. The distribution of $\hat J$ in the state $\ket r$ tends to the distribution of $V$, because the hoppings near the site $r$ are uniform and equal to $\tfrac12\sqrt{1-\ee^{-a}}$. The average over $V$ at late times gives the constant $-2\ln(1+\ee^{-a/2})$ of section~\ref{sec:fixed}.

\paragraph{Short-range walls of thermal and Askey--Wilson chains.}
The densities of the thermal state and of the chains of section~\ref{sec:branes} with $|y_i|<1$ have the form~\eqref{eq:class} with square-root edges, so proposition~\ref{prop:lag} applies. The theorem of Damanik and Simon \cite{DS2006b} gives the rate at which the Lanczos coefficients of these chains converge. If the Jost function $\Jost\propto(1-z^2)/D$ is analytic in a disk $|z|<c$ with $c>1$ and has no zeros in the closed unit disk, then $|a_n|+|b_n-\tfrac12|=O(c^{-2n(1-\epsilon)})$ for every $\epsilon>0$. For the thermal state $D\propto(z^2;q)_\infty\ee^{-\beta E_wz/2}$, so $\Jost\propto\ee^{\beta E_wz/2}/(qz^2;q)_\infty$ is analytic for $|z|<q^{-1/2}$ and has no zeros there, and the coefficients converge at least as fast as $q^{n(1-\epsilon)}$. For the Askey--Wilson densities~\eqref{eq:awdensity}, $\Jost\propto\prod_i(y_iz;q)_\infty/(qz^2;q)_\infty$ has the same poles, and its zeros at $1/(y_iq^k)$ lie outside the closed unit disk, so the same bound holds.

\paragraph{The lag and the count of states in JT gravity.}
Put $h_s(u)=\cos(2su)/(\ee^u-1)-\ee^{-u}/u$. Subtracting the series $\sum_{j\ge1}\ee^{-j\lambda}/j=-\ln(1-\ee^{-\lambda})$ from equation~\eqref{eq:qdigamma} gives
\begin{equation}\label{eq:jt-series}
\lambda\,\Delta(\lambda s)+2\ln\lambda=-\lambda-2\ln\frac{1-\ee^{-\lambda}}\lambda+2\lambda\sum_{j\ge1}h_s(j\lambda) .
\end{equation}
With $\int_0^\infty h_s\,\dd u=-\Rea\psi(2\ii s)$, $h_s(0)=\tfrac12$ and $h_s'(0)=-\tfrac5{12}-2s^2$ the Euler--Maclaurin formula turns the sum into equation~\eqref{eq:jt}.

The error in equation~\eqref{eq:jt} is of order $\lambda^4(1+s)^5$, so the expansion can be averaged over the thermal distribution. On the lower half of the band the triple product gives the density of DSSYK the form $s\sinh(2\pi s)\,\tfrac{\sin\lambda s}{\lambda s}\,\ee^{-2\lambda s^2}$ up to exponentially small terms, and the finite bandwidth rescales $\beta_{\rm J}$ by $r_\lambda=\sqrt{\lambda/(1-\ee^{-\lambda})}=1+\tfrac\lambda4+\dots$. Let $\avg{\cdot}_b$ be the average in the density $\propto s\sinh(2\pi s)\,\ee^{-bs^2}$ at $b=\beta_{\rm J}r_\lambda+2\lambda$, and write $A(s)=-2\Rea\psi(2\ii s)$. At fixed $\beta_{\rm J}$
\begin{equation}\label{eq:jt-second}
\begin{aligned}
\lambda\Dbar_\beta+2\ln\lambda={}\avg A_b-\frac\lambda2+\lambda^2\Big[\Big\langle\frac{s^2}3-\frac1{72}\Big\rangle_b
+\Cov_b\Big(A,\frac{\beta_{\rm J}r_\lambda s^4}{12}-\frac{s^2}6\Big)\Big]+O(\lambda^4) .
\end{aligned}
\end{equation}
To first order the correction to equation~\eqref{eq:jtbeta} is $\lambda\big[-\tfrac12+(2+\tfrac14\beta_{\rm J})\,\partial_{\beta_{\rm J}}\Dbar_{\rm JT}\big]$.

For the count of states let $\varphi=K_{2\ii s}(2\ee^{-\ell/2})$, which solves $-\varphi''+\ee^{-\ell}\varphi=s^2\varphi$. The Wronskian of $\varphi$ and $\partial_s\varphi$ gives $\int_{-\infty}^\ell\varphi^2\,\dd\ell'=\big(\varphi'\,\partial_s\varphi-\varphi\,\partial_s\varphi'\big)/2s$. At large $\ell$ the solution is $|\Gamma(2\ii s)|\cos\big(s\ell+\arg\Gamma(2\ii s)\big)$ up to $O(\ee^{-\ell})$, with $|\Gamma(2\ii s)|^2=\pi/(2s\sinh2\pi s)$, and the normalized eigenfunctions are $\varphi_s=\tfrac2\pi\sqrt{s\sinh2\pi s}\,\varphi$. Inserting these eigenfunctions gives equation~\eqref{eq:jtcount}.

\paragraph{The length in JT gravity itself.}
In JT gravity the thermofield double is the packet $\Psi_\tau(\ell)=\int_0^\infty\varphi_s(\ell)\sqrt{\rho_{\rm JT}(s)}\,\ee^{-\ii\tau s^2}\,\dd s$. Far from the wall $\varphi_s$ is the standing wave $\sqrt{2/\pi}\cos\big(s\ell+\arg\Gamma(2\ii s)\big)$, with an error $O(\ee^{-\ell})$ that is uniform in $s$ for $\ell\ge0$. For $\ell>0$ the packet is therefore a free wave on the full line, whose momentum amplitude is $\sqrt{\rho_{\rm JT}}\,\ee^{\ii\arg\Gamma(2\ii s)}$ for $s>0$ and the complex conjugate at $-s$, and on this wave the length acts as $\ii\partial_s$. What remains at $\ell<0$ vanishes at late times. The amplitude vanishes linearly at $s=0$. The slow components with $|s|<\delta=\tau^{-1/2+\epsilon}$, which alone can still be near the wall, change the first moment by $O(\tau\delta^4+\delta^2)$ and the second by $O(\tau^2\delta^5+\delta)$, which vanish for $0<\epsilon<\tfrac1{10}$. The argument of appendix~\ref{app:lag} then gives the late-time mean $\avg{2s\tau-2\Rea\psi(2\ii s)}$ and
\begin{equation}\label{eq:jtvar}
\begin{aligned}
\Var\big(\ell(\tau)\big)&=4\Var(s)\,\tau^2+4\Cov\big(s,-2\Rea\psi(2\ii s)\big)\,\tau\\
&\quad+\Var\big(2\Rea\psi(2\ii s)\big)+\int_0^\infty\big(\partial_s\sqrt{\rho_{\rm JT}}\big)^2\dd s-\frac{\pi\avg s_{\beta_{\rm J}}}{Z_{\rm JT}(\beta_{\rm J})}+o(1),
\end{aligned}
\end{equation}
with all averages, variances and covariances in $\rho_{\rm JT}$. The last term comes from the approach~\eqref{eq:jtapproach} of the mean, because the square of the mean contains $4\avg s\tau$ times the $1/\tau$ correction. The approach itself follows from the force. At late times the wave near the wall is $\Psi_\tau\simeq\sqrt{\pi/Z_{\rm JT}}\,\ee^{-3\pi\ii/4}\,\tau^{-3/2}K_0(2\ee^{-\ell/2})$, the contribution of the lowest energies. The exact force $\ddot\ell=2\ee^{-\ell}$ has the mean $\pi/(2Z_{\rm JT}\tau^3)$ in this wave, since $\int_0^\infty yK_0(y)^2\,\dd y=\tfrac12$, and two integrations give $\pi/(4Z_{\rm JT}\tau)$. These estimates hold in JT gravity directly and need no exchange of the limits $\lambda\to0$ and $\tau\to\infty$.

A cold bridge contains only low energies, for which $\arg\Gamma(2\ii s)\simeq-\tfrac\pi2-2\gamma_{\rm E}s$, so $\varphi_s\simeq\sqrt{2/\pi}\,\sin s(\ell-2\gamma_{\rm E})$ beyond the wall, as used in section~\ref{sec:jt}. The late-time constant follows from $-2\Rea\psi(2\ii s)=2\gamma_{\rm E}-8\zeta(3)s^2+\dots$ and $\avg{s^2}=3/2\beta_{\rm J}$. For a hot bridge the thermal energy is $s=\pi/\beta_{\rm J}$ and the turning point lies at $\ell=-2\ln s$, which gives the classical deficit $2\ln2$.

\paragraph{The one-particle chain at small $\lambda$.}
In the JT regime, which we take at the upper edge with $\theta=\lambda s$ and $\theta_R=\lambda s_R$ since $\theta\to\pi-\theta$ maps the two edges into each other, the motion on the chain of section~\ref{sec:matter} is classical when $s$, $s_R$ and $h$ are large. We expand the local relation $\cos\theta=a_n+(b_n+b_{n+1})\cos(\lambda P)$, with the hopping taken midway between the two links of site $n$ and $\lambda P$ the momentum conjugate to $n$, to order $\lambda^2$ at fixed $w=\ee^{\lambda n}-1$. Without the terms linear in $h$, which are small in this regime, the expansion gives
\begin{equation}\label{eq:particleham}
s^2=\frac{w\,P^2}{1+w}+\frac{h^2}w+\frac{s_R^2}{1+w},
\end{equation}
and Hamilton's equations turn this relation into $\dot w^2=s^2w^2+(s^2-s_R^2-h^2)\,w-h^2$, with the dot a derivative with respect to $\lambda^2t$, which is twice the JT time $\tau$ of section~\ref{sec:jt}. The solution is
\begin{equation}\label{eq:particleorbit}
w=\frac1{2s^2}\Big[\sqrt{(s^2-s_R^2-h^2)^2+4h^2s^2}\,\cosh s(\hat t-\hat t_0)-(s^2-s_R^2-h^2)\Big],\qquad\hat t=\lambda^2t .
\end{equation}
The same function measures a length in JT gravity. In embedding coordinates $Y$ with signature $(-,-,+)$ two-dimensional anti-de Sitter space is the hyperboloid $Y^2=-1$, and the dilaton is $-\mathbf s_L\cdot Y$ on the left of the particle and $-\mathbf s_R\cdot Y$ on the right, with $\mathbf s_L^2=-s^2$ and $\mathbf s_R^2=-s_R^2$. The particle has the momentum vector $\mathbf h$ with $\mathbf h^2=h^2$. The particle moves along $\mathbf h\cdot Y=0$, and its mass makes the normal derivative of the dilaton jump, so that $\mathbf s_R=\mathbf s_L-\mathbf h$ when $\mathbf h$ points to the left boundary. The rescaled left boundary moves along the null-asymptotic curve $X=\tfrac1s(1,\sinh s\hat t,\cosh s\hat t)$, and the geodesic from $X$ that meets the worldline at a right angle has the renormalized length $\ell_h$ with $h\,\ee^{\ell_h}=\mathbf h\cdot X$. With $\mathbf s_L=(s,0,0)$ the condition on $\mathbf s_R$ fixes the first component of $\mathbf h$ to $(s^2-s_R^2-h^2)/2s$, and $\mathbf h\cdot X$ is the right side of equation~\eqref{eq:particleorbit}. Hence $\ee^{\lambda n}-1=\mathbf h\cdot X=h\,\ee^{\ell_h}$ along every classical orbit, with $\ell_h$ renormalized at the one asymptotic end as $\ell$ is at each of the two ends.

\paragraph{The walls in JT gravity.}
In the JT regime the recurrence relations turn into Schr\"odinger equations. For the chord chain with a brane, $y=-q^\mu$, we write $p_n=(-1)^n\varphi$ near the lower edge and set $q^n=\lambda\ee^{-\ell_{\rm b}}$. The hoppings $b_n+b_{n+1}$ and the on-site energy cancel at order $\lambda$, and at order $\lambda^2$ the recurrence is
\begin{equation}\label{eq:morse}
-\varphi''+\Big[\tfrac14\,\ee^{-2\ell_{\rm b}}+\big(\mu-\tfrac12\big)\ee^{-\ell_{\rm b}}\Big]\varphi=s^2\varphi ,
\end{equation}
with the prime a derivative with respect to $\ell_{\rm b}$. The shift of $\mu$ by $-\tfrac12$ arises because the hopping sits on the links. The solution that decays towards $\ell_{\rm b}\to-\infty$ is a Whittaker function, and its phase at large $\ell_{\rm b}$ is the argument of $\Gamma(2\ii s)/\Gamma(\mu+\ii s)$. Without the brane the same steps with $q^n=\lambda^2\ee^{-\ell}$ give the Liouville problem. For the one-particle chain at the upper edge, with $w=\ee^{\lambda n}-1$ fixed, the expansion to order $\lambda^2$ is
\begin{equation}\label{eq:particlewave}
-\Big(\frac w{1+w}\,\varphi'\Big)'+\Big[\frac{(h-\tfrac12)^2}w+\frac{s_R^2+\tfrac14}{1+w}\Big]\varphi=s^2\varphi ,
\end{equation}
with the prime a derivative with respect to $\lambda n$. This equation is the quantum form of equation~\eqref{eq:particleham}, with $h$ and $s_R^2$ shifted by $-\tfrac12$ and $\tfrac14$. In the coordinate $\varrho$ with $w=\sinh^2(\varrho/2)$ the function $\tanh^{1/2}(\varrho/2)\,\varphi$ obeys a Schr\"odinger equation with the P\"oschl--Teller potential~\eqref{eq:pt}. The Askey--Wilson chain fixes the branch that behaves as $w^{h-1/2}$ at small $w$. For $0<h<1$ both local modes in the transformed Schr\"odinger problem are square integrable, so this branch is part of the boundary condition. At $h=1/2$ the boundary condition selects the solution without the logarithm. The solution is a hypergeometric function, and its phase at large $\lambda n$ is the argument of $\Gamma(2\ii s)/[\Gamma(h+\ii(s+s_R))\,\Gamma(h+\ii(s-s_R))]$, whereas the phase in $\varrho\simeq\lambda n+2\ln2$ differs from the phase in $\lambda n$ by $-2s\ln2$. The derivatives of these phases with respect to $s$ are the lags of section~\ref{sec:matter}.

\paragraph{A particle at finite left temperature.}
At a nonzero inverse temperature $\beta_L$ of the left boundary the added lag follows from the normalization of the state. Let $\mathcal G_h=(q;q)_\infty(q^{2h};q)_\infty Z_{\beta_L}$ be the matter kernel at fixed $\theta_R$, normalized to one at $\beta_L=0$. By the Poisson kernel of the continuous $q$-Hermite polynomials the kernel $\mathcal G_h$ is the sum over $n$ of $q^{hn}\bra0\ee^{-\beta_LH}\ket n\,p_n(\cos\theta_R)$ on the chord chain. By equation~\eqref{eq:addedlag} the lag that the particle adds is then the term in equation~\eqref{eq:particlelag} minus $(2\lambda)^{-1}\partial_h\ln\mathcal G_h$, where the derivative inserts the chord number into this Euclidean amplitude.

\paragraph{Changing a parameter by one step.}
Raising the weight of a particle from $h$ to $h+1$ multiplies the energy distribution by $|x-\xi|^2$ with the complex energy $\xi=\cos(\theta_R+\ii\lambda h)$, up to normalization. The new one-particle state is therefore the old state prepared with the positive filter $|H-\xi|$. The constant of the new state on its own chain differs from the constant on the old chain by $-q^{2h}(\cos2\theta_R-q)/(1-q^{2h+1})$ at infinite temperature, by equation~\eqref{eq:aw}. For a brane the step $y\to qy$ multiplies the density by $|x-\xi|$ with the real energy $\xi=\tfrac12(y+1/y)$ outside the band, and the difference is $-\tfrac12y^2$.

\paragraph{An exact sum rule for rotors and Jacobi chains.}
For the energy distribution $(1-x)^{\alpha_+}(1+x)^{\alpha_-}\dd x$ with any $\alpha_\pm>-1$, the orthonormal polynomials are eigenfunctions of a second-order differential operator in $x$, the Laplacian in the case of a rotor, with eigenvalues $n(n-2\Delta)$ where $\Delta=-\tfrac12(\alpha_++\alpha_-+1)$. The evolved state is $\ee^{-\ii xt}$ in the energy variable, and because $(1-x^2)f_x$ vanishes at $x=\pm1$ for all $\alpha_\pm>-1$, integrating by parts gives, at every time,
\begin{equation}\label{eq:sumrule}
\sum_{n\ge0}n(n-2\Delta)\,|\phi_n(t)|^2=\int_{-1}^1(1-x^2)\,|\partial_x\ee^{-\ii xt}|^2\,f_x\,\dd x=t^2\avg{1-x^2},
\end{equation}
which is $\avg{(n-\Delta)^2}_t=\Delta^2+t^2\avg{\sin^2\theta}$. The identity also covers $-1<\alpha_\pm<-\tfrac12$, edges more singular than proposition~\ref{prop:lag} allows. For a state prepared with a differentiable real function $Q$ with finite $\avg{n(n-2\Delta)}_0$, the same step gives $\avg{n(n-2\Delta)}_t=\avg{n(n-2\Delta)}_0+t^2\avg{\sin^2\theta}_Q$. For a rotor on $S^d$ the identity is the conservation of the kick, with the squared angular momentum on the left and the gradient of the potential on the right. The identity is consistent with the Langer shift of section~\ref{sec:wall} at every time, since a deviation of the lag from $-\Delta$ would have to average to zero against $\sin\theta$. For $\alpha_\pm=-\tfrac12$ the sum rule is the identity $\sum_n2n^2J_n(t)^2=t^2/2$ for Bessel functions. For the Hermite density $\ee^{-x^2}$ and the Laguerre density $x^\alpha\ee^{-x}$ the eigenvalues are linear in $n$, and the same step gives $K(t)$ itself, the known results $K=t^2/2$ \cite{CMP2022} and $K=(\alpha+1)t^2$.

\section{The Borel sums of the loop series}\label{app:stokes}

This appendix derives the median property~\eqref{eq:median} and the growth of the loop coefficients from an exact integral representation of the constant, first at infinite temperature and then for the thermal state.

\begin{figure}[t]
\centering
\begin{tikzpicture}[>=Stealth,every node/.style={font=\small}]
\draw[->,black!45] (-0.7,0) -- (8.3,0) node[right,black] {$\Rea\vartheta$};
\draw[->,black!45] (0,-1.95) -- (0,0.95) node[above,black] {$\Ima\vartheta$};
\draw[->,thick,dashed] (0,0) -- (0,-1.8) node[pos=0.72,left] {$m>0$};
\draw[blue!65!black,very thick] (0,0) -- (1.98,0) arc[start angle=180,end angle=360,radius=0.22] -- (4.18,0) arc[start angle=180,end angle=360,radius=0.22] -- (5.5,0);
\draw[blue!65!black,very thick,->] (5.5,0) -- (5.5,-1.8);
\draw[blue!65!black,very thick,->] (1.0,0) -- (1.25,0);
\draw[blue!65!black,very thick,->] (3.2,0) -- (3.45,0);
\foreach \x/\l in {2.2/\pi,4.4/2\pi,6.6/3\pi} {\draw[thick] (\x-0.09,-0.09) -- (\x+0.09,0.09) (\x-0.09,0.09) -- (\x+0.09,-0.09); \node[above] at (\x,0.12) {$\l$};}
\fill (5.5,0) circle (2.4pt) node[above=3pt] {$(k+\tfrac12)\pi$};
\node at (2.75,-0.75) {$0<\zeta<\tfrac12(2k+1)^2\pi^2$};
\node[right] at (5.6,-1.1) {$\zeta>\tfrac12(2k+1)^2\pi^2$};
\end{tikzpicture}
\caption{The contour of the mode $k$ in the plane of $\vartheta=\lambda m/2\ii$, drawn for $k=2$. The positive axis of $m$ (dashed) is deformed into the solid path, which passes below the poles at $\vartheta=\pi$ and $2\pi$ (crosses), turns at the saddle $\vartheta=(k+\tfrac12)\pi$ (dot) and continues parallel to the axis of $m$. The variable $\zeta$ of equation~\eqref{eq:laplace} is real and grows along the whole path, apart from the small arcs around the poles. In the plane of $\zeta$ this path is the contour of the sum $\Sl_-$ in figure~\ref{fig:series}(a).}
\label{fig:contour}
\end{figure}
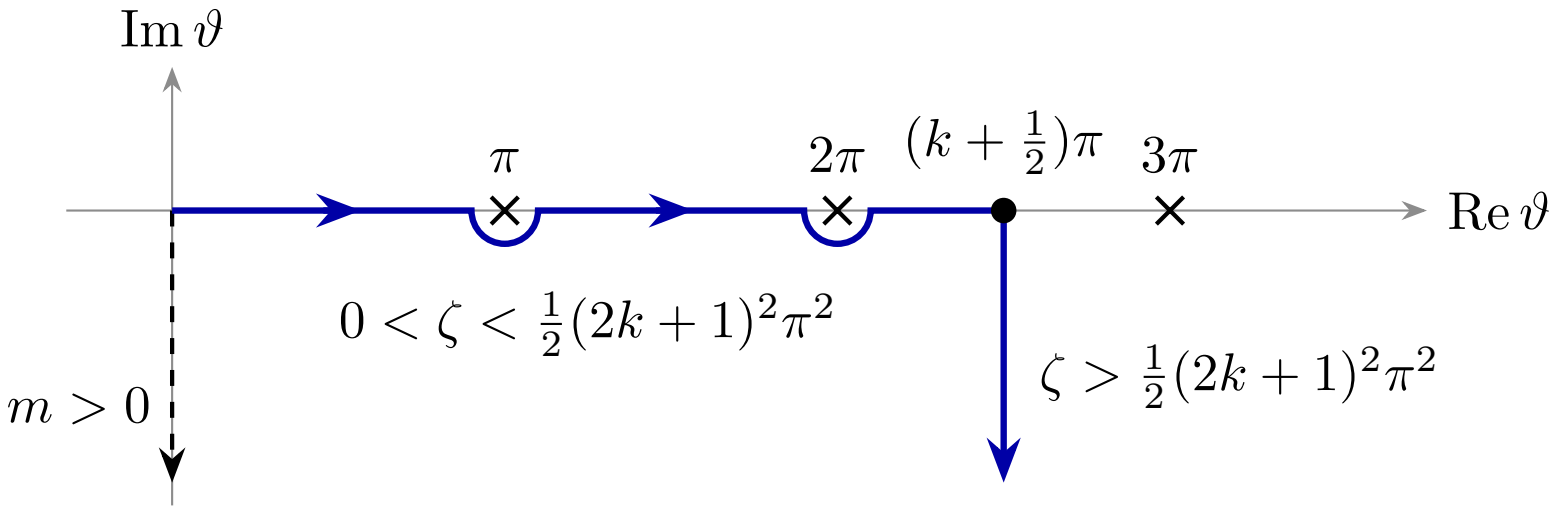

\paragraph{An exact representation.}
In the first form of equation~\eqref{eq:c0} the factor $(1+q^m)/(1-q^m)$ is $\coth\tfrac{\lambda m}2$. We split the summand into its even and its odd part in $m$. Apart from the sign $(-1)^m$ the even part is $-\ee^{-\lambda m^2/2}\cosh\tfrac{\lambda m}2$. The alternating sum of this part over all integers vanishes, because the terms $m$ and $-m-1$ of $(-1)^m\ee^{-\lambda m(m+1)/2}$ cancel, so the even part contributes $\tfrac12$. The odd part remains,
\begin{equation}\label{eq:oddsum}
\Delta_0=-\frac12+\sum_{m\ge1}(-1)^m\,\ee^{-\lambda m^2/2}\,\frac{\cosh^2\frac{\lambda m}2}{\sinh\frac{\lambda m}2} .
\end{equation}
We subtract from the summand the term $2/(\lambda m)$, whose alternating sum is $-2\ln2/\lambda$. The remainder vanishes at $m=0$, and Poisson's summation formula turns the alternating sum of the remainder into the Fourier modes $2\Rea\int_0^\infty\ee^{\ii\pi(2k+1)m}(\cdot)\,\dd m$ with $k\ge0$. The variable $\lambda m$ removes $\lambda$ from the hyperbolic functions. We set $\lambda m=2\ii\vartheta$ and deform the contour of the mode $k$ as in figure~\ref{fig:contour}. The new contour runs along $\vartheta>0$ to the saddle at $\vartheta=(k+\tfrac12)\pi$, passes below the poles at $\vartheta=\pi,2\pi,\dots$, and continues from the saddle parallel to the real axis of $m$. The exponent on this path is $-\zeta/\lambda$ with $\zeta=2\vartheta\big[(2k+1)\pi-\vartheta\big]$, and with $\zeta=2(2k+1)\pi\vartheta$ for the subtracted term, which gives
\begin{equation}\label{eq:laplace}
\begin{gathered}
\Delta_0(\lambda)=-\frac{2\ln2}\lambda-\frac12+\frac2\lambda\Rea\sum_{k\ge0}\int_0^{\infty-\ii0}\ee^{-\zeta/\lambda}\,B_k(\zeta)\,\dd\zeta,\\
B_k(\zeta)=\frac{\cos^2\vartheta}{\sin\vartheta}\,\frac1{(2k+1)\pi-2\vartheta}-\frac2\zeta,\qquad 2\vartheta=(2k+1)\pi-\sqrt{(2k+1)^2\pi^2-2\zeta} .
\end{gathered}
\end{equation}
The root is positive at $\zeta=0$ and is continued along the contour. This representation is exact at every $\lambda>0$. The functions $B_k$ do not depend on $\lambda$ and are real and regular at small $\zeta$, and their sum over $k$ converges, since $B_k(0)=(2k+1)^{-2}\pi^{-2}$. By Watson's lemma the Borel transform $\mathcal B(\zeta)$ of section~\ref{sec:series} is $-\tfrac12+2\sum_kB_k(\zeta)$, whose constant term $-\tfrac12+\tfrac14$ is the first coefficient $\Delta_0^{(1)}$. The integral in equation~\eqref{eq:laplace} passes below the singularities on the positive axis and gives the Borel sum $\Sl_-$, and the complex conjugate is $\Sl_+$. The real part is the mean of the two sums, which is the median property~\eqref{eq:median}.

\paragraph{The ambiguity.}
The singularities of $B_k$ on the positive axis are a branch point at $\tfrac12(2k+1)^2\pi^2$, the value of $\zeta$ at the saddle, and poles at $2\pi^2m(2k+1-m)$ with $1\le m\le k$, where $\sin\vartheta$ vanishes. These singularities give the two sums the imaginary parts~\eqref{eq:stokes} with $\qt=\ee^{-4\pi^2/\lambda}$ and
\begin{equation}\label{eq:stokesamp}
A(\lambda)=-\frac2\lambda\int_0^\infty\ee^{-\omega^2/2\lambda}\,\frac{\sinh^2\frac\omega2}{\cosh\frac\omega2}\,\dd\omega=-\sqrt{\frac{\pi\lambda}8}\,\Big(1-\frac\lambda8+O(\lambda^2)\Big).
\end{equation}
The first sum collects the discontinuities beyond the branch points, where $2\vartheta=(2k+1)\pi-\ii\omega$. At small $\lambda$ the density is a sum of Gaussians in the angle from the band centre, and the branch points $\vartheta=(k+\tfrac12)\pi$ are the images of the band edges in this sum. The second sum collects the poles, whose residues are $2(-1)^m$. With $n=2k+1-m$ the positions of the poles are $4\pi^2j$ for $mn=2j$, so $c_j=\sum(-1)^{m+1}$ over the factorizations $mn=2j$ with $m<n$ and $m+n$ odd, and $c_j=1,1,0,1,0,2,0,1$ for $j=1,\dots,8$. Series of this form without the hyperbolic functions are called \emph{partial theta series}, and their median property is known \cite{HLSS2023}, with the prefactor $\lambda^{-1/2}$ in the place of $A$. Here the factor $\cos^2\vartheta$ vanishes at the branch points, which weakens the prefactor to $A$ and shifts the growth of $\Delta_0^{(\nu)}$ to $\Gamma(\nu-\tfrac32)$.

\paragraph{The link between the two sums.}
The poles follow from the branch points. The integrand $\sinh^2(\omega/2)/\cosh(\omega/2)$ of $A(\lambda)$ has simple poles at $\omega=\ii(2r+1)\pi$ with residues proportional to $(-1)^r$, and in the variable $\omega^2/2$ these poles lie at $-\tfrac12(2r+1)^2\pi^2$. Counted from the branch point at $\tfrac12(2k+1)^2\pi^2$ the poles lie at $2\pi^2(k-r)(k+r+1)$. For $r\ne k$ this distance is $\pm4\pi^2j$ with $mn=2j$, $m=|k-r|$ and $n=k+r+1$, where $m+n$ is odd, and the relative sign $(-1)^{k+r}=(-1)^m$ is the sign of the residues in the second sum. The integer powers $\qt^{\,j}$ thus have the positions and signs of the singularities of the series that multiplies the terms $\qt^{(2k+1)^2/8}$.

\paragraph{Large orders.}
Through the dispersion relation for the Borel transform, each exponentially small term contributes to the coefficients at large order. The contributions are
\begin{equation}\label{eq:largeorder}
\mathcal T_k(\nu)=\frac{(-1)^k}\pi\int_0^{\Lambda_{\nu}}A(\lambda)\,\ee^{-(2k+1)^2\pi^2/2\lambda}\,\frac{\dd\lambda}{\lambda^{\nu}},\qquad
\big[1+(-1)^{\nu}\big]\frac{4\,c_j\,(\nu-1)!}{(4\pi^2j)^{\nu}},
\end{equation}
with $\Lambda_{\nu}=8(\nu+\tfrac12)$. Because $A(\lambda)\simeq-\sqrt{2\pi/\lambda}\,\ee^{\lambda/8}$ grows exponentially at large $\lambda$, the dispersion integral diverges at infinity and is truncated at $\Lambda_{\nu}$ where its integrand is smallest, which changes the result far below every term tested. The second form vanishes at odd $\nu$, since the poles of $B_k$ at negative $\vartheta$ are the mirror images $-4\pi^2j$ of the poles at positive $\vartheta$, with the same residues. The leading term is equation~\eqref{eq:growth}. Figure~\ref{fig:series}(b) compares the exact coefficients with the contributions that follow.

\paragraph{Finite temperature.}
The thermal constant~\eqref{eq:cbeta} divides the average of $\Delta(\theta)\,\ee^{-\beta E_w\cos\theta}$ by the average of $\ee^{-\beta E_w\cos\theta}$, both at infinite temperature. At fixed $u$ the thermal factor competes with the Gaussian, since $\beta E_w=\tfrac{4u}{\lambda\cos u}\big(1+\tfrac\lambda4+O(\lambda^2)\big)$. The density~\eqref{eq:qhermite} is proportional to $\sum_n\sin(\theta-n\pi)\,\ee^{-2(\theta-\pi/2-n\pi)^2/\lambda}$. A translation by a multiple of $2\pi$ brings the images with even $n$ to the centre, and a reflection $\theta\to2\pi k-\theta$ does the same for the images with odd $n$. Both operations leave $\cos\theta$ unchanged, and also $\Delta(\theta)$, which is even in $\theta$ and has the period $\pi$. The images therefore extend the averages from the band to the whole line,
\begin{equation}\label{eq:thermalline}
\Dbar_\beta=\frac{\int_{-\infty}^\infty\Delta(\theta)\,\sin\theta\;\ee^{-2(\theta-\pi/2)^2/\lambda-\beta E_w\cos\theta}\,\dd\theta}{\int_{-\infty}^\infty\sin\theta\;\ee^{-2(\theta-\pi/2)^2/\lambda-\beta E_w\cos\theta}\,\dd\theta} .
\end{equation}
At small $\lambda$ the weight is $\ee^{-I(\theta)/\lambda}$ with $I(\theta)=2(\theta-\tfrac\pi2)^2+\tfrac{4u}{\cos u}\cos\theta$, which has its minimum at $\theta=\tfrac\pi2+u$. The loop expansion of $\Delta(\theta)$ is singular only at the band edges and their images, $\theta=n\pi$. The nearest of these edges is $\theta=\pi$, where $I$ exceeds its minimum by $\zeta_u$. Close to this edge the integrand is the same function of $(\pi-\theta)/\lambda$ at every temperature, apart from the weight of the edge relative to the centre. This weight is larger than at infinite temperature by the factor $\tfrac{\sqrt{1+u\tan u}}{\cos u}\,\ee^{u\tan(\pi/4-u/2)}\,\ee^{(\pi^2/2-\zeta_u)/\lambda}$, whose second exponential comes from the minimum of $I$ and whose first comes from the correction $\tfrac\lambda4$ in $\beta E_w$. One edge carries half of the leading term of equation~\eqref{eq:stokes}, and the dispersion relation gives equation~\eqref{eq:thermalgrowth}. The opposite edge, $\theta=0$, lies at $\zeta_u+8u/\cos u$ in the Borel plane. This edge gives the first correction when $u$ is small, of relative size $\ee^{-2u/\cos u}\,[1+8u/(\zeta_u\cos u)]^{3/2-\nu}$. The other stationary points of $I$ lie more than four times farther away than the nearest edge. The first $50$ coefficients at $u=\tfrac\pi6,\tfrac\pi4,\tfrac\pi3$ confirm the position and the amplitude in nine digits after extrapolation to large $\nu$, and the first $70$ coefficients at $u=\tfrac1{20},\tfrac1{10},\tfrac15$ confirm the contribution of the opposite edge in seven digits.

\paragraph{The median sum at finite temperature.}
We outline the argument. At a single energy the loop expansion can be summed in closed form. Poisson's formula for the sum over $n$ given below equation~\eqref{eq:qdigamma} leads to
\begin{equation}\label{eq:pvlag}
\lambda\,\Delta(\theta)=-\frac\lambda2-2\ln|2\sin\theta|
+\mathrm P\!\int_0^\infty\Big[\cot\frac{y-2\theta}2+\cot\frac{y+2\theta}2\Big]\frac{\dd y}{\ee^{2\pi y/\lambda}-1} .
\end{equation}
The letter $\mathrm P$ denotes the principal value at the poles on the real axis, which arises because the positive and the negative frequencies pass these poles on opposite sides. We insert the formula in equation~\eqref{eq:thermalline}, expand the last factor in powers of $\ee^{-2\pi y/\lambda}$, and take $\zeta=I(\theta)-I(\tfrac\pi2+u)+2\pi my$ as the Borel variable of the $m$th power. The numerator becomes a Laplace integral over real $\zeta>0$, whose integrand is an integral over $\theta$ at fixed $\zeta$ with logarithms of absolute values and with principal values. When $\zeta$ moves off the real axis, each logarithm is continued to one side and each pole is passed on one side, and $\Sl_+$ and $\Sl_-$ choose opposite sides. The numerator is therefore the mean of its two lateral sums.

This argument assumes that a pole which has reached the path of integration does not turn away from the path again as $\zeta$ grows. Poles reach the path at its ends, or in pairs from both sides at an angle with $I'(\theta)=\pm4\pi m$, and the poles stay on the path or leave through an end if each of these equations has one real solution. A shift of $\theta$ by $\pm\pi m$, combined with a reflection for odd $m$, turns these equations into $I'(\theta)=0$, so one condition covers every $m$. The minimum of $I$ is the only real stationary point for $u<u_*\simeq1.167$, where $u_*/\cos u_*\simeq2.972$ is the smallest value of $\phi/|\cos\phi|$ between $\tfrac\pi2$ and $\pi$. On both sides of the minimum the inverse function of $I$ is then analytic for all $\zeta>0$, so the Borel transform of the denominator of equation~\eqref{eq:thermalline} has no singularity on the positive axis. The sum over $m$ converges, because the bracket in equation~\eqref{eq:pvlag} vanishes at $y=0$, and for $\lambda<2\pi$ the corrections to $\beta E_w$ form a convergent real series. The median sum is therefore exact for $u<u_*$, which includes infinite temperature.

For $u>u_*$ the function $I$ has further minima, images of the first minimum. These minima lie higher by at least $27.8$, and the loop series does not contain their contribution. In the limit of JT gravity the height of the further minima in units of $\lambda$ grows without bound, and the contribution disappears. On the whole line of $s$ the weight in equation~\eqref{eq:jtbeta} becomes $s\,\ee^{2\pi s-\beta_{\rm J}s^2}$, whose exponent has a single maximum at every temperature, so the argument above holds for every $\beta_{\rm J}$ and the median sum is exact. The lateral sums of the first $130$ coefficients agree with equation~\eqref{eq:jtbeta} to $10^{-14}$, $10^{-9}$ and $2\times10^{-6}$ at $\beta_{\rm J}=\pi^2$, $20$ and $50$. The real parts of the lateral Borel sums of the first $50$ coefficients differ from the exact constant by less than $10^{-9}$ at $\lambda=\tfrac12$ and by less than $10^{-6}$ at $\lambda=1$, at the three temperatures given above.

\section{Finite chains and microscopic SYK}\label{app:micro}

This appendix derives the two statements of section~\ref{sec:robust} on finite systems, with the estimates in outline, the quadratic deviation~\eqref{eq:descent} of a chain with a linear descent and the window~\eqref{eq:finite-window} of the microscopic model.

\paragraph{A bound for finite chains.}
Let $\phi^{(L)}$ and $\phi$ be the waves that start on the first site of two chains with hoppings below $b_{\max}$ and $|a^{(L)}_n-a_n|+|b^{(L)}_n-b_n|\le Cn/L$ for all $n$, where the shorter chain is continued with vanishing hoppings. A position cannot spread faster than the hopping allows, $\avg{(n+1)^2}_t^{1/2}\le1+2b_{\max}t$, since the time derivative of the second moment is at most $4b_{\max}$ times the square root of this moment. The difference of the two waves is the time integral of the difference of the two Hamiltonians acting on $\phi$, evolved to the time $t$, so $\|\phi^{(L)}(t)-\phi(t)\|\le(3C/L)\int_0^t(1+2b_{\max}t')\,\dd t'$. The currents $\dot K=2\sum_nb_{n+1}\Ima(\phi_{n+1}^*\phi_n)$ then differ by at most $(2C/L)(1+2b_{\max}t)+4b_{\max}\|\phi^{(L)}-\phi\|$, and one more integration gives $|K^{(L)}-K|\le C'(t+t^3)/L$, the general bound of section~\ref{sec:finite}.

\paragraph{A linear descent.}
For $4(b_n^{(L)})^2=(1-q^n)(1-n/L)$ the force on every occupied site is exactly
\begin{equation}\label{eq:descent-force}
 -\frac1{2L}+\frac{1-q}{2}\,q^n+\frac{q^{n+1}-(1-q)\,n\,q^n}{2L}.
\end{equation}
The first term is the constant deceleration, the second the force of the infinite chain, and the third acts at the wall only. The deviation~\eqref{eq:descent} therefore depends on how much the descent changes the wave near the wall. A component of angle $\theta$ is turned back by the descent and returns to the wall at the time $4L\sin\theta$, so for $t\le CL^{2/3}$ only components within an angle of order $L^{-1/3}$ of the band edges have returned. The share of these components in the spectral weight of the first site is of order $1/L$, and the amplitudes near the wall change by the same order.

The change of the wave follows from the Green's function $m_L(z)$ on the first site. For $q=0$ the chain read from its far end is the truncated chain of the Hermite polynomials, with hoppings $\sqrt{n/4L}$, whose determinants $P_j(z)$ obey $P_j'=jP_{j-1}$ and $P_L''=4L\,(zP_L'-LP_L)$. Hence $m_L=P_{L-1}/P_L=P_L'/(LP_L)$ obeys a Riccati equation,
\begin{equation}\label{eq:riccati}
m_L^2+\frac{m_L'}L-4z\,m_L+4=0 .
\end{equation}
Without the derivative this equation gives the Green's function $m=2(z-\sqrt{z^2-1})$ of the uniform chain, with the root that behaves as $z$ at large $z$. The difference $\delta m=m_L-m$ obeys $\delta m'=4L\sqrt{z^2-1}\,\delta m-L\,\delta m^2+m/\sqrt{z^2-1}$, whose leading solution is $-m/[4L(z^2-1)]$. We use a contour around the band at the distance $1/t+AL^{-2/3}$, with a large constant $A$. The homogeneous solution decays when the equation is integrated from infinity towards $\Rea z=0$, and on the contour the remainder is smaller than the leading solution by a factor of order $A^{-3/2}$. Hence $|m_L-m|\le C_0/(L|z^2-1|)$. The distance $L^{-2/3}$ is the width of the Airy region at the band edge of the finite chain, and this width is the origin of the restriction to $t\le CL^{2/3}$. The leading solution is $\frac1{2L}\big[(z^2-1)^{-1/2}-\frac z{z^2-1}\big]$ and changes the amplitude on the first site by $[J_0(t)-\cos t]/2L$, with the Bessel function $J_0$. The recurrence extends the bound from the first site to the other sites near the wall.

At finite $q$ the Hamiltonian differs from the Hamiltonian at $q=0$ by an operator $\delta H$ whose hoppings decay as $q^n$, and the Green's function at finite $q$ is $(1-G^{(0)}\delta H)^{-1}G^{(0)}$ with the Green's function $G^{(0)}$ at $q=0$. For the infinite chains the inverse, taken between states that decay along the chain, stays bounded up to the band and its edges, because the chord chain has neither a bound state nor a threshold resonance. On the contour the Green's functions of the finite and of the infinite chain at $q=0$ differ near the wall by at most a term of order $L^{-1/3}/A$, so for large $L$ the inverse is bounded on the contour as well. The perturbation $\delta H$ acts near the wall only and needs no other matrix elements, so the bound holds near the wall with another constant. Integrating along the contour with the factor $\ee^{-\ii zt}$, the wave near the wall changes by $O(\ln(2+t)/L)$, while the wave of the infinite chain decays near the wall as $t^{-3/2}$. The mean force at the wall, from the second and third terms of equation~\eqref{eq:descent-force}, therefore differs from the mean force on the infinite chain by $O\big(\ln(2+t)\,(1+t)^{-3/2}/L+\ln^2(2+t)/L^2\big)$. Two integrations give a shift of the velocity of order $1/L$ and a deviation of order $t/L$, as stated. At $q=0$ the leading change of the amplitude gives the remainder $(2/\pi)\,t/L$ at late times, and at $q=\tfrac12$ exact evolution gives a remainder close to $t/L$.

\paragraph{The microscopic model.}
We use Hermitian products $\Gamma_A$ of distinct Majoranas, orthonormal in the normalized trace $\tau_N$, and write $B_N=\binom Np$. The Hamiltonian in units of the limiting half-bandwidth, the probe and the evolution with the thermal factor are
\begin{equation}\label{eq:micromodel}
 X_N=\frac{\sqrt{1-q}}{2\sqrt{B_N}}\sum_{|A|=p}g_A\Gamma_A,\qquad
 O_N=\frac1{\sqrt{B_N}}\sum_{|A|=p}g'_A\Gamma_A,\qquad
 U_t=\ee^{-(\beta E_w/2+\ii t)X_N},
\end{equation}
with independent real Gaussian couplings of mean zero and variance one. The state is $U_t$ divided by its norm $\|U_t\|=\tau_N(U_t^\dagger U_t)^{1/2}$, and $G_{N,\beta}(t)=\tau_N(U_t^\dagger O_NU_tO_N)/\|U_t\|^2$. The depth of the comparison is $m=\lfloor N^\kappa\rfloor$, where every exponent $0<\kappa<\tfrac1{128}$ is allowed. We compare the mean size, the complexity and the correlator with their values on the chord chain in three steps.

\paragraph{First step. Each error involves few chords.}
A moment of $X_N$ is a sum over pairings of its factors, that is over chord diagrams, and in the limit a diagram with $e$ crossings has the weight $q^e$. At finite $N$ the weight of a diagram is an average over independent random strings. A Majorana that belongs to a subset $D$ of the $k$ strings contributes the sign $(-1)^{e(D)}$, with $e(D)$ the number of crossings inside $D$, so the exact weight is
\begin{equation}\label{eq:occupation}
 B_N^{-k}\,[z_1^p\cdots z_k^p]\,F(z)^N,\qquad
 F(z)=\sum_{D\subseteq\{1,\dots,k\}}(-1)^{e(D)}\prod_{j\in D}z_j ,
\end{equation}
where $[\,\cdot\,]$ takes the coefficient of the monomial. The coefficient is a contour integral over $|z_j|\simeq p/N$. In $N\ln F$ a crossing pair contributes $-2Nz_iz_j\simeq-\lambda$, the logarithm of its factor $q$, and a group of $d\ge3$ chords contributes at most $N(Ckp/N)^d$, which for three chords is the estimate $N^{-1/2}$ of section~\ref{sec:micro}. The weight of a diagram divided by $q^e$ is therefore one plus a sum over subsets of its chords, and the term of a subset depends only on the crossings inside this subset. The weight on the contour is complex, the integral of its modulus is $1+O(1/p)$, and the angle of each $z_j$ fluctuates by an amount of order $p^{-1/2}$. In mean square a crossing pair in a correction therefore costs a factor of order $N^{-1/4}$, and after the sum over the pairs each chord of a correction costs $CmN^{-1/8}$. A group of three or more chords costs $CmN^{-1/6}$ for each of its chords, which is less. A subset of $s$ chords thus costs at most $(C/\Lambda)^s$ with $\Lambda=N^{1/8}/m$. The size is treated in the same way. A Majorana counts when it occurs in an odd number of the open strings. A single open chord has the size one exactly, so each open chord can be marked in turn and joins the chords of a correction at no cost. A correction to the size from $s\ge2$ chords, the marked chord included, thus costs at most $s\,(C/\Lambda)^{s-1}$.

\paragraph{Second step. The other chords are summed first.}
Fix the $s$ chords that take part in a correction. Between the endpoints of these chords stand free powers of the Hamiltonian, whose chords cross the selected chords and each other with the weight $q$ per crossing. The sum over these free chords is exact. Give each gap between neighbouring endpoints an operator $Y_i$, where $Y_0,Y_1,\dots$ are jointly Gaussian in the $q$-deformed sense, with the covariance $\tfrac14(1-q)\,q^{c_{ij}}$, and $c_{ij}$ is the number of selected chords that a chord from gap $i$ to gap $j$ has to cross. These covariances are the inner products of unit vectors with one factor for each selected chord, so the operators exist \cite{BS1991,PS2019}, and like the chord Hamiltonian each $Y_i$ has norm one. If the powers of the Hamiltonian are the monomials of a Lanczos polynomial $P$, all ways to distribute these powers over the gaps are contained in one contour integral, because the coefficient of $z^{-1}$ in $z^k\prod_i(z-Y_i)^{-1}$ is the sum of $Y_0^{l_0}Y_1^{l_1}\cdots Y_{2s}^{l_{2s}}$ over all $l_i\ge0$ with $\sum_il_i=k-2s$,
\begin{equation}\label{eq:gap-resolvent}
 \frac{1}{2\pi\ii}\oint P(z)\,
 (z-Y_0)^{-1}(z-Y_1)^{-1}\cdots(z-Y_{2s})^{-1}\,\dd z .
\end{equation}
The coefficients of the Lanczos polynomials grow exponentially with the degree and cancel on the band. An estimate monomial by monomial would lose this cancellation, which equation~\eqref{eq:gap-resolvent} keeps. On the band a Lanczos polynomial grows at most linearly with its degree, and at the distance $m^{-2}$ from the band a polynomial of degree up to $m$ is larger by a bounded factor only. On a contour at this distance the polynomial is therefore at most of order $m$, and each resolvent is at most $m^2$. A matrix element between two Lanczos vectors has one polynomial on each side of the cut, which gives two contour integrals with $2s+2$ resolvents in all, so a correction with $s$ chords costs at most $m^{4s+6}(C/\Lambda)^s$ after the summation over all diagrams. The smallest $s$ dominates, one chord besides the chord of the probe and two chords for the size, and for larger $s$ the factor $\Lambda^{-s}$ also absorbs the number of ways to pair the endpoints. The errors of the overlaps and of the probe add up to $O(m^{10}/\Lambda)$, and the errors of the size to $O(m^{14}/\Lambda)$. This step decides the length of the window.

\paragraph{Third step. From averages to single samples.}
That the spectrum of a single sample converges to the average is known \cite{FTW2019}, and the reason applies here as well. In the variance of any of these quantities over the couplings two copies share strings, and the trace in each copy vanishes unless the product of the shared strings is the identity up to a sign. This condition fixes one of the strings and costs a factor $1/B_N$, exponentially small in $\sqrt N\ln N$, against at most $\ee^{O(m\ln m)}$ diagrams and coefficients. In a typical sample the first Lanczos polynomials of the chord chain, evaluated on $X_N$, therefore have the overlaps, sizes and probe elements
\begin{equation}\label{eq:threeforms}
 \delta_{ij}+O(m^{11}/\Lambda),\qquad j\,\delta_{ij}+O(m^{15}/\Lambda),\qquad q^{\,j}\,\delta_{ij}+O(m^{11}/\Lambda)
\end{equation}
as matrices through any fixed multiple of the depth $m$, where the step from the elements to the norm of a matrix costs a factor of order $m$. The polynomials are nearly orthonormal and therefore agree with the Krylov vectors $e_j$ of the sample to the same accuracy up to a factor $\ln m$. The size of $e_j$ is at most $j$, because each factor of $X_N$ adds at most $p$ Majoranas, and a mean this close to its maximum leaves no room for fluctuations, $\|(\hat S-j)e_j\|^2\le j\,\avg{j-\hat S}=O(j\,m^{15}/\Lambda)$. On the first $m$ sites the size operator is therefore the position on the chain, up to a relative error that vanishes at large $N$.

The time evolution is the last ingredient. For $t\le m/8$ the Taylor polynomial of $U_t$ of degree $m$ has an error of order $(\ee/8)^m$. Up to a degree of order $m^2$ the averaged moments of $X_N$ are at most twice the moments of the chord chain, at higher degrees the factorials of the Taylor series exceed the number of pairings, and Markov's inequality carries the bound from the average to a typical sample. In this sense $U_t$ is a polynomial to which the comparison~\eqref{eq:threeforms} applies, with the thermal factor included. The mean size and the correlator of the sample follow, because the norm of the size operator is at most $N/p$, a power of $m$ that the exponentially small remainder outweighs, and because the strings of the probe are unitary. For the complexity the same comparison is made in each of the minima~\eqref{eq:variational}, one for every degree up to $m$. The minimizing polynomials stay bounded, because the thermal factor has no zeros on the band. The probability beyond a site $B\ge m$ is bounded by the error of the Taylor polynomial of degree $B$, and by the two estimates of the moments the sum of these bounds over all $B\ge m$ is exponentially small. The $m$ minima together have an error $O(m^{12}/\Lambda)$. The size has the largest error, $m^{15}/\Lambda=m^{16}N^{-1/8}$, of order $N^{16\kappa-1/8}$, and this error vanishes for every $\kappa<\tfrac1{128}$. Two time derivatives of the mean size are again elements of the size matrix, between $U_t$, $X_NU_t$ and $X_N^2U_t$, so $S_{N,\beta}''=\nbar_\beta''+O(m^{15}/\Lambda)$, and equation~\eqref{eq:liouville} gives the second line of equation~\eqref{eq:finite-window}. Equation~\eqref{eq:finite-intercept} follows with the approach~\eqref{eq:approach} and with $G_\beta(t)=O(t^{-3})$, the force of a short-range wall.\footnote{The comparison also holds for a launch from the site $r\le m$ of the chain at $\beta=0$, so for $r\to\infty$ with $r/m\to0$ the limits~\eqref{eq:chord-crossover} and~\eqref{eq:rebuilt-limit} hold in the microscopic model as well. The initial state is then the $r$th Lanczos polynomial $p_r$, whose zeros lie on the band. Since $p_r$ is close to a standing wave, $|p_r|+|\partial_\theta p_r|/(r+1)$ is bounded from below on the band, and these zeros cost a power of $m$ only, for which a smaller $\kappa$ compensates.}

\section{Numerical methods}\label{app:numerics}

The dynamics was computed by exact diagonalization of the tridiagonal matrices. We used chains of $1000$ to $6400$ sites and times at which the last sites carry a probability below $10^{-26}$, so that the end of the chain has no effect. The chains of prepared and of launched states were built by Lanczos iteration with full reorthogonalization. For polynomial preparations of the uniform chain the amplitudes are finite combinations of Bessel functions, which need no truncation and were followed up to $t=12000$. The velocity was computed from the energy distribution and never fitted. The constant was obtained from averages of $K-vt$ over windows $[t,\tfrac{13}{10}t]$, extrapolated in $1/t$. Exact relations between the positions on two chains, equations~\eqref{eq:filterflow} and~\eqref{eq:zeroid}, served as checks of the programs.

\paragraph{Late-time constants.}
On the uniform chain, for rotors and for chains with the energy distributions of Jacobi polynomials the extrapolated constants agree with equation~\eqref{eq:lagrules} within $4\times10^{-7}$. The formulas of section~\ref{sec:dssyk} for double-scaled SYK were compared with exact evolution for $\tfrac15\le q\le\tfrac45$, at infinite and at finite temperature, for states of fixed length, with branes and with a particle, and agree within $3\times10^{-6}$. After polynomial preparations the agreement is within $5\times10^{-4}$, and on chains with bound states or alternating hoppings within $4\times10^{-3}$. The least lag of equation~\eqref{eq:sharpness} was approached with polynomial amplitudes of degree up to $10^6$, within $2\times10^{-4}$.

\paragraph{Fluctuations and the approach.}
The variance~\eqref{eq:variance} and the third moment~\eqref{eq:third} agree with exact evolution within $3\times10^{-3}$, with and without a preparation. For double-scaled SYK at infinite temperature the coefficient of $1/t$ in the approach is $(q;q)_\infty^3/\pi$ within $10^{-5}$. The growth of the length in JT gravity from the moment of time symmetry agrees with the growth on the chord chain, extrapolated to $\lambda\to0$, within $5\times10^{-4}$.

\paragraph{Finite systems.}
Descending chains of $400$ to $6400$ sites follow equation~\eqref{eq:descent} (figure~\ref{fig:finite}). For $3000$ samples of $200$ random-matrix levels on the uniform chain the deficits of the length at times from $10$ to $160$ agree with $-t^2/4M+t^3/12\pi M^2$ within about two standard errors. The Lanczos coefficients of $2\times10^4$ levels, placed at the quantiles of the energy distribution for $q=\tfrac15$, agree with equation~\eqref{eq:abel} and its next term within one per cent at $n=320$.

\bibliographystyle{JHEP}
\bibliography{references}

\end{document}